\documentclass[
    aps, prd, reprint, notitlepage, a4paper,
    amsmath, amssymb, amsfonts,
    superscriptaddress, nofootinbib,
    longbibliography, floatfix
]{revtex4-2}

\usepackage[T1]{fontenc}
\usepackage[utf8]{inputenc}
\usepackage[english]{babel}
\usepackage{lmodern}

\usepackage{amsfonts}
\usepackage{amssymb}
\usepackage{physics}
\usepackage{accents}

\usepackage{graphicx}
\usepackage{subcaption}
\usepackage{booktabs}
\usepackage{dcolumn}
\usepackage{diagbox}

\usepackage{ragged2e}
\usepackage[normalem]{ulem}
\usepackage{comment}

\usepackage[dvipsnames]{xcolor}
\definecolor{dodgerblue}{HTML}{1E90FF}
\definecolor{viennared}{HTML}{DA0A14}
\definecolor{PINK}{rgb}{1,0.08,0.58}

\usepackage{tikz}
\usetikzlibrary{arrows.meta,decorations.pathreplacing}

\usepackage{caption}
\usepackage[
    bookmarksnumbered,
    bookmarksopen,
    bookmarksopenlevel=2,
    breaklinks=true,
    colorlinks=true,
    filecolor=viennared,
    citecolor=dodgerblue,
    linkcolor=viennared,
    urlcolor=dodgerblue,
    menucolor=viennared
]{hyperref}

\newcolumntype{.}{D{.}{.}{13}}
\newcolumntype{d}[1]{D{.}{.}{#1}}

\allowdisplaybreaks[1]

\graphicspath{{fig/}}

\pdfoutput=1

\newcommand{\ULB}{\affiliation{Universit\'e Libre de Bruxelles, BLU-ULB Brussels Laboratory of the Universe, C.P. 231, B-1050 Bruxelles, Belgium}}
\newcommand{\UMONS}{\affiliation{Physique de l'Univers, Champs et Gravitation, Universit\'e de Mons -- UMONS, Place du Parc 20, 7000 Mons, Belgium}}

\newcommand{\soton}{\affiliation{School of Mathematical Sciences and STAG Research Centre, University of Southampton, Southampton, SO17 1BJ, United Kingdom}}

\begin{document}
\title{\texorpdfstring{Transition to plunge in eccentric mass-asymmetric binary coalescence:\\II. Implementation of Regge-Wheeler-Zerilli waveforms}{Transition to plunge in eccentric mass-asymmetric binary coalescence: II. Implementation of Regge-Wheeler-Zerilli waveforms}}
\author{Guillaume Lhost}\email{guillaume.lhost@umons.ac.be}
\UMONS\ULB
\author{Andrea Campoleoni}\email{andrea.campoleoni@umons.ac.be}\UMONS
\author{Geoffrey Comp\`ere}\email{geoffrey.compere@ulb.be}
\ULB
\author{Gabriel Andres Piovano}\email{GabrielAndres.PIOVANO@umons.ac.be}\UMONS\ULB
\author{Christopher Whittall}\email{c.l.whittall@soton.ac.uk}
\soton
\begin{abstract}
In the presence of eccentricity, the transition from inspiral to plunge  at leading order in the mass ratio requires gravitational waveforms for a homoclinic geodesic and a critical plunging geodesic at identical reference energy and angular momentum.  We construct these waveforms for a nonspinning black hole, using the Regge-Wheeler-Zerilli equations in a radial phase-space formulation. 
As both reference geodesics approach an unstable circular orbit, their infinite circular whirls produce distributional Fourier spectra. We treat the monochromatic and principal-value contributions analytically, leaving the  regular spectrum for numerical evaluation. We further improve the numerical evaluation by factoring out the near-horizon wave phases. We present frequency-resolution and bandwidth tests, recover the small-eccentricity plunge waveform from the innermost stable circular orbit, and compare critical-plunge waveforms with independent time-domain results. For the dominant modes, the latter comparison gives mismatches below $10^{-4}$ over the reported merger and ringdown windows. We also compute the energy and angular-momentum fluxes of complete homoclinic orbits, including horizon absorption but excluding axisymmetric modes. Their finite balance law determines the transition energy excess when separatrix crossing occurs immediately after periapsis. It is positive for the sampled eccentricities at separatrix, $0.1\leq e_\star\leq 0.9$, supporting a transition to plunge after one final radial excursion in this limit. These calculations supply radiative ingredients for the matched transition framework of the companion paper \cite{Barack:2026iej}.
\end{abstract}

\maketitle
\tableofcontents

\section{Introduction}
\label{sec:introduction}
Evidence for residual orbital eccentricity in the LIGO--Virgo--KAGRA band
has been reported for several binary black holes~\cite{Romero-Shaw:2020thy,Gayathri:2020coq,Romero-Shaw:2022xko,Gupte:2024jfe}
and for the neutron star--black hole binary GW200105~\cite{Morras:2025xfu}.
The strength of this evidence depends on the waveform model used for
eccentric orbits, the degeneracy between eccentricity and spin-induced
precession, and the prior distribution assumed for eccentricity~\cite{Gupte:2024jfe,Clarke:2026cuw}.
For GW200129, it also depends on how a coincident detector glitch is
treated~\cite{Gupte:2024jfe,Malagon:2026uev}.
These candidates motivate the development of accurate waveform models
for eccentric binaries from inspiral through merger and ringdown.

Extreme-mass-ratio inspirals are important prospective sources for space-based gravitational-wave observations. Their formation channels can leave appreciable eccentricity in the strong-field regime, making the termination of eccentric inspirals relevant to waveform modeling~\cite{AmaroSeoane:2007aw}. 
Gravitational self-force theory organizes the binary dynamics and radiation in powers of the small body's mass relative to the primary. During inspiral, the separation between orbital and radiation-reaction timescales permits a multiscale expansion~\cite{Hinderer:2008dm,Barack:2018yvs}.  Second-order perturbations are required to achieve the accuracy needed for long, phase-coherent inspiral waveforms \cite{Pound:2021qin}. Eccentricity, if nonzero, grows near the separatrix between bound motion and plunge \cite{Tanaka:1993pu,Apostolatos:1993nu,Cutler:1994pb}, where the multiscale expansion around slowly evolving bound orbits breaks down: as the periapsis approaches the radius of an unstable circular orbit, the radial period diverges, and the inner radial turning point disappears at separatrix crossing.

The companion theory paper, hereafter Paper~I~\cite{Barack:2026iej}, develops a matched description of this transition in the highly mass-asymmetric regime. Close to the separatrix, an eccentric orbit can spend a long time near an unstable circular orbit, make an outward excursion, and return to the same neighborhood. Crucially, the radial phase at separatrix crossing determines how much of that excursion remains. A waveform construction must therefore describe both the final approach and the subsequent plunging motion.
At fixed nonzero separatrix eccentricity, the leading final approach follows a segment of a homoclinic geodesic: an orbit that approaches the same unstable circular orbit in the infinite past and future, with an intervening excursion to apoapsis~\cite{Levin:2008yp,Perez-Giz:2008ajn}. The leading plunge is the inward critical geodesic with the same conserved energy and angular momentum. Radiation reaction determines how these two limiting motions are connected through a narrow transition region, which is governed by the transition energy excess accumulated during the last approach. This transition region qualitatively changes in the quasi-circular limit as the unstable circular orbit becomes the marginally stable innermost stable circular orbit (ISCO) with specific transition scalings \cite{Ori:2000zn,Kesden:2011ma,Compere:2019cqe,Compere:2021iwh,Compere:2021zfj}.

This paper supplies leading-order gravitational waveforms and fluxes for these reference homoclinic and plunging geodesics in Schwarzschild spacetime. We take the primary to be nonspinning and the small body to be a point mass; spherical symmetry then permits the orbital plane to be chosen as the equatorial plane. The separatrix crossing phase $\psi_{r\star}$ measures the position in the radial cycle at crossing.
When separatrix crossing occurs near periapsis  ($\psi_{r\star}\approx 0$), either a direct plunge occurs or the orbit performs an entire outward excursion before final plunge. The latter case allows for an exact treatment using asymptotic fluxes: since the complete homoclinic orbit approaches the same circular state in the past and future, the bound-field contributions cancel between the two endpoints of the balance law. The energy and angular momentum radiated to infinity and absorbed by the horizon then completely determine the first-order transition energy excess. This differs from generic crossing phases, where field contributions and local self-force information must also be accounted for.

The phase-space formulation of merger and ringdown developed by K\"uchler, Comp\`ere, and Pound~\cite{Kuchler:2025hwx} provides a natural starting point. It expresses the radiative data as functions of orbital variables that can be precomputed and subsequently evaluated along an evolving trajectory. We extend its geodesic implementation from the ISCO plunge to the family of eccentric critical plunges and to complete homoclinic orbits. We treat these two cases using a single phase-space description by labeling both geodesics by the radius of the secondary and a branch label that separates the outgoing and ingoing halves of the homoclinic orbit. 
The present calculation concerns the first-order curvature perturbation on prescribed geodesics, and leads to a composite waveform after matching the phases of motion.

We will make use of frequency-domain methods to control the waveform amplitudes partly analytically.  A homoclinic orbit is neither periodic nor a finite-duration source: its two infinite whirls produce a monochromatic contribution and a principal-value singularity in frequency space. A critical plunge has one such past whirl. We derive these contributions explicitly and transform them analytically, so that only a regular remainder requires numerical Fourier inversion. We also remove apparent poles from the near-horizon integrands and use a regular time parameter at the homoclinic turning point. These operations address the endpoint structure of the geodesics without terminating the whirls at an arbitrary radial cutoff, which improves on earlier analyses \cite{Folacci:2018cic,Kuchler:2025hwx}.

Time-domain calculations have yielded different conclusions about the
dependence of quasinormal-mode excitation on crossing phase. Using the
eccentric extension of the Ori--Thorne transition model developed by
Becker and Hughes~\cite{Becker:2024xdi}, Becker, Hughes, and Khanna
found that varying the crossing phase at the onset of transition can
change which mode dominates the ringdown~\cite{Becker:2025zzw}.
Faggioli et al.~\cite{Faggioli:2026alx} used the same time-domain Teukolsky solver  as Ref.~\cite{Becker:2025zzw}, but evolved
the source trajectory with the equatorial geodesic Hamiltonian
and a different prescription for radiation reaction.
They multiplied
the radial and azimuthal components of the quasicircular
\texttt{SEOBNRv5HM} force by eccentric corrections through 3PN order
in the nonspinning sector and 2PN order in the spin-dependent
sector~\cite{Faggioli:2024ugn}. After separatrix crossing, they smoothly
switched off the eccentric corrections near the unstable circular orbit
and the full radiation-reaction force near the light
ring~\cite{Faggioli:2026alx}. With this prescription, they found no
appreciable change in the quasinormal-mode amplitudes when varying the
crossing phase at fixed spin and eccentricity at the last stable orbit. The treatment of radiation reaction through the transition is likely the source of the discrepancy.  For a Schwarzschild primary and separatrix crossing immediately after periapsis, we will compute the first-principles 
transition energy excess at leading order in the mass ratio from the fluxes at infinity and at the horizon
over the complete homoclinic excursion. This gives a small-mass-ratio
benchmark for the energy excess which could be provided as input to a future effective-one-body
radiation-reaction prescription.

The rest of the paper is organized as follows. Sec.~\ref{sec:section2} defines the frequency-domain amplitudes for a test mass orbiting a nonspinning primary in our phase space formulation for the relevant orbital motions. Sec.~\ref{sec:composite-waveforms} builds composite waveform amplitudes that combine the homoclinic and critical plunge phases. Sec.~\ref{sec:robust} derives the techniques used to formulate a robust numerical implementation. Sec.~\ref{sec:numerical validation} describes the numerical validation of our code.  Sec.~\ref{sec:results} presents our results: the time-domain waveforms, their comparison with the literature, the homoclinic fluxes and a sample of composite waveforms. We conclude in Sec.~\ref{sec:conclusion}.

\section{Phase-space formulation of Regge-Wheeler-Zerilli waveforms}
\label{sec:section2}

In this Section, we introduce a phase-space formulation for the orbital motion and the Regge-Wheeler-Zerilli waveforms, in which the time dependence is encoded through orbital variables. We rely on the framework for merger-ringdown waveforms introduced in Ref.~\cite{Kuchler:2025hwx}, where it was applied to the plunge from the ISCO. We follow its notation wherever possible, and recall below the ingredients needed to apply it to eccentric critical plunges and homoclinic orbits. 
In particular, we use the Schwarzschild coordinates $(t, r, \theta, \phi)$ to parametrize the background metric of the nonspinning primary black hole, which reads
\begin{equation}
    ds^2 = -f(r) \, dt^2 + f^{-1}(r) \, dr^2 + r^2 \left( d\theta^2 + \sin^2 \theta \, d\phi^2 \right),
\end{equation}
with $f(r) := 1-2/r$.  Here and below, we set $G=c=1$ and measure lengths and times in units of the  primary mass $M$, which amounts to setting $M=1$.
In these coordinates, we restrict the orbit to the equatorial plane and parametrize the worldline of the secondary body by the coordinate time $t$ as 
\begin{equation}
z_p^\mu(t)=\bigl(t,r_p(t),\frac{\pi}{2},\phi_p(t)\bigr).
 \label{eq: parametrization  worldline}
\end{equation}
We also introduce the mass ratio $\varepsilon:=m_p/M$, where $m_p$ is the mass of the secondary body.

\subsection{Orbital motion}
\label{subsec:orbits}

We choose as phase-space variables the radial position $r_p$ of the secondary body and, in the homoclinic case, a sign label necessary to distinguish the two branches of the orbit (before or after the apoapsis). We select this variable rather than the orbital angular frequency because the latter cannot be used as a coordinate along the plunge. Indeed, it is not monotonic there: it increases 
up to its maximum at the light-ring, $r_p=3$, and then decreases to zero at the horizon.

The radial motion is determined by the equation
\begin{equation}
    \dot{r}_p^2 (r_p, E,L) = \frac{E^2 - V(r_p,L)}{E^2} f^2(r_p),
\end{equation}
where a dot denotes a derivative with respect to the coordinate time~$t$, $E$ and $L$ are the specific energy and angular momentum of the secondary, and
\begin{equation}
    V(r_p, L) = f(r_p) \left( 1+\frac{L^2}{r_p^2} \right) .
\end{equation}
This equation can be derived from the normalization of the four-velocity of the secondary body.

We call the curve in the $(E, L)$ parameter space on which the radial potential $E^2-V(r_p,L)$ admits a double root  at a local maximum of $V$, with $E<1$, the separatrix. Each point $(E_\star,L_\star)$ of this curve corresponds to an unstable circular orbit of radius $r_\star$, together with the two geodesics that asymptote to it: a homoclinic orbit and a critical plunging orbit. We therefore label all three by the radius $r_\star$ of the circular orbit, which is also the periapsis of the homoclinic orbit and takes values in $4 \leq r_\star \leq 6$. The endpoints of this interval, corresponding to the innermost bound circular orbit (IBCO) and to the ISCO, are not considered in this work. The constants of motion are related to $r_\star$ by
\begin{equation}
E_\star=\frac{r_\star-2}{\sqrt{r_\star(r_\star-3)}}, \quad
 L_\star=\frac{r_\star}{\sqrt{r_\star-3}}.
 \label{eq:geodesic-constants}
\end{equation}

At the separatrix, we can also define the eccentricity $e_\star$ and the apoapsis radius $r_{\rm ap}$ of the corresponding homoclinic orbit, as well as the circular frequency $\Omega_\star$ of the unstable circular orbit. These are related to $r_\star$ by
\begin{subequations}\label{eq:separatrix-data}
\begin{align}
 r_\star&=\frac{6+2e_\star}{1+e_\star}, 
\quad
 r_{\rm ap}
 =\frac{2r_\star}{r_\star-4},
 \label{eq:separatrix-radii-b}
 \quad
 \Omega_\star=r_\star^{-3/2}.
\end{align}
\end{subequations}
The homoclinic orbit spans the radii $r_\star<r_p\leq r_{\rm ap}$, while the critical plunge spans the radii $2<r_p<r_\star$.
Along the homoclinic orbit, we also define the radial anomaly $\psi_r$ by
\begin{equation}
 r_p=\frac{6+2e_\star}{1+e_\star\cos\psi_r},
 \label{eq:radial-anomaly}
\end{equation}
with $\psi_r$ increasing along the motion. It is then determined modulo $2\pi$, with $\psi_r=0$ at the periapsis and $\psi_r=\pi$ at the apoapsis.
The homoclinic orbit consists of a radially outgoing subepoch followed by a radially ingoing one, which span the same radii. We therefore introduce the discrete phase-space variable $s_r$, which takes the value $+1$ on the outgoing final approach and $-1$ on the ingoing final approach. We also set $s_r=+1$ on the plunge, so that the equations below apply to all types of geodesics (the geodesic originating from the black hole towards the unstable circular orbit is also described by the formalism but ignored as it is not used in the construction of the physical orbit).
For a given $r_\star$, there is a one-to-one map between the evolving radius $r_p(t)$ and the phase space variables $(r_p,s_r)$ evaluated on shell.

Within the framework of Ref.~\cite{Kuchler:2025hwx}, the waveform amplitudes are functions on this phase space, which can be computed once and for all and then evaluated along the orbital evolution.  
For the first-order waveforms computed in this paper, only geodesic orbital functions are needed. 
They read
\begin{subequations}\label{ValsUOr}
\begin{align}
 U_G(r_p;r_\star)&:=\frac{dt_G}{d\tau}
 =\frac{r_p(r_\star-2)}{(r_p-2)\sqrt{r_\star(r_\star-3)}},
 \label{eq:inverse-redshift}\\
 \Omega_G(r_p;r_\star)&:=\frac{d\phi_G}{dt_G}
 =\frac{r_\star^{3/2}(r_p-2)}{(r_\star-2)r_p^3},
 \label{eq:angular-velocity}\\
 \dot r_G(r_p,s_r;r_\star)&=
 s_r\frac{(r_p-r_\star)(r_p-2)g(r_p;r_\star)}{(r_\star-2)r_p^2},
 \label{eq:radial-velocity}
\end{align}
\end{subequations}
where $\tau$ is the proper time, $U_G$ is the inverse of the redshift, and
\begin{equation}
 g(r_p;r_\star):=\sqrt{4-r_\star\left(1-\frac{2}{r_p}\right)}.
 \label{eq:g-definition}
\end{equation}
Eqs.~\eqref{ValsUOr} describe the homoclinic orbit for $r_p>r_\star$ and the critical plunge for $r_p<r_\star$. 
The function $g$ is real in both cases: it decreases monotonically from $g(2;r_\star)=2$ at the horizon to $g(r_{\rm ap};r_\star)=0$ at the apoapsis, and takes the value $g(r_\star;r_\star)=\sqrt{6-r_\star}$ at the double root.
The radial velocity $\dot r_G$ is the only variable depending on $s_r$ and its sign follows from Eq.~\eqref{eq:radial-velocity}.
Eq.~\eqref{eq:angular-velocity} shows that $\Omega_G$ has a single maximum, at the light-ring $r_p=3$, as anticipated above.

\begin{figure}[tbp]
    \centering
    \includegraphics[width=0.95\linewidth]{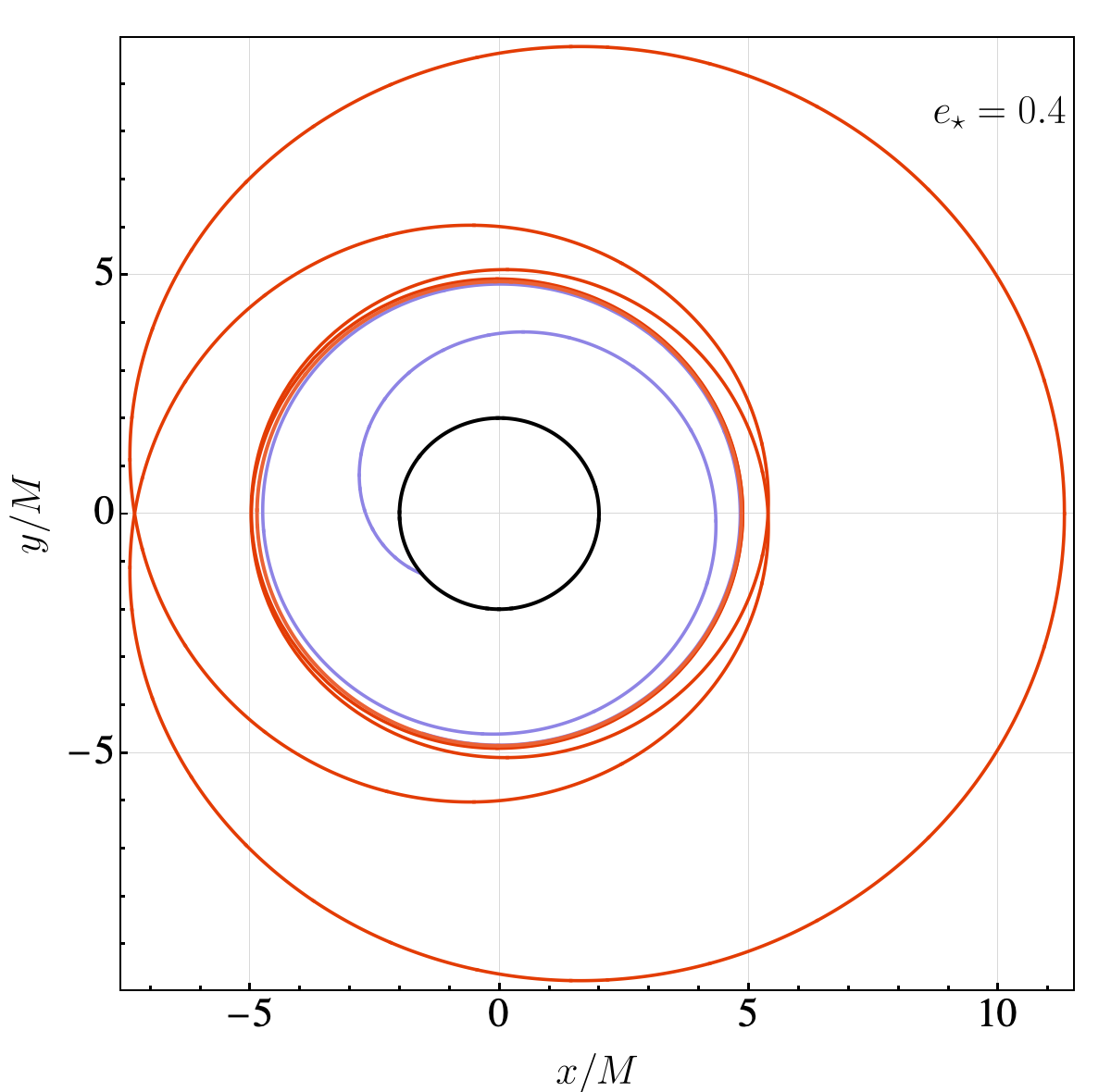}
    \caption{\justifying
    Equatorial homoclinic orbit (in red) and critical plunging orbit (in blue) of a test body in a Schwarzschild background. The projection onto the orbital plane uses $x=r\cos\phi$ and $y=r\sin\phi$, while the double root is fixed to $r_\star \simeq 4.857$ (correspondingly, $e_\star = 0.4$). The black curve marks the horizon. }
    \label{fig:picture_of_plunge}
\end{figure}
The time and the azimuthal angle along the geodesics are defined as
\begin{subequations}\label{eq:t_G and phi_G formulae}
\begin{align}
 t_G(r_p,s_r;r_\star)&:=\int_{r_0}^{r_p}
 \frac{\dd r'}{\dot r_G(r',s_r;r_\star)},
 \label{eq:time-integral}\\
 \phi_G(r_p,s_r;r_\star)&:=\int_{r_0}^{r_p}
 \frac{\Omega_G(r';r_\star)}{\dot r_G(r',s_r;r_\star)}\dd r',
 \label{eq:azimuth-integral}
\end{align}
\end{subequations}
where we choose $r_0=r_{\rm ap}$ on both homoclinic branches and $r_0=3$ on the plunge. Thus, for any value of $r_\star$, the homoclinic orbit reaches the apoapsis and the plunge crosses the light-ring at $t_G=\phi_G=0$. We find the expressions
\begin{subequations}\label{eq:orbital-primitives}
\begin{align}
 s_r(\phi_G-\phi_0)
 &=-\sqrt{\frac{r_\star}{6-r_\star}}
 \log\left|\frac{\sqrt{6-r_\star}+g(r_p;r_\star)}
 {\sqrt{6-r_\star}-g(r_p;r_\star)}\right|,
 \label{eq:azimuth-primitive}\\
 s_r(t_G-t_0)
 &=\Omega_\star^{-1}s_r(\phi_G-\phi_0)
 +4\operatorname{arctanh}\!\frac{g(r_p;r_\star)}{2}
 \nonumber\\
 &\quad+\frac{2(r_\star-2)(8+r_\star-r_\star^2)}{(r_\star-4)^{3/2}}
 \arctan\!\frac{g(r_p;r_\star)}{\sqrt{r_\star-4}}
 \nonumber\\
 &\quad-\frac{r_p(r_\star-2)}{r_\star-4}g(r_p;r_\star),
 \label{eq:time-primitive}
\end{align}
\end{subequations}
where the integration constants $t_0$ and $\phi_0$ implement the choice of $r_0$ in Eqs.~\eqref{eq:t_G and phi_G formulae}. 
For the homoclinic orbit, the right-hand sides vanish at $r_{\rm ap}$, where $g=0$, so that $t_0=\phi_0=0$. 
For the plunge, $t_0$ and $\phi_0$ are obtained by requiring $t_G=\phi_G=0$ at $r_p=3$.

Since $g(r_\star;r_\star)=\sqrt{6-r_\star}$, the radial velocity~\eqref{eq:radial-velocity} has a simple zero at $r_p=r_\star$. Therefore, both the orbital time and the orbital angle diverge logarithmically in $|r_p-r_\star|$, 
while $\phi_G-\Omega_\star t_G$ has a finite limit on each branch. 
The orbital time also diverges logarithmically at the horizon, while the orbital angle remains finite there. 
The three branches are summarized in the following table, where the last column gives the range of $t_G$ with the conventions fixed above. In all geodesic orbits, $\phi_G$ increases monotonically along the motion.
\begin{center}\small
\setlength{\tabcolsep}{3pt}
\begin{tabular}{|l|c|c|c|c|}\hline
Epoch & Radial range & $s_r$ & $\dot r_G$ & $t_G$ \\ \hline
Outgoing branch & $r_\star<r_p\leq r_{\rm ap}$ & $+1$ & $>0$ & $(-\infty,0]$ \\ \hline
Ingoing branch & $r_{\rm ap}\geq r_p>r_\star$ & $-1$ & $<0$ & $[0,+\infty)$ \\ \hline
Plunge & $r_\star>r_p>2$ & $+1$ & $<0$ & $(-\infty,+\infty)$ \\ \hline
\end{tabular}
\end{center}
With the chosen conventions, the outgoing branch leaves $r_\star$ at $t_G=\phi_G=-\infty$ and reaches $r_{\rm ap}$ at $t_G=\phi_G=0$; the ingoing branch then returns to $r_\star$ at $t_G=\phi_G=+\infty$. The plunge leaves $r_\star$ at $t_G=\phi_G=-\infty$, crosses the light-ring at $t_G=\phi_G=0$, and reaches the horizon at $t_G=+\infty$ with a finite final azimuth.

An example of the two trajectories is shown in Fig.~\ref{fig:picture_of_plunge}. 
In the rest of this paper we compute separately the waveforms and fluxes of the homoclinic orbit and of the critical plunge. 
The two geodesics are independent, and their origins of time and azimuth are fixed independently.  In Sec.~\ref{sec:composite-waveforms}, we will discuss how to combine our results into a composite waveform.

\subsection{Regge-Wheeler-Zerilli equations for point-particle sources}
\label{subsec:sources}

We aim to compute waveforms within the Regge-Wheeler-Zerilli (RWZ) formalism, adapted to the phase-space approach of Ref.~\cite{Kuchler:2025hwx}. 
The even-parity sector is described by the Zerilli-Moncrief master function solving the Zerilli equation, and the odd-parity sector by the Cunningham-Price-Moncrief master function solving the Regge-Wheeler equation \cite{Martel:2005ir, Hopper:2010uv}.
Even and odd refer to the behavior under parity of the tensor harmonics in which the master functions are expanded.
For the former, we adopt the conventions of the Black Hole Perturbation Toolkit (BHPT), specifically the Mathematica package \texttt{SpinWeightedSpheroidalHarmonics} \cite{BHPToolkit:SpinWeightedSpheroidalHarmonics}. See Appendix~\ref{app:harmonics} for more details.
We denote the $\ell m$ modes of the master functions by $\Psi_{\ell m}^\text{e/o}$, where the labels $\text{e/o}$ refer to the parity sector. 

Introducing the Schwarzschild tortoise coordinate
\begin{equation} \label{eq:tortoise}
 x(r):=r+2\log\left(\frac r2-1\right),
 \qquad \frac{dx}{dr}=f(r)^{-1},
\end{equation}
the equations describing the even- and odd-parity perturbations for the radiative multipoles $\ell\geq2$ read
\begin{equation}\label{RWZ}
 \left(\partial_x^2-\partial_t^2-V_\ell^{\mathrm{e/o}}(r)\right)
 \Psi_{\ell m}^{\mathrm{e/o}}(t,r)
 =\widetilde S_{\ell m}^{\mathrm{e/o}}(t,r).
\end{equation}
The potentials are given by
\begin{subequations}\label{eq:potentials}
\begin{align}
 V_\ell^{\mathrm e}(r)&:=\frac{2f(r)}{r^2\Lambda_\ell(r)^2}
 \left[\gamma_\ell^2\left(\gamma_\ell+1+\frac3r\right)
 +\frac{9}{r^2}\left(\gamma_\ell+\frac1r\right)\right],
 \label{eq:even-potential}\\
 V_\ell^{\mathrm o}(r)&:=\frac{f(r)}{r^2}
 \left[\ell(\ell+1)-\frac6r\right],
 \label{eq:odd-potential}
\end{align}
\end{subequations}
with $\gamma_\ell:=(\ell+2)(\ell-1)/2$ and $\Lambda_\ell(r):=\gamma_\ell+3/r$. The source $\widetilde S_{\ell m}^{\mathrm{e/o}}$ corresponds to the contribution of the secondary body, that we consider as a point particle, and will be detailed below.
In order to use the position of the secondary body to encode the time dependence, we define
\begin{subequations}\label{R-def}
\begin{align}
 \Psi_{\ell m}^{\mathrm{e/o}}(t,r)
 &:=R_{\ell m}^{\mathrm{e/o}}(r_p(t),s_r(t),r)
 e^{-im\phi_G(t)},\label{eq:field-phase-space}\\
 \widetilde S_{\ell m}^{\mathrm{e/o}}(t,r)
 &:=S_{\ell m}^{\mathrm{e/o}}(r_p(t),s_r(t),r)
 e^{-im\phi_G(t)},\label{S-def}
\end{align}
\end{subequations}
where we make explicit the dependence on the azimuthal angle induced by the expansion in harmonics, and $\phi_G(t):=\phi_G(r_p(t),s_r(t))$. The parameter $r_\star$ is kept fixed and we thus suppress it from the arguments of the various functions entering these and the following formulae. Since $\partial_t$ acts on $R_{\ell m}^{\mathrm{e/o}}e^{-im\phi_G}$ as $e^{-im\phi_G}(\dot r_G\partial_{r_p}-im\Omega_G)$ on either branch, Eq.~\eqref{RWZ} implies
\begin{equation}\label{RWZ-r_p}
 \left[\partial_x^2-
 \left(\dot r_G\partial_{r_p}-im\Omega_G\right)^2
 -V_\ell^{\mathrm{e/o}}\right]R_{\ell m}^{\mathrm{e/o}}
 =S_{\ell m}^{\mathrm{e/o}},
\end{equation}
where we recall that $r_G$ and $\Omega_G$ depend on $(r_p,s_r)$, $V_\ell^{\mathrm{e/o}}$ depends on $r$, while $R_{\ell m}^{\mathrm{e/o}}$ and $S_{\ell m}^{\mathrm{e/o}}$ are considered from now on as depending on $(r_p,s_r,r)$.
Since the secondary object is seen as a point particle, the source terms take the form
\begin{align}\label{sourceS}
 S_{\ell m}^{\mathrm{e/o}}(r_p,s_r,r)
 &=A_{\ell m}^{\mathrm{e/o}}(r_p,s_r)\delta(r-r_p)
 \nonumber\\
 &\quad+B_{\ell m}^{\mathrm{e/o}}(r_p)\partial_r\delta(r-r_p).
\end{align}
Following Refs.~\cite{Martel:2005ir, Hopper:2010uv, Kuchler:2025hwx}, for a generic equatorial geodesic with angular frequency $\Omega_G$ and radial velocity $\dot r_G$, we find
\begin{widetext}
\begin{subequations}\label{eq:source-coefficients}
\begin{align}
 A^{\mathrm e}_{\ell m}
 &=8\pi U_G\Bigg\{
 \frac{\dot r_G^2}{r_p(1+\gamma_\ell)}
 \left[1+\frac{1}{\Lambda_\ell}
 +\frac{3f}{r_p\Lambda_\ell^2}\right]
 -\frac{2(\ell+\ell^2-2m^2)r_pf\Omega_G^2}
 {\ell(\ell+1)(\ell^2+\ell-2)} -\frac{4imf\dot r_G\Omega_G}{\ell(\ell+1)\Lambda_\ell}
 \nonumber\\
 &\quad-\frac{f^2}{r_p^2(1+\gamma_\ell)\Lambda_\ell}
 \left[6+2r_pf-r_p^3\Omega_G^2
 +\frac{9-6r_p+(4-r_p)r_p\gamma_\ell+r_p^2\gamma_\ell^2}
 {r_p\Lambda_\ell}\right]
 \Bigg\}Y_{\ell m}(\pi/2,0),\label{eq:source-Ae}\\[5pt]
 A^{\mathrm o}_{\ell m}
 &=\frac{16\pi}{\ell(\ell+1)\gamma_\ell}
 \left[-fU_G\Omega_G
 +\dot r_G(1+r_p\partial_{r_p})(U_G\Omega_G\dot r_G)
 -imr_p\dot r_GU_G\Omega_G^2\right]
 \partial_\theta Y_{\ell m}(\pi/2,0),\label{eq:source-Ao}\\[5pt]
 B^{\mathrm e}_{\ell m}
 &=\frac{8\pi fU_G(f^2-\dot r_G^2)}
 {(1+\gamma_\ell)\Lambda_\ell}Y_{\ell m}(\pi/2,0),
 \label{eq:source-Be}\\[5pt]
 B^{\mathrm o}_{\ell m}
 &=\frac{16\pi r_pU_G\Omega_G(f^2-\dot r_G^2)}
 {\ell(\ell+1)\gamma_\ell}\partial_\theta Y_{\ell m}(\pi/2,0).
 \label{eq:source-Bo}
\end{align}
\end{subequations}
\end{widetext}
We can substitute in this general expression the orbital functions~\eqref{ValsUOr} describing the geodesic motion we are focusing on. In this case, $U_G$, $\Omega_G$, $f$ and $\Lambda_\ell$ are evaluated at $r_p$, while $\dot r_G$ retains its dependence on $s_r$. Since the only dependence on $s_r$ comes through $\dot r_G$, and $\dot r_G^2$ does not depend on it, $B^{\mathrm{e/o}}_{\ell m}$ is independent of $s_r$, while the dependence of $A^{\mathrm{e/o}}_{\ell m}$ on $s_r$ only appears in the imaginary part. Using $Y_{\ell,-m}(\pi/2,0)=(-1)^mY_{\ell m}(\pi/2,0)$, and the same relation for $\partial_\theta Y_{\ell m}$, this leads to
\begin{equation}
 S_{\ell m}^{\mathrm{e/o}}(r_p,-1,r)
 =(-1)^m S_{\ell,-m}^{\mathrm{e/o}}(r_p,+1,r),
 \label{eq:source-branch-symmetry}
\end{equation}
which relates the two homoclinic branches at the same radius. Moreover, since $Y_{\ell m}(\pi/2,0)$ vanishes for $\ell+m$ odd and $\partial_\theta Y_{\ell m}(\pi/2,0)$ vanishes for $\ell+m$ even, an equatorial source only excites even-parity modes with $\ell+m$ even and odd-parity modes with $\ell+m$ odd.

We will extract the boundary waveforms from the time-domain asymptotic
expansions of the regular retarded RWZ solutions, and then express them
in terms of the orbital phase-space variables. The outgoing expansion at fixed
$u:=t-x$ and the ingoing expansion at fixed $v:=t+x$ take the
form~\cite[Secs.~VI and VII]{Martel:2005ir}
\begin{subequations}\label{eq:radiation-remainders}
\begin{align}
 \Psi_{\ell m}^{\mathrm{e/o}}(u+x(r),r)
 &=\Psi_{\ell m}^{\mathrm{e/o}\,\infty}(u)+O(r^{-1}),
 \label{eq:radiation-remainder-infinity}\\
 \Psi_{\ell m}^{\mathrm{e/o}}(v-x(r),r)
 &=\Psi_{\ell m}^{\mathrm{e/o}\,\mathcal H}(v)+O(r-2).
 \label{eq:radiation-remainder-horizon}
\end{align}
\end{subequations}
The leading terms define the radiation fields at future null infinity
and the future horizon.

The full sourced solution obeys these homogeneous boundary expansions
because the source~\eqref{sourceS} is confined to the particle trajectory.
Its radius is bounded above, leaving a vacuum neighborhood of infinity.
For a homoclinic orbit, $2<r<r_\star$ is also source-free.
For a plunge, the worldline reaches the horizon at the finite advanced
time $v_{\mathcal H}:=\lim_{r_p\to2^+}[t_G(r_p,1)+x(r_p)]$.
Every compact interval of $v$ excluding $v_{\mathcal H}$ therefore has
a source-free neighborhood of the horizon. The expansions are uniform
on compact intervals of the corresponding null time, with
this crossing time excluded for the plunge.

We now translate these expansions into phase space. Denote the inverse of $t_G(r_p,s_r)$ as 
\begin{align}\label{eq: inverse map q}
q^X(t):=(r_p(t),s_r(t))    
\end{align}
where $X \in \{\text{hom} ,\text{pl}\}$ denote the inverse of $t_G$ for either the homoclinic or plunging geodesic, with the homoclinic
branches joined at apoapsis. Substituting
Eq.~\eqref{eq:field-phase-space} into
Eqs.~\eqref{eq:radiation-remainders} and taking the corresponding radial
limits at fixed $u$ or $v$ gives
\begin{subequations}\label{eq:radiation-limits}
\begin{align}
 \Psi_{\ell m}^{\mathrm{e/o}\,\infty}(u)
 &=\lim_{r\to\infty}
 \left[e^{-im\phi_G(q)}R_{\ell m}^{\mathrm{e/o}}(q,r)\right]_{q=q(u+x(r))},
 \label{defPsiinf}\\
 \Psi_{\ell m}^{\mathrm{e/o}\,\mathcal H}(v)
 &=\lim_{r\to2^+}
 \left[e^{-im\phi_G(q)}R_{\ell m}^{\mathrm{e/o}}(q,r)\right]_{q=q(v-x(r))},
 \label{defPsiH}
\end{align}
\end{subequations}
where $X$ indices are dropped for simplicity.
These limits keep $u$ or $v$ fixed while the field radius $r$ varies,
so the corresponding Schwarzschild time is $t=u+x(r)$ or $t=v-x(r)$.
The orbital arguments of $R_{\ell m}^{\mathrm{e/o}}$ are evaluated at
the source state $q(t)$ at that time; the null curve is the sequence of
field points used to take the limit.

We decompose the asymptotic strain in terms of spin-weighted spherical harmonics as
\begin{equation}\label{eq:strain-decomposition}
 \lim_{\substack{r\to\infty\\u\ \mathrm{fixed}}}
 r(h_+-ih_\times)
 =\sum_{\ell m}h_{\ell m}^{\infty}(u)\,
 {}_{-2}Y_{\ell m}(\theta,\phi).
\end{equation}
The RWZ master functions carry the $(\ell,m)$ labels of the
even- and odd-parity tensor harmonics constructed from $Y^{\ell m}$.
To obtain the strain, we project the radiative angular metric onto the
complex polarization basis. The tensor-harmonic contractions derived in
Eqs.~\eqref{eq:tensor-spin-contractions} preserve $(\ell,m)$ and give
$\sqrt{D_\ell}/2{}_{-2}Y_{\ell m}$ in the even sector and
$-i\sqrt{D_\ell}/2{}_{-2}Y_{\ell m}$ in the odd sector, where
$D_\ell:=(\ell+2)(\ell+1)\ell(\ell-1)$.
The radiative metric
reconstruction~\cite[Eqs.~(6.13) and (7.4)]{Martel:2005ir}
then gives the following radiation amplitudes, with the same angular
dyad at both boundaries:
\begin{subequations}\label{eq:waveform-normalizations}
\begin{align}
 h_{\ell m}^{B}(w)
 &:=\varepsilon\frac{\sqrt{D_\ell}}{2}
 \left[\Psi_{\ell m}^{\mathrm e B}(w)
       \mp i\Psi_{\ell m}^{\mathrm o B}(w)\right],
 \label{eq:waveform as function of psi}\\
 w&:=\begin{cases}
 u,&B=\infty,\\
 v,&B=\mathcal H.
 \end{cases}
 \label{eq:normalized-strain}
\end{align}
\end{subequations}
The upper (minus) sign applies to $B=\infty$ and the lower
(plus) sign to $B=\mathcal H$. This sign choice follows from the
opposite signs of the odd-parity tensor harmonic in the infinity and
horizon reconstructions. The infinity expression agrees with
Eq.~(5.5) of Ref.~\cite{Kuchler:2025hwx}.
The factor $\varepsilon$ restores the mass-ratio dependence of the
physical perturbation. At the horizon these amplitudes describe the
ingoing radiation and determine the absorbed fluxes. 
The negative-$m$ modes
follow from $h_{\ell,-m}^{B}=(-1)^\ell (h_{\ell m}^{B})^*$.

\subsection{Frequency domain mode amplitudes}
\label{subsec:frequency}

We will construct the retarded solution of the RWZ equation in the frequency domain and extract its radiation amplitudes at infinity and
at the horizon. We will then recover the boundary waveforms by Fourier inversion.

Since the time range of both the plunging and the homoclinic geodesics spans the complete real line, the Fourier transform of a function of the orbital variables is defined over each geodesic separately. 
In the case of the homoclinic orbit, both $s_r =\pm1$ branches are necessary to cover the full time range of the geodesic.
We define the Fourier transform of a function $g(t)$ and its inverse as
\begin{subequations}\label{eq:fourier-convention}
\begin{align}
    \check g(\omega)
    &:= \int_{-\infty}^{\infty} g(t)\,e^{i\omega t}\dd t,
    \label{eq:definition-of-the-Fourier-transform}\\
    g(t)
    &= \frac{1}{2\pi}\int_{-\infty}^{\infty}
    \check g(\omega)\,e^{-i\omega t}\dd\omega.
    \label{eq:inverse-fourier}
\end{align}
\end{subequations}
When evaluated on-shell, the fields and sources of Eq.~\eqref{R-def} all have the form $\widetilde F(t)
    = F(r_p(t),s_r(t))\,e^{-im\phi_G(t)}$, 
where $F$ is a function on the phase space.
The Fourier transform of $\widetilde F$ eventually defines an $m$-shifted transform of $F$,
\begin{subequations}\label{eq:m-shifted-time}
\begin{align}
    \widehat{ F}(\omega)
    &= \int_{-\infty}^{\infty}
    F(r_p(t),s_r(t)) \,e^{i\omega t-im\phi_G(t)}\dd t.
    \label{eq:m-shifted-direct}
\end{align}
\end{subequations}
Any field-point argument is held fixed in this transform. In particular,
$\widehat R_{\ell m}^{\mathrm{e/o}}(\omega,r)
=\check\Psi_{\ell m}^{\mathrm{e/o}}(\omega,r)$ and
$\widehat S_{\ell m}^{\mathrm{e/o}}(\omega,r)
=\check{\widetilde S}_{\ell m}^{\mathrm{e/o}}(\omega,r)$.

On a geodesic, the map $t\mapsto(r_p,s_r)$ is a bijection, with inverse $t=t_G(r_p,s_r)$ and $dt=dr_p/\dot r_G(r_p,s_r)$ on each branch. Changing the integration variable from $t$ to $r_p$ in Eq.~\eqref{eq:m-shifted-direct} turns the $m$-shifted transform into an integral transform over phase space, whose form depends on the geodesic. On the homoclinic orbit, the branch $s_r=+1$ leaves $r_\star$ at $t\to-\infty$ and reaches the apoapsis $r_{\rm ap}$, where it joins the branch $s_r=-1$, which returns to $r_\star$ as $t\to+\infty$. Both branches are needed to cover the full time range, and
\begin{subequations}\label{eq:m-shifted-homoclinic}
\begin{align}
    &\widehat{ F}(\omega)
    = \sum_{s_r=\pm1}s_r \!
    \int_{r_\star}^{r_{\rm ap}} \!
    \frac{F(r_p,s_r)}{\dot r_G(r_p,s_r)}
    e^{i\omega t_G(r_p,s_r)-im\phi_G(r_p,s_r)}\dd r_p,
    \label{eq:m-shifted-homoclinic-direct}\\
    &F(r_p,s_r)
    = \frac{1}{2\pi}\int_{-\infty}^{\infty} 
    \widehat{ F}(\omega)\,
    e^{-i\omega t_G(r_p,s_r)+im\phi_G(r_p,s_r)}\dd \omega.
    \label{eq:m-shifted-homoclinic-inverse}
\end{align}
\end{subequations}
The critical plunge has a single branch, which we label $s_r=1$. 
It leaves $r_\star$ at $t\to-\infty$ and reaches the horizon $r_p\to2$ as $t\to+\infty$, so that
\begin{subequations}\label{eq:m-shifted-plunge}
\begin{align}
    \widehat{ F}(\omega)
    &= \int_{r_\star}^{2}
    \frac{F(r_p,1)}{\dot r_G(r_p,1)}
    e^{i\omega t_G(r_p,1)-im\phi_G(r_p,1)}\dd r_p,
    \label{eq:m-shifted-plunge-direct}\\
    F(r_p,1)
    &= \frac{1}{2\pi}\int_{-\infty}^{\infty}
    \widehat{ F}(\omega)\,
    e^{-i\omega t_G(r_p,1)+im\phi_G(r_p,1)}\dd \omega.
    \label{eq:m-shifted-plunge-inverse}
\end{align}
\end{subequations}
In Eq.~\eqref{eq:m-shifted-homoclinic-direct} the factor $s_r$ compensates the negative sign of $\dot r_G$ on the ingoing branch. In Eq.~\eqref{eq:m-shifted-plunge-direct} the negative radial velocity is accompanied by decreasing integration limits, so no additional sign appears. 
Because the source does not decay along the circular whirls at $r_p\to r_\star$, these transforms must be understood in the sense of distributions.

Applying the Fourier transform~\eqref{eq:definition-of-the-Fourier-transform} to Eq.~\eqref{RWZ}, or, equivalently, by applying an m-shifted transform to Eq. \eqref{RWZ-r_p},  we obtain the frequency domain RWZ equation
\begin{equation}\label{eq:RWZ-frequency-domain}
    \left[
    \partial_x^2+\omega^2-V_\ell^{\mathrm{e/o}}(r)
    \right]
    \widehat R_{\ell m}^{\mathrm{e/o}}(\omega,r)
    =
    \widehat{S}_{\ell m}^{\mathrm{e/o}}(\omega,r).
\end{equation}

The retarded Green function is built from the homogeneous solutions
$\widehat X_\ell^{\mathrm{e/o\,in}}(\omega,x)$ and
$\widehat X_\ell^{\mathrm{e/o\,up}}(\omega,x)$, which are purely
ingoing at the future horizon and purely outgoing at future null
infinity, respectively. We use $r=r(x)$ or $x=x(r)$  interchangeably as arguments in what follows. Suppressing the parity labels, we normalize them for real $\omega\neq0$ by
\begin{subequations}\label{eq:homogeneous-boundaries}
\begin{align}
    \widehat X_\ell^{\mathrm{in}}(\omega,x)
    &\sim e^{-i\omega x},
    && x\to-\infty,
    \label{eq:in-horizon}\\
    \widehat X_\ell^{\mathrm{in}}(\omega,x)
    &\sim A_\ell^{\mathrm{inc}}(\omega)e^{-i\omega x}
    +A_\ell^{\mathrm{ref}}(\omega)e^{i\omega x},
    && x\to+\infty,
    \label{eq:in-infinity}\\
    \widehat X_\ell^{\mathrm{up}}(\omega,x)
    &\sim e^{i\omega x},
    && x\to+\infty,
    \label{eq:up-infinity} \\
   \widehat X_\ell^{\mathrm{up}}(\omega,x)
    &\sim B_\ell^{\mathrm{ref}}(\omega)e^{-i\omega x}
    +B_\ell^{\mathrm{inc}}(\omega)e^{i\omega x},
    && x\to-\infty.
    \label{eq:up-horizon}
\end{align}
\end{subequations}
Their Wronskian is independent of $x$ and is the same in the two parity
sectors~\cite{Kuchler:2025hwx}. Evaluating it at infinity gives
\begin{align}\label{eq:wronskian}
 W_\ell(\omega)
 &:=\widehat X_\ell^{\mathrm{in}}(\omega,x)
 \partial_x\widehat X_\ell^{\mathrm{up}}(\omega,x)
 \nonumber\\
 &\quad-\widehat X_\ell^{\mathrm{up}}(\omega,x)
 \partial_x\widehat X_\ell^{\mathrm{in}}(\omega,x)
 =2i\omega A_\ell^{\mathrm{inc}}(\omega).
\end{align}
Evaluation at the horizon also yields
$B_\ell^{\mathrm{inc}}(\omega)=A_\ell^{\mathrm{inc}}(\omega)$.
Sec.~\ref{sec:robust} describes the efficient algorithm adopted to calculate these homogeneous solutions.

The retarded solution of Eq.~\eqref{eq:RWZ-frequency-domain} is
\begin{align}\label{eq:green-solution}
 \widehat R_{\ell m}^{\mathrm{e/o}}(\omega,x)
 &=\frac{\widehat X_\ell^{\mathrm{e/o\,up}}(\omega,x)}{W_\ell(\omega)}
 \nonumber\\
 &\quad\times\int_{-\infty}^{x}
 \widehat X_\ell^{\mathrm{e/o\,in}}(\omega,x')
 \widehat S_{\ell m}^{\mathrm{e/o}}(\omega,x')\dd x'
 \nonumber\\
 &\quad+\frac{\widehat X_\ell^{\mathrm{e/o\,in}}(\omega,x)}{W_\ell(\omega)}
 \nonumber\\
 &\quad\times\int_x^{\infty}
 \widehat X_\ell^{\mathrm{e/o\,up}}(\omega,x')
 \widehat S_{\ell m}^{\mathrm{e/o}}(\omega,x')\dd x'.
\end{align}
At infinity the first term supplies the
outgoing amplitude, while at the horizon the second term supplies the
ingoing amplitude. This identifies the ``frequency cores''
\begin{subequations}\label{eq:C-general}
\begin{align}
    C_{\ell m}^{\mathrm{e/o}\,\infty}(\omega)
    &:=\int_{-\infty}^{\infty}\widehat X_\ell^{\mathrm{e/o\,in}}(\omega,x)\,
    \widehat S_{\ell m}^{\mathrm{e/o}}(\omega,x)\dd x,
    \label{eq:C-infinity}\\
    C_{\ell m}^{\mathrm{e/o}\,\mathcal H}(\omega)
    &:=\int_{-\infty}^{\infty}\widehat X_\ell^{\mathrm{e/o\,up}}(\omega,x)\,
    \widehat S_{\ell m}^{\mathrm{e/o}}(\omega,x)\dd x.
    \label{eq:C-horizon}
\end{align}
\end{subequations}

We next express these cores directly in terms of the orbit. Inserting
the transform~\eqref{eq:m-shifted-direct} of the point-particle
source~\eqref{sourceS}, interchanging the time and radial integrations,
and using $dx=dr/f(r)$ gives
\begin{align}\label{eq:C-source-projection}
 C_{\ell m}^{\mathrm{e/o}\,B}(\omega)
 &=\int_{-\infty}^{\infty}dt\,e^{i\omega t-im\phi_G(t)}
 \nonumber\\
 &\hspace{-2em}\times\int_2^{\infty}dr\,
 \frac{\widehat X_\ell^{\mathrm{e/o\,in/up}}(\omega,x(r))}{f(r)}
 S_{\ell m}^{\mathrm{e/o}}(r_p(t),s_r(t),r).
\end{align}
The choice is $\mathrm{in}$ for $B=\infty$ and $\mathrm{up}$ for
$B=\mathcal H$. At fixed $t$, the radial delta function evaluates
the homogeneous solution at $r=r_p(t)$. Its derivative contributes
minus the radial derivative of $\widehat X/f$; it does not
differentiate the source coefficient $B_{\ell m}^{\mathrm{e/o}}(r_p)$.
Thus, following the source reduction in Sec.~V of
Ref.~\cite{Kuchler:2025hwx}, we obtain the kernel
\begin{align}\label{eq:kernel}
 K_{\ell m}^{\mathrm{e/o}\,B}(\omega,r_p,s_r)
 &:=\frac{A_{\ell m}^{\mathrm{e/o}}(r_p,s_r)}{f(r_p)}
 \widehat X_\ell^{\mathrm{e/o\,in/up}}(\omega,x_p)
 \nonumber\\
 &\quad-B_{\ell m}^{\mathrm{e/o}}(r_p)\frac{d}{dr_p}
 \left[\frac{\widehat X_\ell^{\mathrm{e/o\,in/up}}(\omega,x_p)}{f(r_p)}\right],
\end{align}
where $x_p:=x(r_p)$, and the solution $X_\ell^{\mathrm{in}}$ (resp.\ $X_\ell^{\mathrm{up}}$) is used for $B=\infty$ (resp.\ $B=\mathcal H$). Equation~\eqref{eq:C-source-projection} becomes
\begin{align}\label{eq: C as time integration}
 C_{\ell m}^{\mathrm{e/o}\,B}(\omega)
 &=\int_{-\infty}^{\infty}
 K_{\ell m}^{\mathrm{e/o}\,B}(\omega,r_p(t),s_r(t))
 \nonumber\\
 &\hspace{3em}\times e^{i\omega t-im\phi_G(t)}\dd t.
\end{align}
The frequency core $C^{e/o \, B}_{\ell m}(\omega)$ is therefore the $m$-shifted transform of the kernel over the phase-space. 
For the homoclinic orbit, the core reads
\begin{align}
 C_{\ell m}^{\mathrm{e/o}\,B}(\omega)
 &=\sum_{s_r=\pm1}s_r\int_{r_\star}^{r_{\rm ap}}
 \frac{K_{\ell m}^{\mathrm{e/o}\,B}(\omega,r',s_r)}{\dot r_G(r',s_r)}
 \nonumber\\
 &\hspace{3em}\times e^{i\omega t_G(r',s_r)-im\phi_G(r',s_r)}\dd r',
 \label{eq: Ccritnotopt}
\end{align}
while for the critical plunge
\begin{align}
 C_{\ell m}^{\mathrm{e/o}\,B}(\omega)
 &=\int_{r_\star}^{2}
 \frac{K_{\ell m}^{\mathrm{e/o}\,B}(\omega,r',1)}{\dot r_G(r',1)}
 \nonumber\\
 &\hspace{3em}\times e^{i\omega t_G(r',1)-im\phi_G(r',1)}\dd r'.
 \label{eq: Cplungenotopt}
\end{align}
Since the measure $dr'/\dot{r}_G$ explicitly exhibits a simple pole at the double root $r_\star$, these integrals must be understood in the sense of distributions; their singular part is extracted analytically in Sec.~\ref{sec:robust}. 

We can now recover the radiation fields. With the retarded prescription
and the boundary assumptions of Sec.~\ref{subsec:sources},
the Green-function solution~\eqref{eq:green-solution} and the
normalizations~\eqref{eq:homogeneous-boundaries} give
\begin{subequations}\label{eq:radiative-frequency-amplitudes}
\begin{align}
 \widehat R_{\ell m}^{\mathrm{e/o}}(\omega,x)
 &\sim\frac{C_{\ell m}^{\mathrm{e/o}\,\infty}(\omega)}{W_\ell(\omega)}
 e^{i\omega x}, &&x\to+\infty,
 \label{eq:radiative-frequency-infinity}\\
 \widehat R_{\ell m}^{\mathrm{e/o}}(\omega,x)
 &\sim\frac{C_{\ell m}^{\mathrm{e/o}\,\mathcal H}(\omega)}{W_\ell(\omega)}
 e^{-i\omega x}, &&x\to-\infty.
 \label{eq:radiative-frequency-horizon}
\end{align}
\end{subequations}
Since $\widehat R=\check\Psi$, we apply the ordinary inverse transform~\eqref{eq:inverse-fourier}. At infinity we set $t=u+x$,
so that $e^{-i\omega t}e^{i\omega x}=e^{-i\omega u}$.
At the horizon we set $t=v-x$, so that
$e^{-i\omega t}e^{-i\omega x}=e^{-i\omega v}$.
The radiation limits~\eqref{eq:radiation-limits} therefore give
\begin{equation}\label{eq:waveform formula}
 \Psi_{\ell m}^{\mathrm{e/o}\,B}(w)
 =\frac{1}{2\pi}\int_{-\infty}^{\infty}
 e^{-i\omega w}
 \frac{C_{\ell m}^{\mathrm{e/o}\,B}(\omega)}{W_\ell(\omega)}\dd \omega,
\end{equation}
where $w=u$ for $B=\infty$ and $w=v$ for $B=\mathcal H$.
This determines the boundary waveform from the source integrals
and the homogeneous radial solutions.

The final amplitudes $h_{\ell m}^{B}(w)$ are defined in  Eq.~\eqref{eq:waveform as function of psi}. Since $t_G$ parametrizes each complete reference geodesic, we may alternatively tabulate these amplitudes using $t_G(r_p,s_r)$ as
\begin{align}\label{phasespacewaveform}
    h_{\ell m}^{B}(r_p,s_r):=h_{\ell m}^{B}(t_G(r_p,s_r)). 
\end{align}
Evaluation along the inverse map then recovers
$h_{\ell m}^{B}(w)=h_{\ell m}^{B}(r_p(w),s_r(w))$.
This parametrization is applied to the boundary waveform after taking the radiation limit.

\section{Composite waveform amplitudes}
\label{sec:composite-waveforms}

The homoclinic and critical-plunge waveforms describe the two limiting
motions on either side of the transition between the final approach and the plunge. 
In this Section, we will construct the composite waveform obtained by consistently combining these two motions, and specify how to evaluate it from precomputed radiation data. Our derivation will be self-contained except for one time translation that needs to be supplied by the matched orbital solution of Paper~I~\cite{Barack:2026iej}.

\subsection{Time and azimuthal alignment}
\label{subsec:composite-alignment}

The homoclinic orbit approaches the unstable circular orbit at late
times, while the critical plunge approaches it at early times.
A composite construction combines the two descriptions and subtracts
their common circular contribution. For this subtraction, the
circular limits must agree in time and azimuthal phase. We therefore
determine the translations that relate the reference conventions of
Sec.~\ref{subsec:orbits} to a common circular motion.

As in \eqref{eq: inverse map q}, we reintroduce the label $X \in \{ \text{hom} ,\text{pl}\}$ to distinguish  the two geodesics.
Both have the same $E_\star$ and $L_\star$, and we suppress their
common parameter $r_\star$ when no confusion arises. 
The reference
functions $t_G^X$ and
$\phi_G^X$ defined in Sec.~\ref{subsec:orbits} are evaluated along the respective radial motions and branches. We take the azimuths unwrapped, i.e. functions in $\mathbb R$. The reference
functions $t_G^X$ and $\phi_G^X$ vanish at apoapsis for the homoclinic
orbit and at the light-ring, $r_p=3$, for the plunge. Write the
translated functions as $t^X:=\delta t^X+t_G^X$ and
$\phi^X:=\delta\phi^X+\phi_G^X$. An overall time translation and
azimuthal rotation remain free and we assign this freedom to the homoclinic orbit: given a choice of
$\delta t^{\mathrm{hom}}$ and $\delta\phi^{\mathrm{hom}}$, we seek
the corresponding plunge translations.

These translations determine the conventions of the radiation
fields obtained in Sec.~\ref{subsec:frequency}. 
Denote their modes at future null infinity by
$\bar h_{\ell m}^{X}(u;r_\star)$, where $u=t-x$ and we introduce the bar to emphasize that the amplitude is computed for the reference geodesic origins. We suppress the boundary
label $\infty$. Stationarity and axial symmetry give the translated
modes
\begin{equation}
 h_{\ell m}^{X}(u)
 := \, e^{-im\delta\phi^{X}}
 \bar h_{\ell m}^{X}(u-\delta t^{X};r_\star).
 \label{eq:composite-geodesic-shifts}
\end{equation}
The azimuthal sign
follows from $e^{-im\phi_G}$ in Eq.~\eqref{eq:field-phase-space}.
With the Fourier convention of Eqs.~\eqref{eq:fourier-convention},
the corresponding frequency-domain factor is
$e^{i\omega\delta t^X-im\delta\phi^X}$.

To compare the two orbital descriptions, introduce Mino time by
$d\tau=r_p^2d\lambda$, where $\tau$ is proper time. We fix $\lambda=0$ at separatrix crossing as a convention. 
Let $\lambda_{\rm ap}$ denote the homoclinic apoapsis time and $\lambda_{\rm LR}^{G}$ the time when the reference plunge crosses $r_p=3$. 
Angular-momentum conservation gives
$d\phi_G/d\lambda=r_p^2(d\phi_G/d\tau)=L_\star$ on both
Schwarzschild geodesics. Integrating with their reference azimuthal
origins yields
\begin{subequations}\label{eq:composite-mino-azimuths}
\begin{align}
 \phi_G^{\mathrm{hom}}(\lambda)
 &=L_\star(\lambda-\lambda_{\rm ap}),
 \label{eq:composite-mino-hom}\\
 \phi_G^{\mathrm{pl}}(\lambda)
 &=L_\star(\lambda-\lambda_{\rm LR}^{G}).
 \label{eq:composite-mino-pl}
\end{align}
\end{subequations}
At leading order the same constant angular momentum governs the
azimuthal motion throughout the transition. We therefore align the
two radial descriptions with a single azimuthal evolution by imposing
$\phi^{\mathrm{hom}}(\lambda)=\phi^{\mathrm{pl}}(\lambda)$.
The terms proportional to $\lambda$ cancel, leaving
\begin{equation}
 \delta\phi^{\mathrm{pl}}-L_\star\lambda_{\rm LR}^{G}
 =\delta\phi^{\mathrm{hom}}-L_\star\lambda_{\rm ap}.
 \label{eq:composite-common-azimuth}
\end{equation}
Since the two azimuths have the same slope, equality at one Mino
time ensures equality for all $\lambda$.

The time functions have different radial dependence, but their
circular limits must describe the same clock. As established in
Sec.~\ref{subsec:orbits}, $t_G^X$ and $\phi_G^X$ diverge
logarithmically at $r_p=r_\star$, while their combination
$t_G^X-\phi_G^X/\Omega_\star$ is finite. Define the offsets
\begin{subequations}\label{eq:composite-clock-offsets}
\begin{align}
 c^{\mathrm{hom}}(r_\star)
 &:=\lim_{r_p\to r_\star^+}
 \left[t_G^{\mathrm{hom}}(r_p,-1)
 -\frac{\phi_G^{\mathrm{hom}}(r_p,-1)}{\Omega_\star}\right],
 \label{eq:composite-clock-hom}\\
 c^{\mathrm{pl}}(r_\star)
 &:=\lim_{r_p\to r_\star^-}
 \left[t_G^{\mathrm{pl}}(r_p,1)
 -\frac{\phi_G^{\mathrm{pl}}(r_p,1)}{\Omega_\star}\right].
 \label{eq:composite-clock-pl}
\end{align}
\end{subequations}
The first limit uses the late, ingoing homoclinic branch,
$s_r=-1$, and the second the early plunge branch, $s_r=1$.
They correspond to $\lambda-\lambda_{\rm ap}\to+\infty$ and
$\lambda-\lambda_{\rm LR}^{G}\to-\infty$, respectively.
The offsets can be evaluated from
Eqs.~\eqref{eq:orbital-primitives}.

In each of these limits,
$t_G^X=\phi_G^X/\Omega_\star+c^X+o(1)$.
Substitution of Eqs.~\eqref{eq:composite-mino-azimuths} gives
\begin{subequations}\label{eq:composite-circular-clocks}
\begin{align}
 t^{\mathrm{hom}}(\lambda)
 &=\delta t^{\mathrm{hom}}+c^{\mathrm{hom}}
 \nonumber\\
 &\quad+\frac{L_\star}{\Omega_\star}(\lambda-\lambda_{\rm ap})+o(1),
 \label{eq:composite-circular-clock-hom}\\
 t^{\mathrm{pl}}(\lambda)
 &=\delta t^{\mathrm{pl}}+c^{\mathrm{pl}}
 \nonumber\\
 &\quad+\frac{L_\star}{\Omega_\star}
 (\lambda-\lambda_{\rm LR}^{G})+o(1).
 \label{eq:composite-circular-clock-pl}
\end{align}
\end{subequations}
After dropping the vanishing remainders, each expression gives
the time along its limiting circular motion as an affine function
of $\lambda$. These functions have the same slope
$L_\star/\Omega_\star$. To identify them with a single circular
clock, we equate their constant terms. Together with
Eq.~\eqref{eq:composite-common-azimuth}, this gives
\begin{subequations}\label{eq:composite-plunge-shifts}
\begin{align}
 \delta\phi^{\mathrm{pl}}
 &=\delta\phi^{\mathrm{hom}}
 +L_\star(\lambda_{\rm LR}^{G}-\lambda_{\rm ap}),
 \label{eq:composite-plunge-phase}\\
 \delta t^{\mathrm{pl}}
 &=\delta t^{\mathrm{hom}}
 +\frac{L_\star}{\Omega_\star}(\lambda_{\rm LR}^{G}-\lambda_{\rm ap})
 +c^{\mathrm{hom}}-c^{\mathrm{pl}}.
 \label{eq:composite-plunge-time}
\end{align}
\end{subequations}
The first equation fixes the azimuthal rotation between the two
reference origins. The second converts their Mino-time separation
to circular coordinate time and accounts for the different clock
offsets. These conditions identify the limiting circular clocks;
the full time functions differ away from the circular limits.

Define the co-rotating phase offsets
\begin{equation}
 \phi_\star^X
 :=\delta\phi^X-\Omega_\star(\delta t^X+c^X).
 \label{eq:composite-circular-phase}
\end{equation}
In the respective circular limits,
$\phi^X-\Omega_\star t^X\to\phi_\star^X$.
Substituting Eqs.~\eqref{eq:composite-plunge-shifts} gives in particular 
$\phi_\star^{\mathrm{hom}}=\phi_\star^{\mathrm{pl}}$:
the two limiting circular motions have the same co-rotating azimuth at a common Schwarzschild time. 

The origins of homoclinic time and azimuth can be further fixed in terms of the inspiral. At separatrix crossing,  the corresponding
time and azimuth are $t_p(0)$ and $\phi_p(0)$. The pair $(r_\star,\psi_{r\star})$ selects the homoclinic point
with radius
$r_p^\star:=(6+2e_\star)/(1+e_\star\cos\psi_{r\star})$
and branch $s_{r\star}$, as defined in Sec.~\ref{subsec:orbits}.
Here $r_\star$ labels the orbit and $r_p^\star$ is the radius
at crossing. For $r_p^\star>r_\star$, requiring the translated
final-approach geodesic to have the inspiral time and azimuth at
this point gives
\begin{subequations}\label{eq:composite-approach-shifts}
\begin{align}
 \delta t^{\mathrm{hom}}
 &:=t_p(0)-t_G^{\mathrm{hom}}(r_p^\star,s_{r\star}),
 \label{eq:composite-approach-time}\\
 \delta\phi^{\mathrm{hom}}
 &:=\phi_p(0)-\phi_G^{\mathrm{hom}}(r_p^\star,s_{r\star}).
 \label{eq:composite-approach-phase}
\end{align}
\end{subequations}
Evaluating Eq.~\eqref{eq:composite-mino-hom} at $\lambda=0$
also gives
$\lambda_{\rm ap}=-\phi_G^{\mathrm{hom}}(r_p^\star,s_{r\star})/L_\star$.
Furthermore, the transition matching of Paper~I~\cite{Barack:2026iej} fixes the Mino-time shift of the reference critical plunge relative to the final approach. Evaluating the resulting plunge geodesic at
$r_p=3$ determines its light-ring crossing time
$\lambda_{\rm LR}^{G}$, and hence the interval
$\lambda_{\rm LR}^{G}-\lambda_{\rm ap}$ entering
Eqs.~\eqref{eq:composite-plunge-shifts}. These conditions anchor the leading final-approach geodesic. Equation~\eqref{eq:composite-geodesic-shifts} then expresses both reference waveforms in the time and azimuthal conventions of the inspiral.

\subsection{Common circular contribution}
\label{subsec:composite-circular}

We now construct the radiation from the common unstable circular orbit asymptotic to both the homoclinic and plunging geodesics. Denote its
orbital phase offset by
$\phi_\star:=\phi_\star^{\mathrm{hom}}=\phi_\star^{\mathrm{pl}}$.
The corresponding waveform at future null infinity is
\begin{equation}
 h_{\ell m}^{\star}(u)
 :=\varepsilon\mathcal H_{\ell m}^{\star}(r_\star)
 e^{-im(\Omega_\star u+\phi_\star)},
 \label{eq:composite-circular-mode}
\end{equation}
where $\mathcal H_{\ell m}^{\star}$ is the complex amplitude per
unit mass ratio for a circular source with $\phi_G=\Omega_\star t$.

The amplitude follows from the kernels of Eq.~\eqref{eq:kernel}.
At $r_p=r_\star$, the radial velocity vanishes, so the kernels
are independent of $s_r$; we set $s_r=1$.
For the circular source, the kernel is constant in time and the
Fourier transform of $e^{-im\Omega_\star t}$ gives
$2\pi\delta(\omega-m\Omega_\star)$.
Using the inverse transform~\eqref{eq:waveform formula} and the
strain reconstruction~\eqref{eq:waveform as function of psi}
therefore gives, for $m\ne0$,
\begin{align}
 \mathcal H_{\ell m}^{\star}(r_\star)
 &=\frac{\sqrt{D_\ell}}{2}
 \Biggl[
 \frac{K_{\ell m}^{\mathrm e\,\infty}(m\Omega_\star,r_\star,1)}
 {W_\ell(m\Omega_\star)}
 \nonumber\\
 &\hspace{3em}
 -i\frac{K_{\ell m}^{\mathrm o\,\infty}(m\Omega_\star,r_\star,1)}
 {W_\ell(m\Omega_\star)}
 \Biggr].
 \label{eq:composite-circular-amplitude}
\end{align}
Here $W_\ell$ is the common Wronskian of the two parity sectors
defined in Eq.~\eqref{eq:wronskian}.
The equatorial selection rule leaves only the even term when
$\ell+m$ is even and only the odd term when $\ell+m$ is odd.
The circular $m=0$ sector is stationary and has no radiative
$1/r$ strain at this order, so $\mathcal H_{\ell0}^{\star}=0$.

Both reference geodesics have the same limiting circular kernel.
To determine their phases, start from the clock-offset
definitions~\eqref{eq:composite-clock-offsets}, which give
$t_G^X-\phi_G^X/\Omega_\star\to c^X$ in the respective circular
limits. Thus the reference circular motion has
$\phi_G^X=\Omega_\star t_G^X-\Omega_\star c^X+o(1)$.
Since $\mathcal H_{\ell m}^{\star}$ was computed for zero orbital
phase offset, the corresponding reference waveform carries the
phase factor $e^{-im\Omega_\star(u-c^X)}$.

The time translation in Eq.~\eqref{eq:composite-geodesic-shifts}
replaces $u$ by $u-\delta t^X$, while the azimuthal translation
multiplies the mode by $e^{-im\delta\phi^X}$. Their combined
effect on the circular phase factor is
\begin{align}
 &e^{-im\delta\phi^X}
 e^{-im\Omega_\star(u-\delta t^X-c^X)}
 \nonumber\\
 &\quad=e^{-im[\Omega_\star u+\delta\phi^X
                   -\Omega_\star(\delta t^X+c^X)]}
 \nonumber\\
 &\quad=e^{-im(\Omega_\star u+\phi_\star^X)},
 \label{eq:translated-circular-phase-factor}
\end{align}
where the last equality uses
Eq.~\eqref{eq:composite-circular-phase}.
The alignment in Sec.~\ref{subsec:composite-alignment} sets
$\phi_\star^{\mathrm{hom}}=\phi_\star^{\mathrm{pl}}=\phi_\star$.
Both translated waveforms therefore approach the circular mode
of Eq.~\eqref{eq:composite-circular-mode}:
\begin{subequations}\label{eq:composite-circular-limits}
\begin{align}
 h_{\ell m}^{\mathrm{hom}}(u)
 &\longrightarrow h_{\ell m}^{\star}(u),
 &&u\to+\infty,
 \label{eq:composite-limit-hom}\\
 h_{\ell m}^{\mathrm{pl}}(u)
 &\longrightarrow h_{\ell m}^{\star}(u),
 &&u\to-\infty.
 \label{eq:composite-limit-pl}
\end{align}
\end{subequations}
This common circular mode, with its amplitude and phase fixed,
is the overlap contribution to be subtracted when combining the
two geodesic waveforms.

\subsection{Composite modes and their evaluation}
\label{subsec:composite-evaluation}

We propose the composite modes
\begin{equation}
 h_{\ell m}^{\mathrm{comp}}(u)
 :=h_{\ell m}^{\mathrm{hom}}(u)
 +h_{\ell m}^{\mathrm{pl}}(u)-h_{\ell m}^{\star}(u).
 \label{eq:composite-waveform}
\end{equation}
The subtraction removes the common circular contribution counted
twice. In the final-approach limit, the plunge contribution reduces
to this circular waveform; in the late plunge limit, the homoclinic
contribution does so. Equation~\eqref{eq:composite-waveform} therefore
recovers the corresponding geodesic waveform in each limit, while
retaining both departures from circular motion through the
transition. The critical-plunge waveform already contains the ringdown.

Equation~\eqref{eq:composite-waveform} is a matched waveform ansatz.
Linearity of the RWZ equation allows radiation fields to be added,
but does not identify the sum of their sources with a point particle
on the composite orbit. In particular, uniform accuracy relative to
the retarded waveform sourced by the matched inspiral--transition--plunge
trajectory has not been established.

The construction preserves the separation between precomputation (offline step) and
waveform evaluation (online step) of
Refs.~\cite{Miller:2020bft,Kuchler:2025hwx}. For each required $r_\star$, the
precomputation stores $\bar h_{\ell m}^{\mathrm{hom}}$,
$\bar h_{\ell m}^{\mathrm{pl}}$, $\mathcal H_{\ell m}^{\star}$,
and the clock offsets $c^{\mathrm{hom}}$ and $c^{\mathrm{pl}}$.
All RWZ solves and inverse Fourier transforms belong to the offline step. The subsequent online evaluation consists of the following operations:
\begin{enumerate}
 \item Choose $\varepsilon$ and $r_\star$. Set the crossing phase
 $\psi_{r\star}$ and branch $s_{r\star}$, and fix $t_p(0)$ and
 $\phi_p(0)$. Supply the matched interval
 $\lambda_{\rm LR}^{G}-\lambda_{\rm ap}$ from Paper~I and compute the
 translations using
 Eqs.~\eqref{eq:composite-approach-shifts} and
 \eqref{eq:composite-plunge-shifts}.
 \item At each requested retarded time $u$, evaluate the two
 radiation tables at $u-\delta t^{\mathrm{hom}}$ and
 $u-\delta t^{\mathrm{pl}}$, respectively, and apply
 Eq.~\eqref{eq:composite-geodesic-shifts}.
 \item Form the composite waveform~\eqref{eq:composite-waveform} using the subtraction~\eqref{eq:composite-circular-mode}, and reconstruct the strain
 using Eq.~\eqref{eq:strain-decomposition}.
\end{enumerate}

If the data sets are stored in phase space as in
Eq.~\eqref{phasespacewaveform}, each evaluation uses its own inverse
geodesic time map. Explicitly, denoting the inverse of $t_G$ by $q^X (t_G)$ as in Eq. \eqref{eq: inverse map q}, the arguments of the two data sets are then
$q_G^{\mathrm{hom}}(u-\delta t^{\mathrm{hom}})$, $q_G^{\mathrm{pl}}(u-\delta t^{\mathrm{pl}})$. These are parametrizations of radiation data already extracted at
null infinity. No switching time is required.

The Mino-time separation between the homoclinic apoapsis and the light-ring crossing of the reference plunge, $\lambda_{\rm LR}^{G}-\lambda_{\rm ap}$, is fixed by the transition matching of Paper I. It depends on the transition energy excess accumulated after separatrix crossing, which determines the radial velocity through the transition. For a generic crossing phase, Paper I evaluates this excess from the local self-force along the final-approach segment. The complete-homoclinic flux balance considered here supplies this quantity only in the limiting case of a full radial excursion.

For a complete inspiral--merger--ringdown model, the inspiral radiation must also be matched to the final-approach waveform with the same time and azimuthal origins. This matching is not considered in this work.  

\section{Numerically robust formulation}
\label{sec:robust} 

We will separate the circular-whirl contribution before numerical Fourier inversion, then treat the horizon and apoapsis endpoints of the remaining radial integrals. These steps preserve the retarded solution while avoiding cancellations between separately large or indefinitely oscillating terms.

\subsection{Circular whirls and the Fourier spectrum}
\label{subsec:whirl}

Both reference geodesics approach the unstable circular orbit as
$t_G\to-\infty$. The homoclinic orbit returns to it as $t_G\to+\infty$.
Each asymptotic whirl contributes at the frequency $\omega_\star:=m\Omega_\star$.
We will extract these contributions from the frequency core
of Eq.~\eqref{eq: C as time integration} before performing the inverse
transform~\eqref{eq:waveform formula}. We consider $4<r_\star<6$ and
$m\ne0$, and suppress the multipole, parity and radiation-boundary labels since the arguments apply generically.

We start by factoring the circular phase out of the source. With
$\nu:=\omega-\omega_\star$, the integrand in
Eq.~\eqref{eq: C as time integration} is $H(\omega,t)e^{i\nu t}$, where
$H(\omega,t)$ denotes the value along the geodesic of
\begin{equation}
 H(\omega,r,s_r):=K(\omega,r,s_r)
 e^{im[\Omega_\star t_G(r,s_r)-\phi_G(r,s_r)]}.
 \label{eq:H-definition}
\end{equation}
The kernel~\eqref{eq:kernel} is smooth at $r_\star$ and tends to the
same circular value on either branch as $\dot r_G\to0$. By
Eqs.~\eqref{eq:t_G and phi_G formulae}, the radial
derivative of $\Omega_\star t_G-\phi_G$ is
$(\Omega_\star-\Omega_G)/\dot r_G$. Both numerator and denominator
vanish linearly at $r_\star$ by
Eqs.~\eqref{eq:angular-velocity} and~\eqref{eq:radial-velocity}.
Thus $H$ has a finite radial derivative at $r_\star$. The simple zero of
$\dot r_G$ also implies that $r_p(t)-r_\star$ decays exponentially in
$|t|$, so $H$ approaches its circular value exponentially on each branch.
With the time and azimuthal origins of Sec.~\ref{subsec:orbits}, we
denote the limiting values of $\phi_G-\Omega_\star t_G$ by
$\varphi_0$ in the past of the plunge and by $\varphi_0^-$ and
$\varphi_0^+$ in the past and future of the homoclinic orbit.

To keep track of the two ends of the Fourier integral, we first restrict
it to a finite interval $[t_1,t_2]$. We use the Cauchy principal value
in the frequency variable $\nu$, defined for a Schwartz test function
$\eta$ by
\begin{equation}
\int_{-\infty}^{+\infty} \operatorname{PV}\left(\frac{1}{\nu}\right) \eta(\nu)\dd\nu:=\lim_{\epsilon\to0^+}\int_{|\nu|>\epsilon}
       \frac{\eta(\nu)}{\nu}\dd\nu .
 \label{eq:whirl-pv}
\end{equation}
Using $\partial_t e^{i\nu t}=i\nu e^{i\nu t}$ and integrating by
parts at fixed $\omega$ gives
\begin{align}
 \int_{t_1}^{t_2} H(\omega,t)e^{i\nu t}\dd t
 &=i\operatorname{PV}\!\left(\frac{1}{\nu}\right)
 \biggl\{\int_{t_1}^{t_2}\partial_t H(\omega,t)e^{i\nu t}\dd t
 \nonumber\\[-1pt]
 &\hspace{3.9em}
 -\left[H(\omega,t)e^{i\nu t}\right]_{t_1}^{t_2}\biggr\}.
 \label{eq:integration-by-parts}
\end{align}
The expression in braces vanishes at $\nu=0$ on every finite interval.
The common principal-value prescription allows us to take the limits
of the integral and the boundary terms separately.

On each radial branch, $\partial_t H\,dt=\partial_r H\,dr$ along the
motion. Using the integration limits of Eqs.~\eqref{eq: Ccritnotopt}
and~\eqref{eq: Cplungenotopt}, we define the contribution to the
spectrum $C/W$ from the differentiated kernel by
\begin{align}
 &\alpha(\omega,s_r,r_1,r_2)\nonumber\\[-1pt]
 &\quad:=\frac{s_r}{W(\omega)}\int_{r_1}^{r_2}
 \partial_{r'}H(\omega,r',s_r)\,e^{i\nu t_G(r',s_r)}\dd r'.
 \label{eq: def of alpha}
\end{align}
For the plunge, $\alpha^{\rm pl}(\omega):=\alpha(\omega,1,r_\star,2)$.
For the homoclinic orbit,
$\alpha^{\rm hom}(\omega):=\sum_{s_r=\pm1}
\alpha(\omega,s_r,r_\star,r_{\rm ap})$.
The integration by parts has removed the factor $1/\dot r_G$ from the
radial amplitude. 
At homoclinic apoapsis, the two branches share
$t_G=\phi_G=0$ and $\dot r_G=0$. Their kernels therefore agree by
Eqs.~\eqref{eq:source-coefficients} and~\eqref{eq:kernel}, and the
upper time endpoint of the outgoing branch cancels the lower time
endpoint of the ingoing branch.

It remains to take the limits at the circular orbit in
Eq.~\eqref{eq:integration-by-parts}. With the Fourier convention
of Eqs.~\eqref{eq:fourier-convention}, damping the integrand by
$e^{-\epsilon|t|}$ and sending $\epsilon\to0^+$ gives the half-line
transforms
\begin{subequations}\label{eq:half-line-identities}
\begin{align}
 \int_{-\infty}^0 e^{i\nu t}\dd t
 &=\pi\delta(\nu)-i\operatorname{PV}\!\left(\frac1\nu\right),
 \label{eq:past-transform}\\
 \int_0^{\infty} e^{i\nu t}\dd t
 &=\pi\delta(\nu)+i\operatorname{PV}\!\left(\frac1\nu\right).
 \label{eq:future-transform}
\end{align}
\end{subequations}
Comparing these transforms with the integrals over $[-T,0]$ and
$[0,T]$, respectively, gives the boundary limits
\begin{equation}
 \lim_{T\to\infty}
 (\pm i)e^{\mp i\nu T}\operatorname{PV}\!\left(\frac1\nu\right)
 =\pi\delta(\nu).
 \label{eq:whirl-boundary-limits}
\end{equation}
The upper sign is the past endpoint and the lower sign is the future
endpoint. The exponentially decaying part of $H$ drops out in this
limit. The delta function evaluates the remaining circular kernel at
$\omega=\omega_\star$.

Let $K_\star:=K(\omega_\star,r_\star,1)$ denote the common circular kernel
of Sec.~\ref{subsec:composite-circular}. The two homoclinic endpoints
contribute the sum
\begin{equation}
 K_\star^{\rm hom}:=K_\star
 \bigl(e^{-im\varphi_0^-}+e^{-im\varphi_0^+}\bigr).
 \label{eq:circular-D}
\end{equation}
Adding the surviving boundary terms to the radial integrals gives the
plunge and homoclinic spectra,
\begin{subequations}\label{eq:whirl-spectra}
\begin{align}
 \frac{C^{\rm pl}(\omega)}{W(\omega)}
 &=i\alpha^{\rm pl}(\omega)\operatorname{PV}\!\left(\frac1\nu\right)
 +\pi\frac{K_\star e^{-im\varphi_0}}{W(\omega_\star)}\delta(\nu),
 \label{eq: what we compute for the plunge}\\
 \frac{C^{\rm hom}(\omega)}{W(\omega)}
 &=i\alpha^{\rm hom}(\omega)\operatorname{PV}\!\left(\frac1\nu\right)
 +\pi\frac{K_\star^{\rm hom}}{W(\omega_\star)}\delta(\nu).
 \label{eq: what we compute for the last approach}
\end{align}
\end{subequations}
The strength of the principal-value pole follows directly from
Eq.~\eqref{eq: def of alpha}. At $\omega=\omega_\star$ the exponential
is unity, so each oriented integral gives its final value of $H/W_\ell$
minus its initial value. This yields
\begin{subequations}\label{eq:alpha-circular-identities}
\begin{align}
 \alpha^{\rm pl}(\omega_\star)
 &=-\frac{K_\star}{W(\omega_\star)}e^{-im\varphi_0},
 \label{eq:alpha-plunge-line}\\
 \alpha^{\rm hom}(\omega_\star)
 &=\frac{K_\star}{W(\omega_\star)}
 \bigl(e^{-im\varphi_0^+}-e^{-im\varphi_0^-}\bigr).
 \label{eq:alpha-homoclinic-line}
\end{align}
\end{subequations}

For the inverse transform we subtract a function with the same pole
and a known time dependence. For $\sigma>0$, the Fourier transform
of a modulated hyperbolic tangent is
\begin{equation}
 \mathcal F\!\left[\tanh(\sigma t)e^{-i\omega_\star t}\right](\omega)
 =\operatorname{PV}\!\left[\frac{i\pi}
 {\sigma\sinh(\pi\nu/(2\sigma))}\right].
 \label{eq:tanh-transform}
\end{equation}
Its pole has coefficient $2i$, so subtracting one half of this transform
times $\alpha(\omega_\star)$ gives the regular spectrum for either
geodesic,
\begin{equation}
 \mathcal S_{\rm reg}(\omega;\sigma):=
 \frac{i\alpha(\omega)}{\nu}
 -\frac{i\pi\alpha(\omega_\star)}
 {2\sigma\sinh(\pi\nu/(2\sigma))}.
 \label{eq:regular-spectrum}
\end{equation}
Here $\alpha$ is taken for the chosen orbit. The singular parts cancel,
and the difference extends continuously to $i\alpha'(\omega_\star)$ at
$\nu=0$. This is the spectrum we invert numerically.
For $X=\mathrm{pl},\mathrm{hom}$, denote its inverse transform by
\begin{equation}
 \Psi_{\rm reg}^{X}(w;\sigma):=\frac{1}{2\pi}
 \int_{-\infty}^{\infty}
 e^{-i\omega w}\mathcal S_{\rm reg}^{X}(\omega;\sigma)\dd\omega .
 \label{eq:whirl-regular-inverse}
\end{equation}
Restoring the hyperbolic tangent and the circular line in
Eqs.~\eqref{eq:whirl-spectra}, and using
Eqs.~\eqref{eq:alpha-circular-identities}, gives the two waveforms
\begin{subequations}\label{eq:whirl-waveforms}
\begin{align}
 \Psi^{\rm pl}(w)
 &=\Psi_{\rm reg}^{\rm pl}(w;\sigma)\nonumber\\[-1pt]
 &\quad+\frac{K_\star e^{-i(\omega_\star w+m\varphi_0)}}{2W(\omega_\star)}
 \bigl[1-\tanh(\sigma w)\bigr],
 \label{eq: IFT for the plunge}\\
 \Psi^{\rm hom}(w)
 &=\Psi_{\rm reg}^{\rm hom}(w;\sigma)
 +\frac{K_\star e^{-i\omega_\star w}}{2W(\omega_\star)}
 \nonumber\\[-1pt]
 &\quad\times\Bigl\{e^{-im\varphi_0^-}\bigl[1-\tanh(\sigma w)\bigr]
 \nonumber\\[-1pt]
 &\hspace{3.9em}+e^{-im\varphi_0^+}\bigl[1+\tanh(\sigma w)\bigr]\Bigr\}.
 \label{eq: IFT for the last approach}
\end{align}
\end{subequations}
The analytic terms recover the past circular wave on both orbits.
In the future the plunge term vanishes and the homoclinic term carries the phase $\varphi_0^+$. The positive real parameter $\sigma$ sets the width of the subtracted transition, and cancels from the full waveform because Eq.~\eqref{eq:tanh-transform} is inverted exactly. 
Thus, Eqs.~\eqref{eq: IFT for the plunge} and~\eqref{eq: IFT for the last approach} are formally independent of $\sigma$. 
In numerical calculations, the waveforms are independent of $\sigma$ up to numerical errors. 
The transition function $1 \pm \tanh(\sigma w)$ varies the weight attributed to the oscillating term near $w=0$, and its width is controlled by the parameter $\sigma$.

At large detuning $|\omega-\omega_\star|$, the magnitude of the subtraction
term in Eq.~\eqref{eq:regular-spectrum} decays as
$\exp[-\pi|\omega-\omega_\star|/(2\sigma)]$. Increasing $\sigma$ therefore
broadens the frequency band needed for the numerical inversion.  Decreasing $\sigma$, on the other hand, narrows the spectral
feature around $\omega_\star$ and can require a finer frequency spacing
$\Delta\omega$ to resolve it. We therefore choose $\sigma$ so that the
frequency grid resolves this feature and the subtraction term is negligible
at both frequency cutoffs.
As discussed in Sec. \ref{sec:numerical validation}, we found that $\sigma=1/20$ for critical plunges and $\sigma=1/100$ for homoclinic orbits is a good compromise for all modes and eccentricities considered.

\subsection{Solutions of the homogeneous RWZ equation}
\label{subsec:homogenous-RWZ-equation} 
We briefly describe here the numerical algorithm used to solve the homogeneous RWZ equation
\begin{equation}\label{eq:homogenous-RWZ-frequency-domain}
    \left[
    \partial_x^2+\omega^2-V_\ell^{\mathrm{e/o}}(r)
    \right]
   \widehat X_\ell^{\mathrm{e/o\,in/up}}(\omega,r)
    =
    0.
\end{equation}
which is implemented in the Mathematica package~\textsc{HSCSolverHomogeneousRWZ}~\cite{HSCSolverHomogeneousRWZ}.
As a first step, we consider the ansatz proposed by Zengino\u{g}lu~\cite{Zenginoglu:2011jz} 
\begin{equation}
\widehat X_\ell^{\mathrm{e/o\,in/up}}(\omega,r) = e^{\pm i \omega x(r)} \mathcal{\widehat X}_\ell^{\mathrm{e/o\,in/up}}(\omega,r) \ , \label{eq:ansatzHST}
\end{equation}
where the plus (minus) sign refers to $\widehat X_\ell ^{\mathrm{e/o\,up}}$ ($\widehat X_\ell^{\mathrm{e/o\,in}}$). By plugging Eq.~\eqref{eq:ansatzHST} into Eq.~\eqref{eq:homogenous-RWZ-frequency-domain}, the transformed RWZ homogeneous equation in $r$ coordinate can be written as
\begin{equation} \label{eq:transformed-homogeneous-RWZ}
  \bigg[ f(r)^2 \frac{\dd^2}{\dd r^2} + \frac{2 f(r)}{r^2} (1 \pm i \omega r^2)\frac{\dd}{\dd r} - V_\ell^{\mathrm{e/o}}(r) \bigg] \mathcal{\widehat X}_\ell^{\mathrm{e/o\,in/up}} = 0.
\end{equation}
For the remainder of this Section, the parity label $\mathrm{e/o}$ and explicit $\omega$ dependence are dropped to ease notation. It is understood that the homogeneous solutions depend on the parity and frequency of the perturbation. As a first step, we can construct a functional basis using Frobenius series expansions near the regular singularity $r =2$, defined as
\begin{equation}
    \mathcal{\widehat X}_\ell^{\mathrm{hor,\pm}}(r) = \displaystyle\sum_{n=0}^{\infty} a^\pm_n (r-2)^n \ . \label{eq:series-near-horizon}
\end{equation}
Likewise, a functional basis near the irregular singularity at infinity is given by
\begin{equation}
    \mathcal{\widehat X}_\ell^{\mathrm{inf,\pm}}(r) = \displaystyle\sum_{n=0}^{\infty} \frac{b^\pm_n}{r^n} \ , \label{eq:series-near-infinity}
\end{equation}
where recursion relations for the series terms in the previous equations are given in Appendix~\ref{app:BC}. Eq.~\eqref{eq:transformed-homogeneous-RWZ} is then numerically solved using Mathematica's routine \textsc{NDSolve} with options ``\texttt{Method}$\to$\texttt{StiffnessSwitching}'' and ``\texttt{InterpolationOrder}$\to$\texttt{All}'', which combines two extrapolation methods (explicit modified midpoint and linearly implicit Euler). The routine interpolates the solutions with Chebyshev polynomials,  whose order depends on each step and on the integration method. 

The construction of $\widehat X^{\mathrm{in/up}}_\ell(\omega,r)$ depends on the waveform's type, and it is described in the following.

\subsubsection{Homoclinic motion}
In the case of homoclinic motion, the integration domain in Eq.~\eqref{eq: def of alpha} is $r \in [r_\star,r_{\rm ap}]$, which can become large for high eccentricities. As a result, the number of steps selected by the numerical solver increases drastically with eccentricity, therefore increasing the computational cost. To mitigate this problem, at least for high frequencies, we construct the solutions $\widehat X^{\mathrm{in/up}}_{\ell m}(r)$ as follows
\begin{align} \label{eq:homogeneous-In-solution-homoclinic}
 \widehat X^{\mathrm{in}}_\ell(r)&= \begin{cases}
 e^{- i \omega x}\mathcal{\widehat X}_\ell^{\mathrm{hor,-}}(r), & r \leq r_{\mathrm{in}} \ ,\\
 e^{- i \omega x}\mathcal{\widehat X}_\ell^{\mathrm{in}}(r), & r_{\mathrm{in}} < r < r_{\mathrm{out}}\ , \\
\widehat X_\ell^{\mathrm{inf}}(r) \ , & r \geq  r_{\mathrm{out}}
 \end{cases}
\end{align}
where
\begin{equation}
    \widehat X_\ell^{\mathrm{inf}}(r) = e^{- i \omega x}A_\ell^{\mathrm{inc}}(\omega)\mathcal{\widehat X}_\ell^{\mathrm{inf,-}}(r) + A_\ell^{\mathrm{ref}}(\omega)e^{i \omega x}\mathcal{\widehat X}_\ell^{\mathrm{inf,+}}(r) \ ,
\end{equation}
while for $\widehat X^{\mathrm{up}}_\ell(r)$ we can write
\begin{align}
 \widehat X^{\mathrm{up}}_\ell(r)&= e^{i \omega x}\begin{cases}
 \mathcal{\widehat X}_\ell^{\mathrm{inf,+}}(r),& r \geq r_{\mathrm{out}}\ ,\\
 \mathcal{\widehat X}_\ell^{\mathrm{up}}(r), & r < r_{\mathrm{out}}\ , \\
 \end{cases} \label{eq:homogeneous-Up-solution-homoclinic}
\end{align}
$r_{\mathrm{in}} = 2 + 1/25$ and $r_{\mathrm{out}} = r_{\mathrm{out}}(\omega)$ are the starting radii for the numerical integration of Eq.~\eqref{eq:homogenous-RWZ-frequency-domain} for $\mathcal{\widehat X}_\ell^{\mathrm{in}}(r)$ and $\mathcal{\widehat X}_\ell^{\mathrm{up}}(r)$, respectively. The solver either adds more terms to the series at infinity or doubles $r_{\mathrm{out}}$ until Eq.~\eqref{eq:series-near-infinity} satisfies Eq.~\eqref{eq:homogenous-RWZ-frequency-domain} up to a numerical threshold. Near the horizon, the radius $r_{\mathrm{in}}$ is kept fixed, and the series~\eqref{eq:series-near-horizon} is truncated when Eq.~\eqref{eq:homogenous-RWZ-frequency-domain} is satisfied up to numerical error. The coefficients $A_\ell^{\mathrm{inc}}(\omega)$ and $A_\ell^{\mathrm{ref}}(\omega)$ are found by matching at $r = r_{\mathrm{out}}$ the numerical solution $\widehat X^{\mathrm{in}}_{\ell m}(r)$ and its derivative with the asymptotic solution valid at large radii (i.e. in the wave-zone), namely
\begin{subequations}
\begin{align}
        &\widehat X_\ell^{\mathrm{inf}}(r_{\mathrm{out}})= e^{- i \omega x(r_{\mathrm{out}})}\mathcal{\widehat X}_\ell^{\mathrm{in}}(r_{\mathrm{out}}) \ , \\
        & \frac{\dd \widehat X_\ell^{\mathrm{inf}}(r)}{\dd r} \Big\rvert_{r = r_{\mathrm{out}}} = \frac{\dd}{\dd r} \Big( e^{- i \omega x(r)}\mathcal{\widehat X}_\ell^{\mathrm{in}}(r) \Big) \Big \rvert_{r = r_{\mathrm{out}}} \ .
\end{align}\label{eq:matching-condition-In-solution-at-infinity}
\end{subequations}
The integration domain is $[r_{\mathrm{in}},r_{\rm ap}]$ and $[r_\star, r_{\mathrm{out}}]$ for $\mathcal{\widehat X}_\ell^{\mathrm{in}}(r)$ and $\mathcal{\widehat X}_\ell ^{\mathrm{up}}(r)$, respectively. However, for high frequencies, the apoapsis $r_{\rm ap}$ can be much larger than $r_{\mathrm{out}}$, especially for high eccentricities. When $r_{\rm ap} > r_{\mathrm{out}}$, the solver numerically integrates Eq.~\eqref{eq:homogenous-RWZ-frequency-domain} for $\mathcal{\widehat X}_\ell^{\mathrm{in}}(r)$ in the smaller domain $[r_{\mathrm{in}},r_{\mathrm{out}}]$, and it switches to the asymptotic expansion when $r \in [r_{\mathrm{out}},r_{\rm ap}]$. Similarly, the asymptotic expansion for $\widehat X^{\mathrm{up}}_\ell(r)$ is used whenever $r \geq r_{\mathrm{out}}$. This choice substantially reduces the computational cost of calculating $\widehat X^{\mathrm{in,up}}_\ell(r)$ in the case of homoclinic orbits.

\subsubsection{Critical plunges}
For critical plunge waveforms, only the $\mathcal{\widehat X}_\ell^{\mathrm{in}}(r)$ are needed, since we do not consider near-horizon waveforms. Moreover, the Wronskian is pre-calculated over a range of frequencies and modes, and interpolated over $\omega$. The $\widehat X^{\mathrm{in}}_\ell(r)$
solutions are constructed as
\begin{align} \label{eq:critical-plunges-In-solution}
 \widehat X^{\mathrm{in}}_\ell(r)&= e^{- i \omega x} \begin{cases}
 \mathcal{\widehat X}_\ell^{\mathrm{hor,-}}(r) \ , & r \leq r_{\mathrm{in}} \ ,\\
 \mathcal{\widehat X}_\ell^{\mathrm{in}}(r) \ , & r > r_{\mathrm{in}}
 \end{cases}
\end{align}
where $r_{\mathrm{in}} = 2 + 1/25$, while $\mathcal{\widehat X}_\ell^{\mathrm{hor,-}}$ is calculated as in the homoclinic orbits case.
The integration domain for $\mathcal{\widehat X}_\ell^{\mathrm{in}}(r)$ is $[r_{\mathrm{in}},r_\star]$. As the eccentricity $e_\star$ increases, this region becomes narrower, therefore $r_{\mathrm{out}}$ is typically larger than $r_\star$ even for large frequencies. For this reason, the construction \eqref{eq:homogeneous-In-solution-homoclinic} does not offer particular advantages in the case of critical plunge waveforms. Thanks to Eq.~\eqref{eq:critical-plunges-In-solution}, it is instead possible to remove apparent singularities at the horizon in the kernel~\eqref{eq:kernel}, as described in the following subsection.

\subsection{Removal of apparent singularities in the kernels}
\label{subsec:horizon}
As written, it seems that the kernels~\eqref{eq:kernel} are singular at the event horizon $r_p =2$ due to the $f(r_p)$ term. However, these singularities can be removed using the ansatz~\eqref{eq:ansatzHST}. We first define the following auxiliary functions
\begin{subequations}\label{eq:horizon-rescaled-source}
\begin{align}
 \widetilde A_{\ell m}^{\mathrm{e/o}}(r_p,1)
 &:=\frac{A_{\ell m}^{\mathrm{e/o}}(r_p,1)}{(r_p-2)^2},
 \label{eq:finite-A}\\
 \widetilde B_{\ell m}^{\mathrm{e/o}}(r_p)
 &:=\frac{B_{\ell m}^{\mathrm{e/o}}(r_p)}{(r_p-2)^3},
 \label{eq:finite-B}\\
 \dot{r}^{\text{res}}_G(r_p,1)&:=\frac{\dot r_G(r_p,1)}{r_p-2}.
 \label{eq:finite-rdot}
\end{align}
\end{subequations}
which are finite at $r_p = 2$. Correspondingly,
\begin{equation}
    K(\omega,r_p,1) = (r_p-2)e^{- i\omega x_p} \tilde K(\omega,r_p)
\end{equation}
where
\begin{align}
 \tilde K(\omega,r_p)
 &=\big[r_p \widetilde A_{\ell m}(r_p,1) + \widetilde B_{\ell m}(r_p)( i\omega r_p^2 + 2 ) \big]\mathcal{\widehat X}_\ell^{\mathrm{in}}(r_p)
 \nonumber\\
 &\quad -\widetilde B_{\ell m}(r_p) r_p^2 f(r_p)\,\partial_{r_p}\mathcal{\widehat X}_\ell^{\mathrm{in}}(r_p).
 \label{eq:finite-K-formula}
\end{align}
We suppressed the parity label to ease notation. The derivative needed in Eq.~\eqref{eq: def of alpha} becomes
\begin{equation}
    \partial_{r_p}H(\omega,r_p,1) = \widetilde H^\prime(\omega,r_p) e^{- i\omega x_p},   
\end{equation}
where
\begin{align}
 \widetilde H^\prime(\omega,r_p)
 &=e^{im(\Omega_\star t_G-\phi_G)}\Bigg[(1+(r_p-2)\partial_{r_p})\tilde K(\omega,r_p) \nonumber\\
 &+i\bigg(\frac{m(\Omega_\star-\Omega_G)}{\dot{r}^{\text{res}}_G(r_p,1)} - \omega r_p \bigg) \tilde K(\omega,r_p) \Bigg].\label{eq:finite-H-derivative}
\end{align}
The bracketed term has a finite horizon limit. The amplitudes of the critical plunge waveform can now be written as
\begin{align}
    \alpha(\omega,1,r_\star,2) &=\int_{r_\star}^{2}\frac{\widetilde  H^\prime(\omega,r')}{W_\ell(\omega)}  e^{i(\omega-m\Omega_\star)t_G(r',1)- i\omega x(r')} \dd r'
\end{align}
This separation removes apparent singularities near the horizon, which would otherwise lead to large numerical cancellations. Additionally, the integrand is now explicitly written as a rapidly oscillating phase multiplied by a smooth amplitude, which is a structure well suited for quadrature schemes adapted to highly oscillatory integrands, such as Levin's method~\cite{Levin:1982quadrature}.

\begin{figure*}[tp]
        \centering
    \begin{subfigure}{0.49\textwidth}
        \centering
        \includegraphics[width=\linewidth]{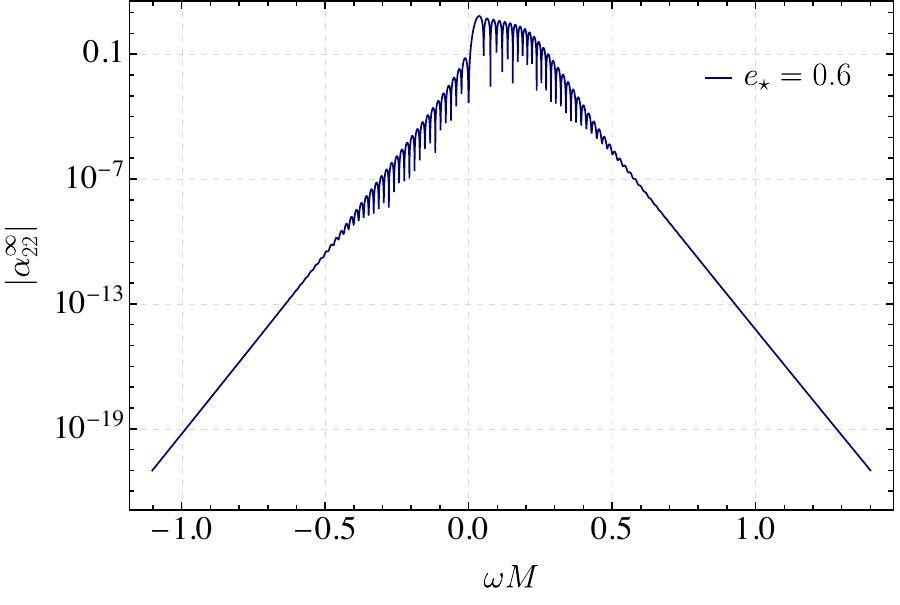}
        \label{fig:spectrum 22 In homo}
    \end{subfigure}
    \hfill
    \begin{subfigure}{0.49\textwidth}
        \centering
        \includegraphics[width=\linewidth]{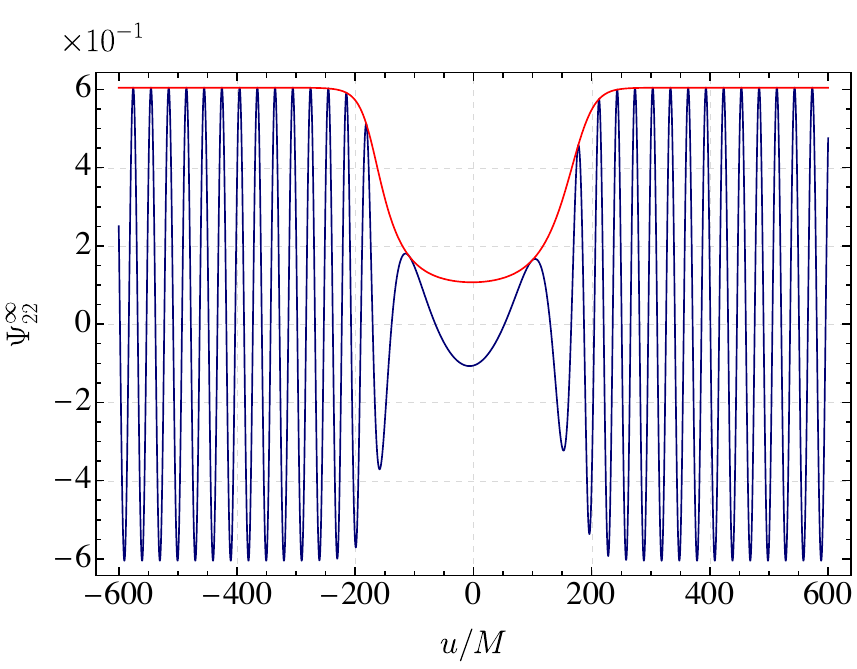}
        \label{fig:waveform 22 In homoclinic}
    \end{subfigure}
    \hfill
        \begin{subfigure}{0.49\textwidth}
        \centering
        \includegraphics[width=\linewidth]{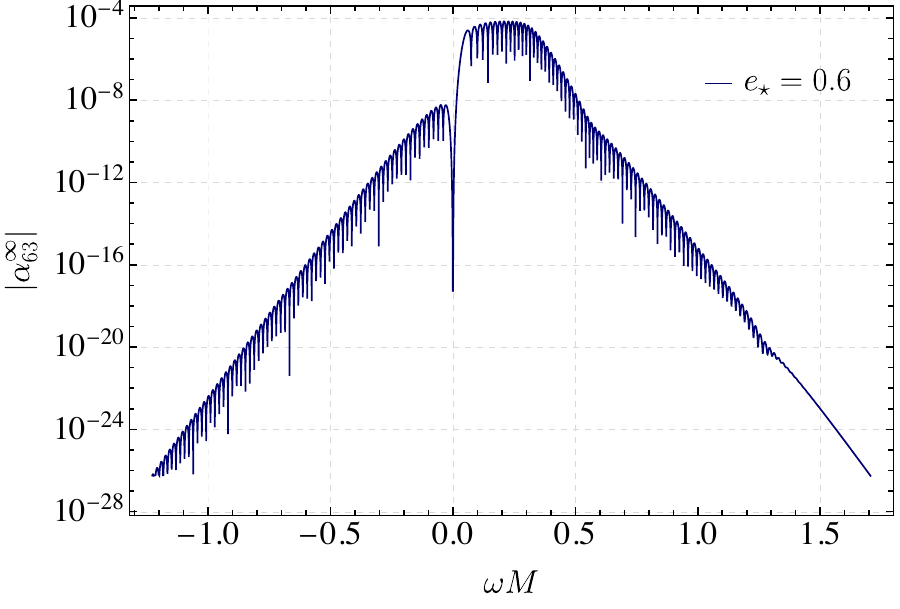}
        \label{fig:spectrum 63 In homo}
    \end{subfigure}
    \hfill
    \begin{subfigure}{0.49\textwidth}
        \centering
        \includegraphics[width=\linewidth]{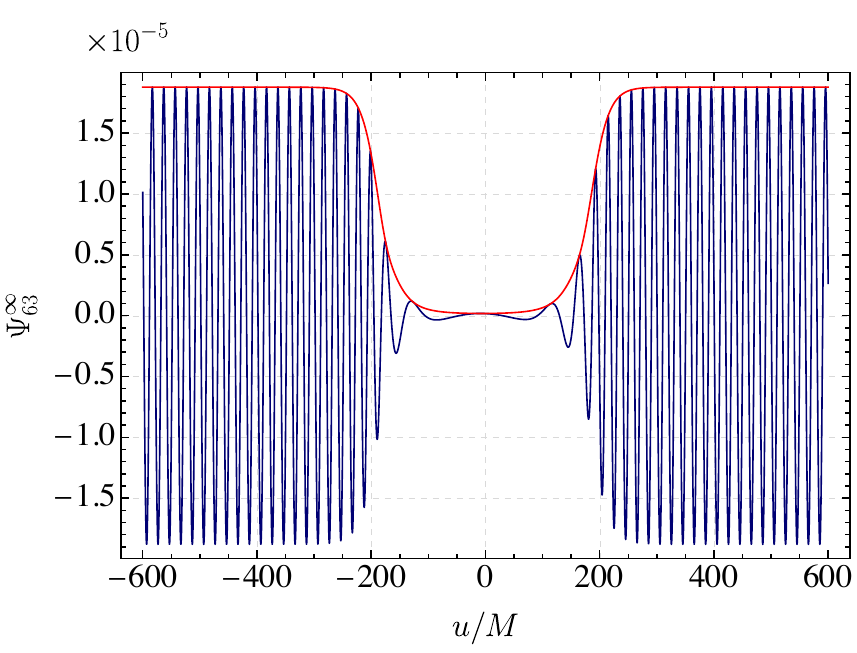}
        \label{fig:waveform 63 In homoclinic}
    \end{subfigure}
    \caption{\justifying Frequency-domain spectra and reconstructed time-domain waveforms
for the homoclinic orbit with $e_\star = 0.6$ ($r_\star = 4.5$).
Left panels: modulus of the pole-removed spectrum,
$ |\alpha(\omega)|$ for the $(2,2)$ and $(6,3)$ modes radiated to infinity ($B=\infty$). 
The spectra peak near $\omega = m\Omega_\star$ and decay approximately exponentially in their tails. 
Right panels: real part (dark blue) and modulus (red) of the reconstructed mode
amplitude $\Psi^\infty_{\ell m}$,
as functions of the retarded time $u$ (for which $u=0$ is the time of
apoapsis passage). 
The modulus is constant during the asymptotic whirls
around the unstable circular orbit ($|u| \gtrsim 200$) and falls during
the excursion to apoapsis.
The spectra are computed on a grid of spacing $\Delta\omega=1/2000$ and
truncated at $\omega=\omega_\pm$ such that $|\alpha(\omega_\pm)|/|\alpha(m\Omega_\star)|\leq 10^{-N}$ with
$N=21$.}
\label{fig:panels waveform homoclinic IN}
\end{figure*}

\subsection{Quadrature schemes for $\alpha (\omega)$}
\label{subsec:quadrature_scheme}
We found it convenient to combine different quadrature methods to calculate $\alpha (\omega)$. The integrand is highly oscillatory near the double root $r_\star$, therefore a Levin integration method is computationally efficient. Away from $r_\star$, a double-exponential quadrature~\cite{TakahasiMori:1974} is instead typically faster. For this reason, we split the integration domain $\mathcal{D}$ into two subdomains: for the critical plunge, $\mathcal{D}=[2,4]\cup ]4,r_\star]$, while for the homoclinic orbit the domain is split at $\min(r_\star+1/10,\,r_{\rm ap})$. 

It is worth noting that the integrand~\eqref{eq: Ccritnotopt} for homoclinic orbits has an integrable singularity at the apoapsis. We can remove such a singularity with a simple change of variable from $r_p$ to the Mino-time $\lambda$, leading to 

\begin{align}\label{eq: alpha as an integral over lambda}
 \alpha(\omega,s_r,r,r_{\rm ap})
 &=s_r\int_{\lambda_p(r,s_r)}^0
 \frac{dr_p}{d\lambda}\,
 \frac{\partial_{r_p}H(\omega,r_p(\lambda),s_r)}{W_\ell(\omega)}
 \nonumber\\
 &\hspace{3em}\times
 e^{i(\omega-m\Omega_\star)t_G(r_p(\lambda),s_r)}\dd \lambda.
\end{align}
where the outgoing and ingoing branches have $\lambda<0$ and $\lambda>0$, respectively, while $r_p(\lambda)$ is the geodesic solution for the radial homoclinic orbit in Mino time (see~\cite{Barack:2026iej}), and $\lambda_p$ the Mino-time corresponding to a given radius $r$.
In practice, however, Eq.~\eqref{eq: alpha as an integral over
lambda} is not faster. 
In fact,  double-exponential quadrature schemes are well suited to handling integrals with singular points. Thus, \eqref{eq: alpha as an integral over lambda} was only used for consistency checks, and we found that it yields the same spectrum as the other methods, up to numerical error. We developed a Mathematica code, available in a public GitHub repository~\cite{Lhost_MR_model_eccentric}
 to compute the amplitudes $\alpha(\omega)$ and the time-domain waveforms. 
To make sure the values of $\alpha(\omega)$ are reliable, we evaluate each integral at increasing working precision (\texttt{WorkingPrecision}). 
We record the result once it
has converged. 
The working precision goes from machine precision up to 60 digits. In each case, the precision and accuracy goals (\texttt{PrecisionGoal} and \texttt{AccuracyGoal}) are set to half the working precision.

\begin{figure*}[tp]
    \centering
    \begin{subfigure}{0.49\textwidth}
        \centering
        \includegraphics[width=\linewidth]{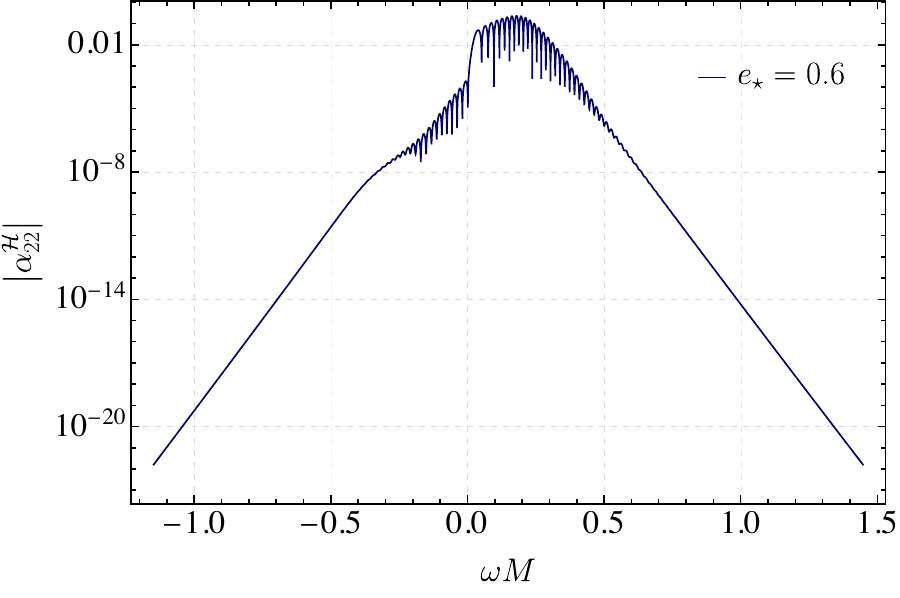}
        \label{fig:spectrum 22 Up homo}
    \end{subfigure}
    \hfill
    \begin{subfigure}{0.49\textwidth}
        \centering
        \includegraphics[width=\linewidth]{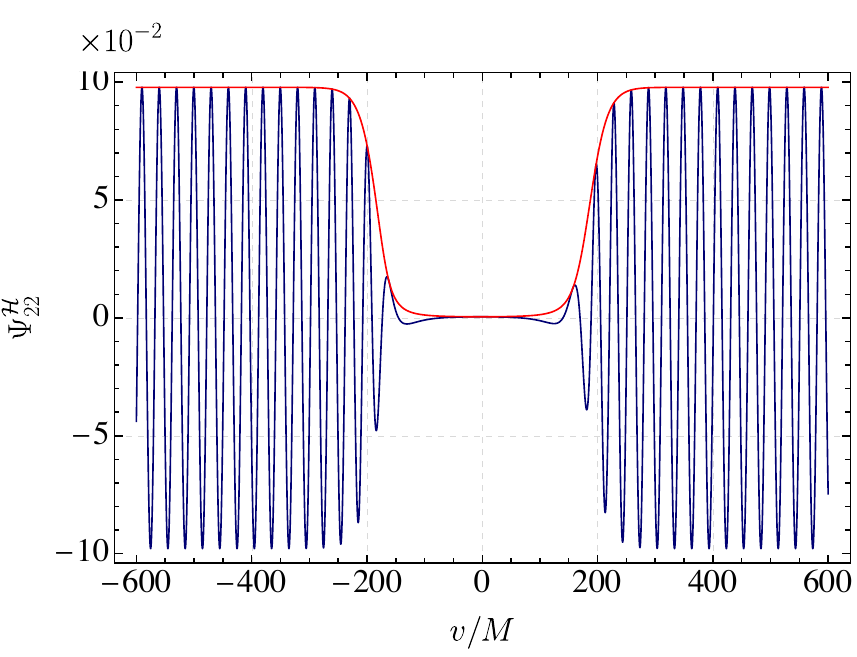}
        \label{fig:waveform 22 Up homoclinic}
    \end{subfigure}
    \hfill
    \begin{subfigure}{0.49\textwidth}
        \centering
        \includegraphics[width=\linewidth]{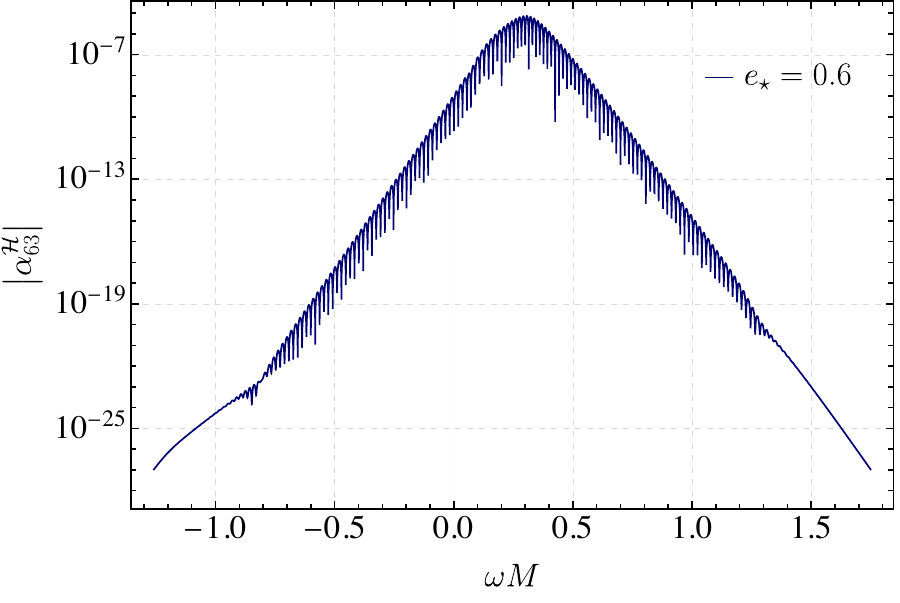}
        \label{fig:spectrum 63 Up homo}
    \end{subfigure}
    \hfill
    \begin{subfigure}{0.49\textwidth}
        \centering
        \includegraphics[width=\linewidth]{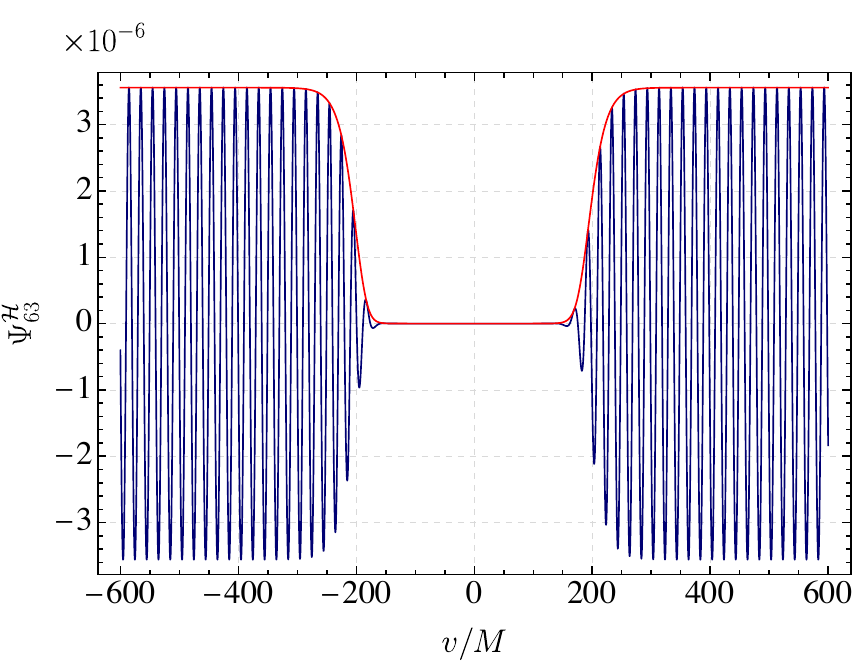}
        \label{fig:waveform 63 Up homoclinic}
    \end{subfigure}
    \caption{Same as Fig.~\ref{fig:panels waveform homoclinic IN} but for waveforms  at the horizon.}
\label{fig:panels waveform homoclinic UP}
\end{figure*}
\section{Numerical validation}
\label{sec:numerical validation}

In this Section, we validate our numerical setup for several points of the parameter space. The time-domain waveforms are obtained with Eqs.~\eqref{eq: IFT for the plunge}-\eqref{eq: IFT for the last approach}, in which the Fourier integral is evaluated numerically by an inverse fast Fourier transform (IFFT). We checked the numerical convergence of our reference waveforms by calculating the mismatches against time signals constructed with different frequency resolution, spectral domains, and regularization parameter. The frequency-domain data for both the homoclinic and critical-plunge trajectories were generated for eccentricities $e_\star = 0.1, 0.2, \dots, 0.9$. Additionally, we also verified that our time-domain waveforms for critical plunges are numerically close to the ISCO plunge signals of Ref.~\cite{Kuchler:2025hwx} for sufficiently small $e_\star$.

\begin{figure*}[tp]
    \centering
    \begin{subfigure}{0.49\textwidth}
        \centering
        \includegraphics[width=\linewidth]{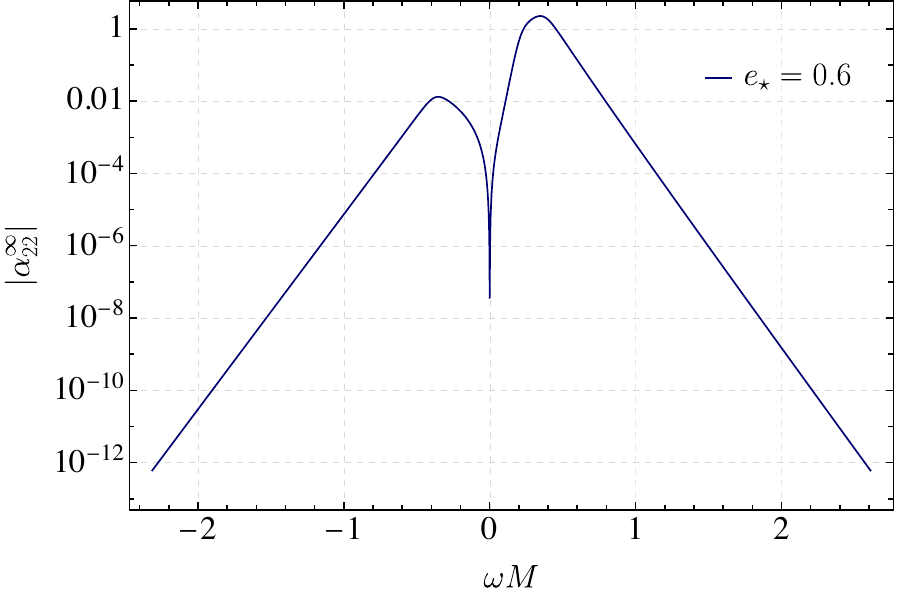}
        \label{fig:spectrum 22 In critical}
    \end{subfigure}
    \hfill
    \begin{subfigure}{0.49\textwidth}
        \centering
        \includegraphics[width=\linewidth]{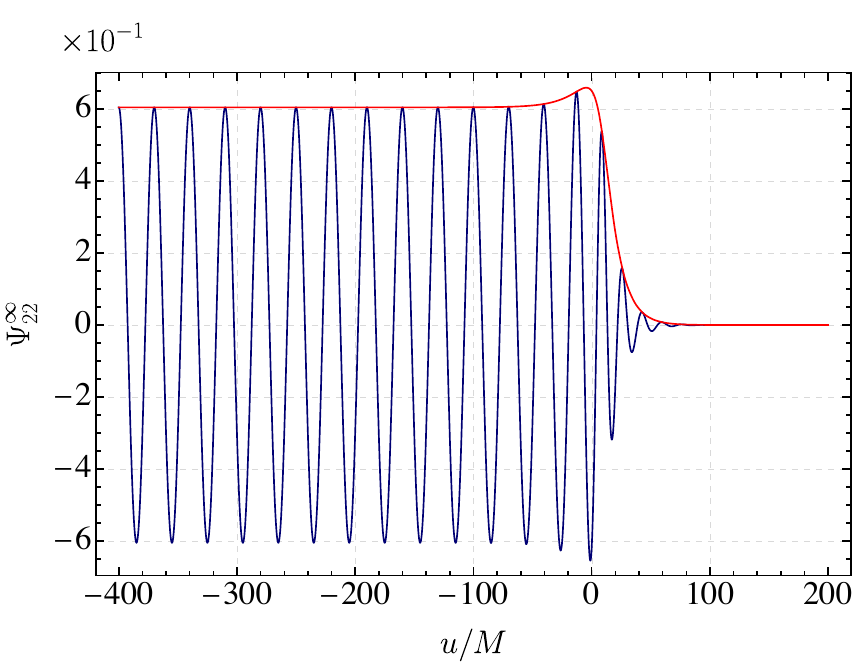}
        \label{fig:waveform 22 In critical}
    \end{subfigure}
    \hfill
        \begin{subfigure}{0.49\textwidth}
        \centering
        \includegraphics[width=\linewidth]{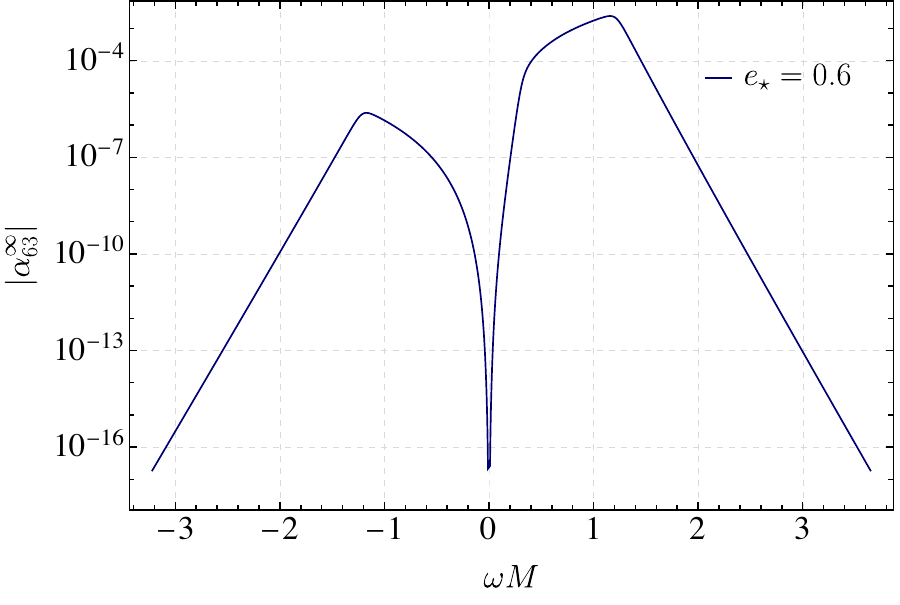}
        \label{fig:spectrum 63 In critical}
    \end{subfigure}
    \hfill
    \begin{subfigure}{0.49\textwidth}
        \centering
        \includegraphics[width=\linewidth]{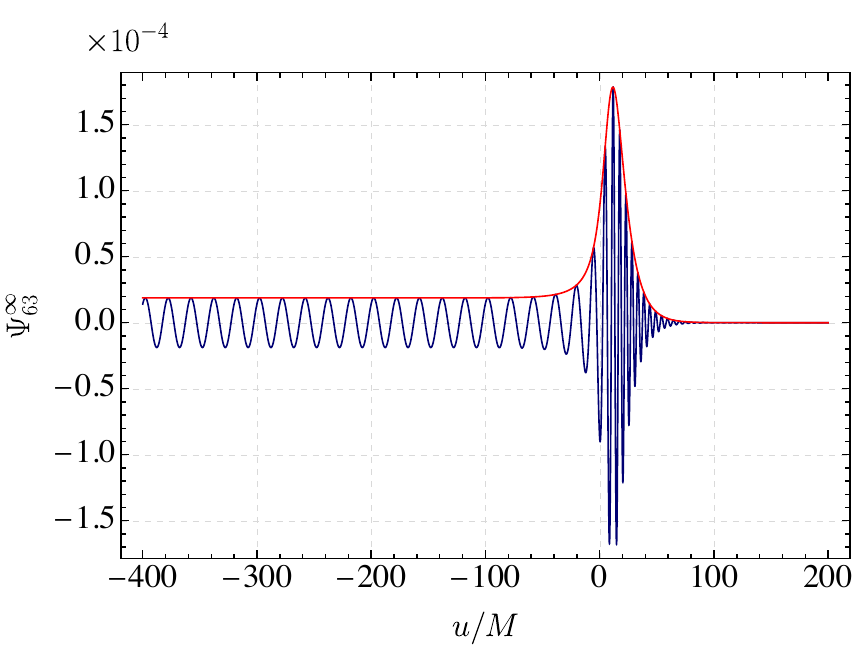}
        \label{fig:waveform 63 In critical}
    \end{subfigure}
   \caption{\justifying
   Frequency-domain spectra and reconstructed time-domain waveforms
for the critical plunge with $e_\star = 0.6$ ($r_\star = 4.5$).
Left panels: modulus of the pole-removed spectrum,
$ |\alpha^\infty_{\ell m}(\omega)| $ for the $(2,2)$ and $(6,3)$ modes radiated to infinity.
The spectra peak near $\omega = m\Omega_\star$ and decay exponentially away from it.
Right panels: real part (dark blue) and modulus (red) of the corresponding mode amplitudes $\Psi^\infty_{\ell m}$, as functions of the retarded time $u$ (where $u = 0$  corresponds to the light-ring passage).
The spectra are computed on a grid of spacing $\Delta\omega=1/2000$ and
truncated at $\omega=\omega_\pm$ such that $|\alpha(\omega_\pm)|/|\alpha(m\Omega_\star)| \leq 10^{-N}$ with
$N=12$.}
    \label{fig:panels waveform plunge}
\end{figure*}
\subsection{Inverse Fourier transforms and mismatches}

For any $(\ell,m)$ mode (with $m \neq 0$), we sample a uniform grid of spacing $\Delta\omega$ over a finite interval $[\omega_-,\omega_+]$ containing $m\Omega_\star$, with $\omega _\pm$ the cut-off frequencies of the spectra. The function $|\alpha(\omega)|$ peaks in some region around that frequency and decays rapidly in the spectral tails. We define the dynamic-range parameter $N$ that specifies the cutoff criterion
\begin{equation}
 \frac{|\alpha(\omega_\pm)|}{|\alpha(m\Omega_\star)|}\leq10^{-N}.
 \label{eq:bandwidth-criterion}
\end{equation}
This parameter sets the number of decades covered in the spectrum. The frequencies $\omega_+$ and $\omega_-$ are the upper and lower boundaries at which this threshold is reached. (We will not encounter the problematic case $\alpha(m\Omega_\star)=0$ in our analysis.)
 The default frequency spacing is $\Delta\omega=1/2000$ for all waveforms, while $N=21 \, (N=12)$ for the homoclinic orbit (critical plunge) waveforms. For all modes up to $\ell=8$, we verified that the  
frequency intervals $[\omega_-,\omega_+]$ can be bounded by $[-3,3]$ and $[-4,4]$ for homoclinic and critical-plunge waveforms. Frequency bins outside these ranges have a negligible contribution to the time-domain signals.
Representative spectra and reconstructed waveforms for different modes are shown in Figs.~\ref{fig:panels waveform homoclinic IN} and ~\ref{fig:panels waveform homoclinic UP} and~\ref{fig:panels waveform plunge}, which include plots of $|\alpha|$. If the frequency grid contains $n$ samples, the target time spacing used for waveform sampling is 
\begin{equation}
 \Delta t =\min\left(
 \frac{2\pi}{n\Delta\omega},
 \frac{\pi}{a|\omega_{\rm max}|}\right),
 \label{eq:resolution IFFT}
\end{equation}
where $|\omega_{\rm max}|$ is the largest absolute retained frequency and $a=4$ by default. 
The second term in Eq.~\eqref{eq:resolution IFFT} allows us to refine the waveform time sampling. In particular, the width of the time-domain window
\begin{equation}
    \mathcal W = n \Delta t \ , \label{eq:time-domain window}
\end{equation}
does not necessarily coincide with the Fourier period $2\pi/\Delta\omega$. In our analysis, we choose as time windows the intervals $[-\mathcal W/2,\mathcal W/2]$ and $[-9 \,\mathcal W/10,\mathcal W/10]$ for homoclinic and critical plunge waveforms, respectively.  

The frequency cutoffs are also related to the choice of the regularization parameter $\sigma$, since the
subtraction term in Eq.~\eqref{eq:regular-spectrum} broadens in frequency
as $\sigma$ increases. Set $\nu_\pm:=\omega_\pm-\omega_\star$ and
$y_\pm:=\pi|\nu_\pm|/(2\sigma)$. For $\alpha(\omega_\star)\ne0$,
Eqs.~\eqref{eq:regular-spectrum} and~\eqref{eq:bandwidth-criterion} give
\begin{equation}
  \left|\frac{\nu_\pm\,\mathcal S_{\rm reg}(\omega_\pm;\sigma)}
                   {\alpha(\omega_\star)}\right|
  \leq 10^{-N}+\frac{y_\pm}{\sinh y_\pm}.
  \label{eq:regular-spectrum-cutoff}
\end{equation}
We now fix $\sigma$ to the values used in Sec.~\ref{subsec:whirl}:
$\sigma=1/100$ for homoclinic waveforms and $\sigma=1/20$ for
critical-plunge waveforms, with the respective reference choices
$N=21$ and $N=12$. Since $y/\sinh y$ decreases monotonically for
$y>0$, the right-hand side of Eq.~\eqref{eq:regular-spectrum-cutoff}
is below $10^{-5}$ for either choice whenever $y_\pm\geq14.908$.
Substituting the fixed values of $\sigma$ gives the sufficient cutoff conditions
\begin{subequations}\label{eq:reference-cutoff-detunings}
\begin{align}
 |\omega_\pm-m\Omega_\star|&\geq0.095,
 &&\text{homoclinic},
 \label{eq:homoclinic-cutoff-detuning}\\
 |\omega_\pm-m\Omega_\star|&\geq0.475,
 &&\text{critical plunge}.
 \label{eq:plunge-cutoff-detuning}
\end{align}
\end{subequations}
Here $\omega_-<m\Omega_\star<\omega_+$, so each inequality
requires a minimum distance on both sides of the circular frequency.
Since $r_\star>4$ and $1\leq|m|\leq\ell$, we have
$|m\Omega_\star|<1$ for the homoclinic modes with $\ell\leq8$
and $|m\Omega_\star|<3/4$ for the critical-plunge modes with
$\ell\leq6$. The full intervals $[-3,3]$ and $[-4,4]$
therefore satisfy Eqs.~\eqref{eq:reference-cutoff-detunings}.
Together with Eq.~\eqref{eq:bandwidth-criterion}, this ensures
that the normalized amplitude in
Eq.~\eqref{eq:regular-spectrum-cutoff} is below $10^{-5}$.

In the following analysis, we compare the time-domain waveforms obtained by an inverse Fourier transform of the offline generated frequency-domain data, varying one of $\Delta\omega$ and $N$ while keeping the other at its default value. 
Recall that the waveform construction also depends itself on the regularization parameter $\sigma$ introduced in Sec.~\ref{subsec:whirl}. 

We will also investigate the influence of this parameter on the signals.
To quantify the dependence on these parameters, we compute the mismatch between our test and reference waveforms. In matched-filter analysis~\cite{Finn:1992wt, Cutler:1994ys}, the total overlap between two time-domain waveforms $p = p_+ - i p_\times$ and $q = q_+ - i q_\times$ is defined as
\begin{equation}
    \mathcal O(p,q) = \frac{(p | q)}{\sqrt{(p | p)(q | q)}}  \ , \label{eq:overlap}
\end{equation}
where the noise-weighted scalar product between two waveforms $p$ and $q$ is given by
\begin{equation}\label{eq:waveforms_product}
   (p|q) =  4 \Re \int^\infty_0\frac{\overline{\check p(f)} \check q(f)}{S_n(f)}  \dd f \ ,
\end{equation}
and the overbar denotes complex conjugation. $S_n(f)$ is typically the one-sided noise spectral density of the detector. In our analysis, we prefer to be detector agnostic and we assume white noise. 
We use the windowed inner product in the time-domain as
\begin{equation}
 (p | q) =2\operatorname{Re}\int_{\mathbb R}\chi(t)^2
 \overline{p(t)}q(t)\dd t,
 \label{eq: scalar product: integration over R}
\end{equation}
where $\chi(t)$ is a real taper function, which in our case is equal to one inside and zero outside the time domain window~\eqref{eq:time-domain window}.

Waveform comparisons are typically performed using the mismatch \cite{Owen:1995tm}
\begin{equation}
  \mathcal{M}(p, q) \equiv 1 - \text{max}_{t_\text{i},\phi_\text{i}}  \mathcal O(p,q)  \ . \label{eq:mismatch}
\end{equation}
Since the waveforms in our internal tests are generated with the same numerical implementation and differ only by the parameters defining their frequency grids ($\Delta\omega,\, \omega_\pm$) and the value of $\sigma$, we use common analytic time and phase origins.
The mismatch $1-\mathcal O(p,q)$ evaluated without further alignment then provides an upper bound on the optimized mismatch in Eq.~\eqref{eq:mismatch}.

In the following subsections, for a given $(\ell,m)$ mode and a given eccentricity at the separatrix, we compute the mismatch between a reference waveform $h_{\ell m\,\rm ref}$ and a test waveform $h_{\ell m}$.
The test waveforms are obtained by varying either the regularization parameter $\sigma$, the resolution $\Delta\omega$ or the range parameter $N$ with respect to their default values. 
We consider a test waveform to be accurate when its mismatch with the reference waveform remains below $10^{-5}$, motivated by the accuracy requirements discussed in~\cite{Purrer:2019jcp}.
Such a conservative threshold is chosen to reflect the expected accuracy for waveform models suited for the next generation of detectors. We stress, however, that these comparisons only serve as internal consistency tests. 
A more detailed study is needed to properly assess the impact of systematic errors in our waveform models in future data analysis applications.

\begin{figure}[tbp]
    \centering
    \includegraphics[width=\linewidth]{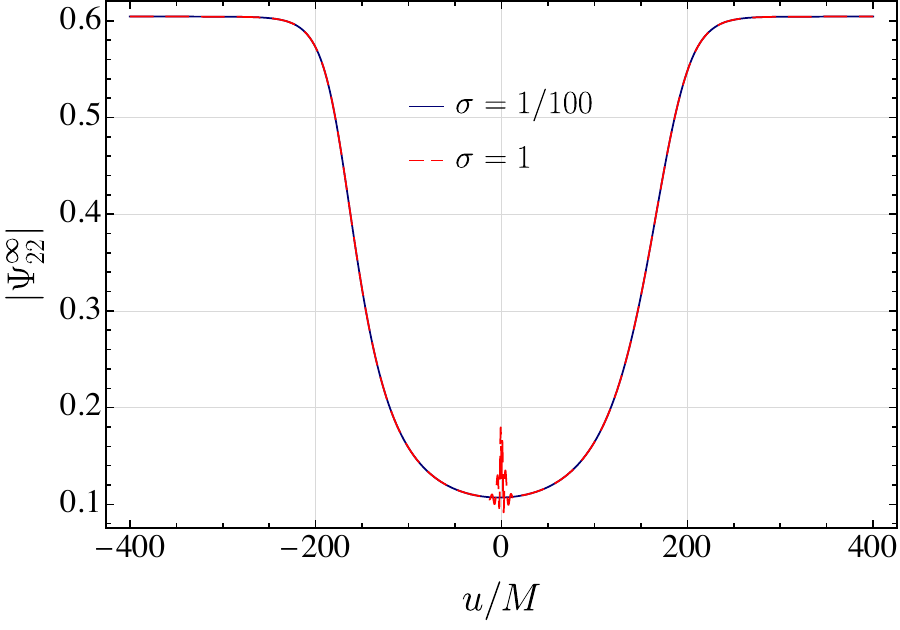}
    \caption{Modulus of the $(2,2)$ mode of the waveform to infinity computed over the homoclinic orbit, with $e_\star =0.6$.
    The continuous, dark blue line, is the mode constructed with $\sigma = \sigma_{\rm ref} = 1/100$, while the red, dashed, line is the exact same mode constructed with $\sigma =1$.
    We see by eye that spikes appear in the region around $u=0$; this is a consequence of a bad choice of the regularization parameter $\sigma$.  For the choice $\sigma =1$, the same kind of spikes can be seen for all eccentricities and modes.
    }
    \label{fig: sigma effect}
\end{figure}
\subsection{Validation of waveforms for homoclinic geodesics}
\label{sec:validation_homoclinic}
\begin{figure*}[tp]
    \centering
    \includegraphics[width=1.0\linewidth]
    {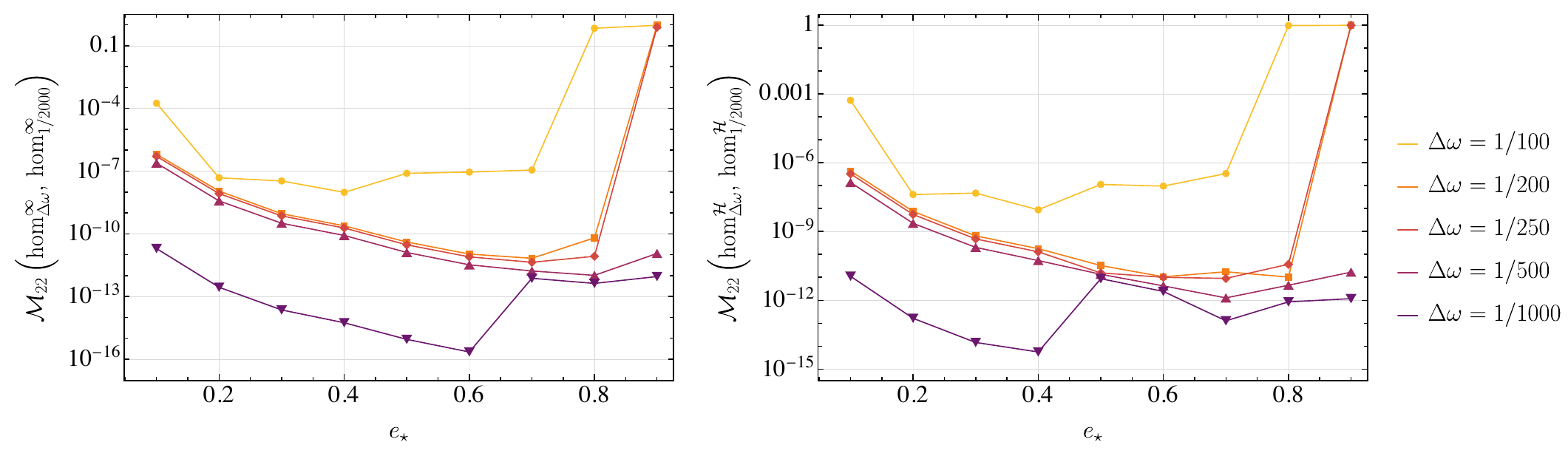}
    \caption{
        \justifying
        Convergence of homoclinic waveforms with the frequency spacing
$\Delta\omega$. 
The mismatch between the $(2,2)$ waveform computed with spacing $\Delta\omega$ and the reference waveform with $\Delta\omega=1/2000$ is shown as a function of $e_\star$, at fixed $N=21$, for the modes at infinity (left) and at the horizon (right). 
The mismatch decreases as $\Delta\omega$ is refined, except at high eccentricity, where lower resolution ($\Delta\omega\geq1/250$) leads to a significant mismatch with $\mathcal M_{22}\sim1$. 
For $\Delta\omega\leq1/500$, the target $\mathcal M_{22}\lesssim10^{-5}$
is satisfied over the whole range of $e_\star$.
    }
    \label{fig:M22_delta_omega}
\end{figure*}
We quantify the dependence on $\sigma$ through the mismatch~\eqref{eq:mismatch} between modes computed with a reference value $\sigma_{\rm ref}$ and with other values of $\sigma$, all other numerical parameters being fixed. 
Since the exact modes do not depend on $\sigma$, a relative time or phase offset between them would itself be a numerical error. 
The inner product~\eqref{eq: scalar product: integration over R} is restricted to a window centered on $w=0$, where the function $\tanh(\sigma w)$ changes sign and where the artifacts discussed in Sec.~\ref{subsec:whirl} appear. 
For the specific case of the mismatches related to the parameter $\sigma$, we do not compute the mismatch over the window of size $\mathcal{W}$.
Indeed, we choose the size of the window in such a way that it contains most of the transition of $\tanh(\sigma_{\rm ref}w)$ between its two asymptotic values $\pm 1$; since the width of this transition varies as $1/\sigma_{\rm ref}$, the same applies to the size of the window.
For the case of homoclinic orbits, $w=0$ corresponds to the apoapsis passage, where the amplitude is smallest; most of the energy is radiated near the periapsis approaches on either side.
The contrast between the two regions increases with $\ell$.  
The region around $w=0$ is therefore where the numerical noise can become visible.
For low modes, this noise is very small compared to the amplitude of the waveform at the circular whirl, but also to the amplitude corresponding to the apoapsis passage. However, it becomes visible in the higher modes, especially for high eccentricities ($e_\star \geq 0.8$).  
To study the mismatch of a waveform constructed with a test $\sigma$, it is physically interesting to choose a window large enough to capture several whirl cycles near periapsis of the homoclinic waveform. If the window is too large, the mismatch is close to machine precision since $\sigma$ has no impact on the ``wings'' of this waveform. If the window is too small, and especially for high modes and high eccentricities, it can become difficult to distinguish the effect of a change in $\sigma$ because of interference with numerical noise.
We first set $\sigma_{\rm ref}=1/100$, for which no visible spikes appear around 
$w=0$
in the amplitude of any of the computed modes. This provides a purely visual criterion for selecting the reference value. Figure~\ref{fig: sigma effect} illustrates the waveform construction for a given value of $\sigma$, compared with the reference case $\sigma=\sigma_{\rm ref}$. The absence of visible spikes around 
$w=0$ in the reference case provides an initial validation of this choice.
Second, we compute the mismatch for dominant modes, $(2,2)$, $(3,3)$ and $(4,4)$, over the window $[-400,400]$, for $e_\star \leq 0.7$. 
This window is large enough to contain a considerable part of the  transition of $\tanh(\sigma_{\rm ref}w)$ (since $1-\tanh(400 \sigma_{ \rm ref})<10^{-3}$). It also includes at least three whirl cycles around each of the two periapsis approaches.
The test complements the visual check, which controls the local artifacts at the apoapsis.
We observe that, for both cases of radiation to infinity and to the horizon, the mismatch remains below $10^{-5}$ for all tested values of $\sigma$ in the range $1/200\leq \sigma\leq 2/25$.
The choice $\sigma_{\rm ref} = 1/100$ therefore seems appropriate and is conservative.

\begin{figure*}[tp]
    \centering
        \centering
        \includegraphics[width=\linewidth]{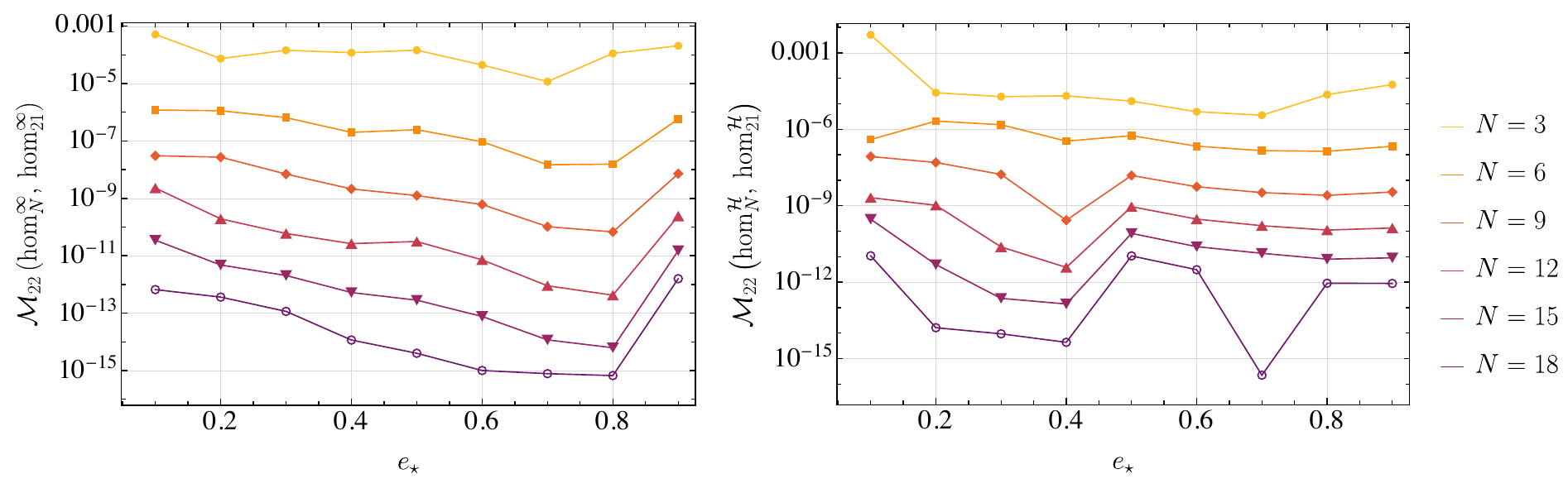}
        \caption{\justifying 
    Convergence of homoclinic waveforms with the dynamic-range
parameter $N$. The figure shows mismatch values between the $(2,2)$ waveform truncated at $N$ and the reference waveform with $N=21$, as a
function of $e_\star$, at fixed $\Delta\omega=1/2000$, for the modes at
infinity (left) and at the horizon (right). 
The mismatch falls steadily as $N$ increases, and depends only
weakly on $e_\star$. }
    \label{fig:mismatch_22_homo_N}
\end{figure*}
We next investigate the impact of the frequency spacing $\Delta\omega$ on the reconstructed time-domain signals. 
We  produce the test waveforms at infinity and near the horizon for different values of $\Delta\omega$ and compute the mismatch $\mathcal{M}_{\ell m}(\Delta\omega)$ against the reference waveform for all modes with $\ell\leq 8$. 
To compute this mismatch, we compute the scalar product
\eqref{eq: scalar product: integration over R} on the integration domain $[-\mathcal{W}/2, \mathcal{W}/2]$ where $\mathcal{W}$ is given by eq.~\eqref{eq:time-domain window}.
For the $(2,2)$ mode, $\mathcal{M}_{22}(\Delta\omega)$ remains below $10^{-5}$ for $\Delta\omega\leq 1/500$ and for all eccentricities.
The corresponding mismatches are shown in Fig.~\ref{fig:M22_delta_omega}.
The other $(\ell,m)$ modes display a similar behavior. 
The target $\mathcal{M}_{\ell m}(\Delta \omega) \leq 10^{-5}$ is satisfied with $\Delta\omega\leq 1/500$ for all modes with $\ell\leq 8$ and $m\leq 3$, and for all values of eccentricities considered.
For $m=4$, we found mismatches between $10^{-4}$ and $10^{-5}$ for the modes with $4 \leq \ell \leq 8$ at $e_\star =0.1$.
However, all other $m=4$ modes satisfy the target mismatch with $\Delta \omega \leq 1/500$.
For modes with $m\geq5$, the mismatches between the test waveforms and the reference waveforms with $\Delta\omega=1/2000$ remain between $10^{-3}$ and $10^{-7}$ even for the finer sampling $\Delta\omega=1/1000$; the highest values of mismatches are observed for $e_\star =0.1$.
Higher-$m$ modes
are therefore more sensitive to the frequency resolution and generally require a denser sampling of the spectrum.

Finally, we evaluate the impact of the dynamic range parameter $N$ at fixed frequency spacing. As shown in Fig.~\ref{fig:mismatch_22_homo_N}, the mismatch for the $(2,2)$ mode remains below the target value $10^{-5}$ for all eccentricities considered as soon as $N\geq6$.
The optimal $N$ is found to be sensitive to the chosen harmonic.
For waveforms at the horizon, the target mismatch $\mathcal{M}_{\ell m}\leq10^{-5}$ is achieved with $N\geq 9$ for all modes with $m\leq4$, but modes with $m =8$ require at least $N = 15$. 
In the case of waveforms radiated to infinity, the threshold $\mathcal{M}_{\ell m}\leq10^{-5}$ is satisfied with $N\geq12$ for all modes with $m\leq4$, while $N\geq15$ is sufficient for $7\leq m\leq8$. These tests support the reference choice $N=21$ for all modes and parameters considered.

\subsection{Validation of waveforms for critical plunges}

As in the previous analysis, we investigate the dependence on $\sigma$ of the waveforms radiated to infinity for the critical plunge.
The critical plunge requires a different treatment than that of the homoclinic orbit.
Indeed, the amplitude peak lies close to $u=0$.
The region affected by the choice of $\sigma$ thus coincides with the part of the signal that dominates the radiated energy, and the mismatch provides a stringent test. 
We take $\sigma_{\rm ref}=1/20$ and compute mismatches over the window $[-50,50]$, which contains the merger, the onset of the ringdown, and an important portion of the transition of the tanh function ($1-\tanh(50\sigma_{\rm ref})\sim 10^{-2}$). 
The mismatch is evaluated for all modes with $\ell \leq 6$, 
all nine eccentricities $e_\star=0.1,0.2,\ldots,0.9$
and for various $\sigma$ within the range $[1/100 , 1]$.
For all computed modes, the mismatch remains below $10^{-5}$ for the tested values $0.01\leq\sigma\leq0.7$. 
It starts to increase dramatically to $\sim 10^{-2}$ or more at $\sigma =1$, where significant spikes appear in the amplitudes.
The choice $\sigma_{\rm ref} = 1/20$ is then motivated because every tested $\sigma$ in $[1/100,0.7]$ meets the mismatch target, and because the function $\tanh(\sigma_{\rm ref} u)$ 
is already close to $1$ 
before the amplitude of the waveform has decayed sufficiently to become negligible in relation to its peak value.

\begin{figure}[tbp]
    \centering
    \includegraphics[width=1.03\linewidth]{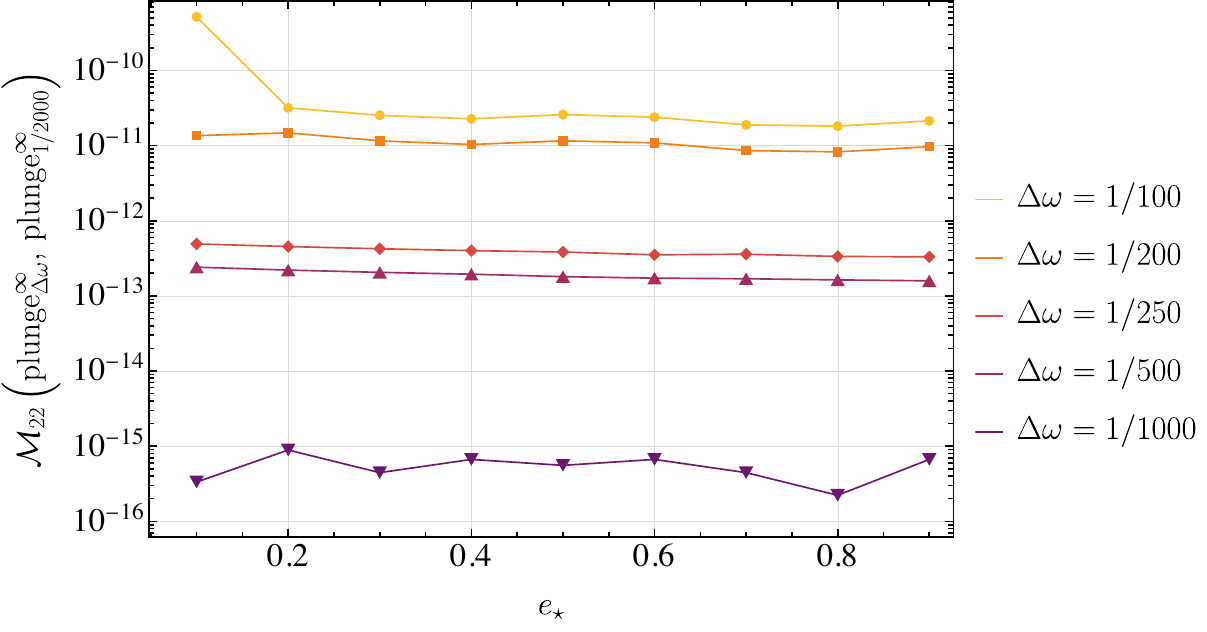}
    \caption{\justifying 
    Same as Fig.~\ref{fig:M22_delta_omega} for plunging orbits, at
infinity only: mismatch over the reference time-domain window, as a function of $e_\star$ (fixed $N=12$). 
The mismatch is almost independent of $e_\star$ and
stays below $10^{-9}$ even for $\Delta\omega=1/100$.}
    \label{fig:sweep_dw_22_critical}
\end{figure}

We now study the dependence of the mismatch on the frequency spacing $\Delta\omega$. We fix $N=12$ to its reference value and vary $\Delta\omega$ when constructing the test waveforms. We consider two different time-domain windows when evaluating the mismatch. The reference window is determined by the time resolution introduced in Eq.~\eqref{eq:resolution IFFT}, and it is chosen in order to include a large number of waveform cycles in the time domain. Additionally, we  evaluate the mismatch over the narrower window $u \in[-20,130]$, which only comprises the merger and ringdown parts of the signal. 
The mismatches remain below $10^{-5}$ for all modes with $\ell \leq 6$ and eccentricities, provided that $\Delta\omega\leq\frac{1}{100}$. 
All mismatches exceed the target threshold once the resolution is $1/50$.
The low-$\ell$ modes are the least sensitive to variations in frequency resolution $\Delta\omega$. Fig.~\ref{fig:sweep_dw_22_critical} illustrates the dependence of the mismatches on the frequency resolution for the $(2,2)$ modes.
These results show that the reference choice $\Delta\omega=1/2000$ is suited to achieve the target mismatch of $10^{-5}$ for the critical plunge waveforms. 

\begin{figure}[tbp]
    \centering
    \includegraphics[width=1\linewidth]{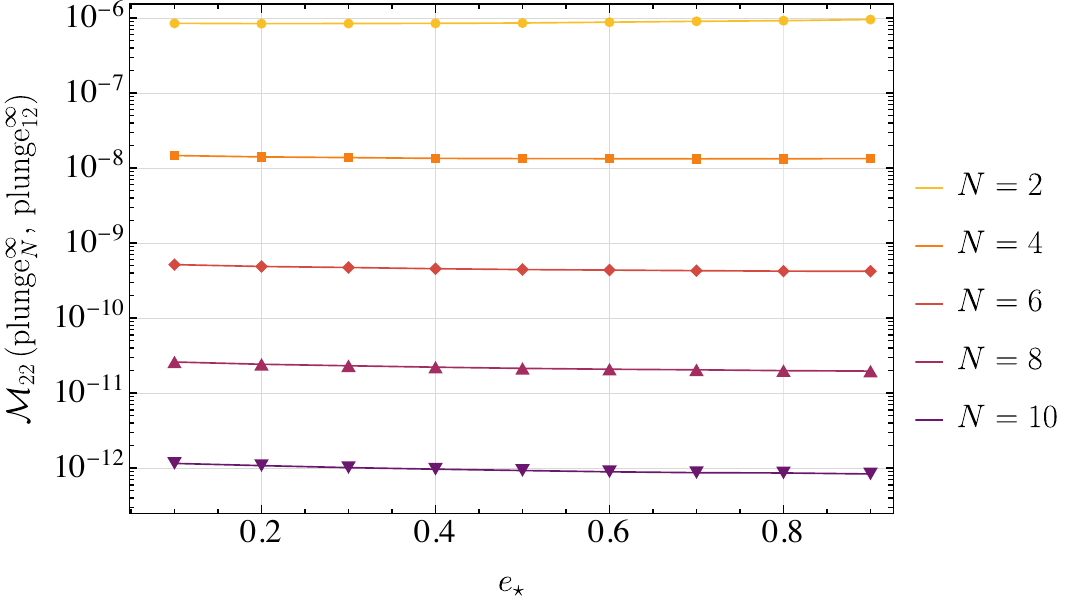}
    \caption{\justifying
    Same as Fig.~\ref{fig:mismatch_22_homo_N} for plunging orbits, at
infinity only: mismatch over the reference time-domain window, with reference $N=12$ with fixed $\Delta\omega=\frac{1}{2000}$. 
The mismatch falls steadily with $N$, from $\sim10^{-6}$ at $N=2$ to $\sim10^{-12}$ at $N=10$, and is essentially independent of $e_\star$.}
    \label{fig:sweep critical N}
\end{figure}

We now fix the frequency spacing $\Delta\omega$ to its reference value and investigate the impact of the dynamic range $N$. 
For both time-domain windows, we find that the target mismatch is already satisfied for $N \geq 2$ for modes with $\ell =2$. 
Higher harmonics require a larger $N$, with $\ell = 5$ needing $N\geq 8$, and $\ell =6$ needing $N\geq 10$ to achieve our target mismatch.
Figure~\ref{fig:sweep critical N} shows mismatch between reference and test waveforms for the $(2,2)$ mode for different values of $N$. Choosing $N=12$ ensures that our reference waveform is sufficiently accurate even for subdominant harmonics.

\begin{figure}[tbp]
    \centering
    \includegraphics[width=0.995\linewidth]{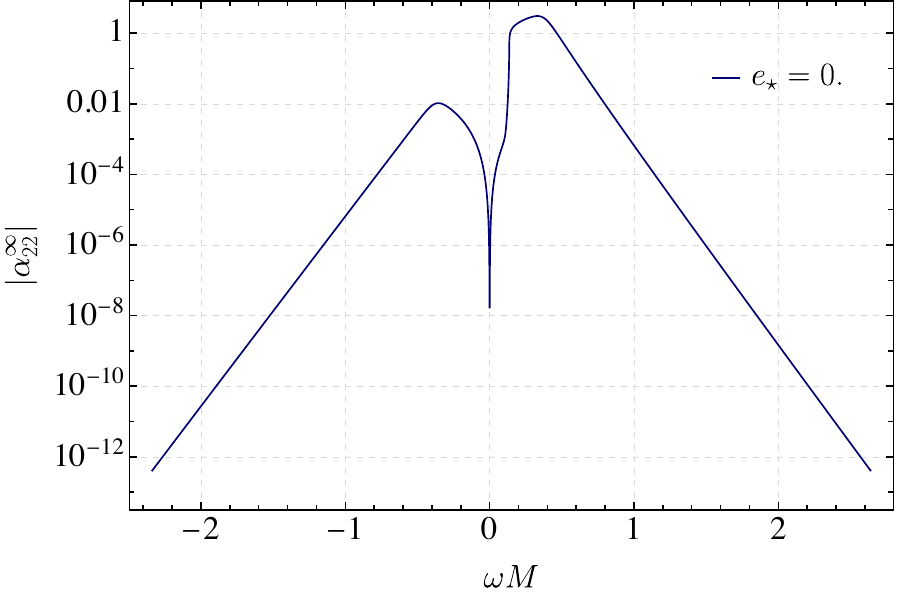}
    \caption{\justifying 
    Modulus of the pole-removed spectrum $\alpha^\infty_{22}(\omega)$ of the ISCO-plunge waveform, generated from the code of \cite{Kuchler:2025hwx}. 
The steep edge near $\omega=m\Omega_\star(6)$ comes from the divergent slope of $|\alpha|$ at the circular-orbit frequency. 
The regularization  
in Eq.~\eqref{eq: IFT for the plunge}
cannot remove it, and resolving it on a
discrete frequency grid is what limits the computation of critical
plunges as $e_\star\to0$. }
    \label{fig: spectrum e=0}
\end{figure}

\begin{figure}[tbp]
    \centering
    \includegraphics[width=1\linewidth]{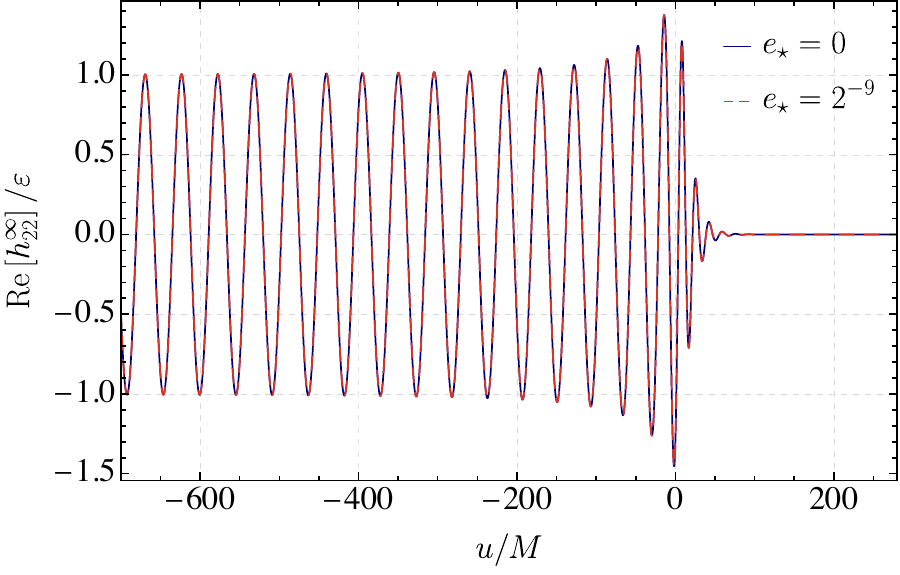}
    \caption{\justifying 
    Strain per unit mass ratio, $\text{Re}\,  h^{\infty}_{22}/\varepsilon$ of the $(2,2)$ mode, as a function of the retarded time $u$, for the critical plunge with $e_\star=2^{-9}\simeq2\times10^{-3}$ (red, dashed) and for the reference ISCO plunge of Ref.~\cite{Kuchler:2025hwx} (dark blue, solid). The two waveforms can barely be distinguished over the whole whirling part and through the ringdown. Their mismatch is measured to be $\mathcal M_{22} \sim 4 \times 10^{-5}$. }
    \label{fig:hISCO}
\end{figure}

\begin{figure}[tbp]
\centering 
\includegraphics[width=1\linewidth]{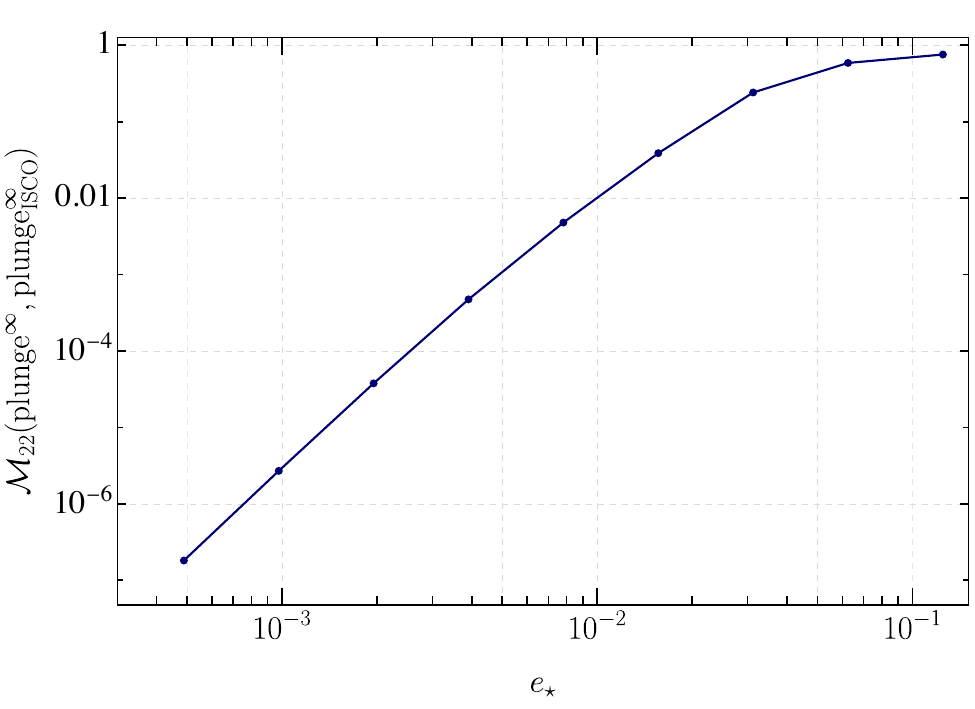} \caption{\justifying 
Convergence of the critical plunges to the ISCO plunge as
$e_\star\to0$. 
Mismatch between the $(2,2)$ critical-plunge waveform at $e_\star=2^{-n}$,
$n=3,\ldots,11$, and the reference ISCO-plunge waveform of
Ref.~\cite{Kuchler:2025hwx}, computed over the window $-1000<u<200$. 
For $e_\star\lesssim10^{-2}$ the mismatch is consistent with a power law.
} 
\label{fig:ISCOlimit} 
\end{figure}

Finally, we compare the small-eccentricity critical plunge waveforms with the ISCO-plunge data of Ref.~\cite{Kuchler:2025hwx}, whose pole-removed spectrum is displayed in Fig.~\ref{fig: spectrum e=0}. That reference evaluated its radial integral with a cutoff at $r=5.999M$ close to the ISCO at $6M$. 
We use the retarded-time interval $-1000<u<200$, containing approximately $22$ waveform cycles before the light-ring reference and the subsequent ringdown. Figure~\ref{fig:hISCO} compares the $(2,2)$ waveform at $e_\star=2^{-9}$ with the reference. The mismatch is approximately $4\times10^{-5}$.
The sequence $e_\star=2^{-n}$, $n=3,\ldots,11$, shows a decreasing mismatch compatible with a power-law approach over the resolved range, as displayed in Fig.~\ref{fig:ISCOlimit}.
The code can therefore calculate critical plunge waveforms that become indistinguishable from the ISCO plunge waveforms for sufficiently small eccentricity.
However, the current implementation cannot evaluate the spectrum in the strictly circular case $e_\star = 0$, and in practice the code fails for eccentricities below $e_\star \simeq 10^{-5}$.
This limitation is not only due to numerics but also due to a failure of the regularization procedure. The first steps  described in Sec.~\ref{sec:robust} still apply in the $e_\star = 0$ case. 
However, the definition of the regular spectrum and its inverse Fourier transform are ill-defined in the ISCO limit because of a lack of differentiability at the frequency $m \Omega_\star(6)$. 
As shown in Fig.~\ref{fig: spectrum e=0}, the modulus of the pole-removed spectrum has a slope that diverges at $\omega = m\Omega_\star(6)$, below the frequency at which the plotted spectrum reaches its maximum. 
Accurately resolving such a sharp feature on a discrete frequency grid becomes increasingly expensive as $e_\star \to 0$, which leads to numerical inaccuracies when computing the inverse FFT of the regularized spectrum.

\section{Results}
\label{sec:results}

We will compare the critical-plunge waveforms with an independent time-domain calculation and use the homoclinic instantaneous fluxes to determine the transition energy excess for separatrix crossing just after periapsis ($\psi_{r\star}\to0^+$), excluding $m=0$ modes which would require a separate treatment. We will then combine the two geodesic waveforms and examine how the separatrix eccentricity and mass ratio affect the signal through merger and ringdown.

\subsection{Features of plunging time-domain waveforms}
\label{subsec:time-domain-comparison}

\begin{figure}[!tbp]
    \centering
    \includegraphics[width=0.995\linewidth]{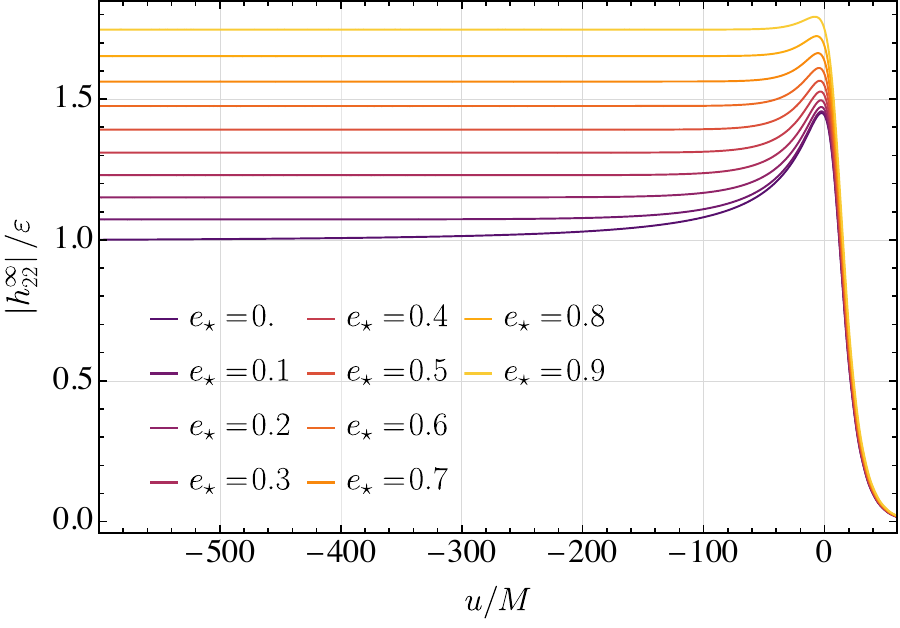}
    \caption{\justifying Amplitude of the $(2,2)$ critical-plunge waveform per unit mass ratio for the sampled eccentricities. The time origin $u_{\rm LR}=0$ is the light-ring reference defined in the text. The amplitude peaks at negative $u-u_{\rm LR}$, consistent with the Schwarzschild results of Ref.~\cite{Faggioli:2025hff}.
    The case $e_\star=0$ used the data of \cite{Kuchler:2025hwx}}
    \label{fig: amplitudes all e}
\end{figure}

\begin{table*}[tp]
    \centering 
    \begin{tabular}{|c|c|c|c|c|c|c|c|c|c|c|} 
    \hline
    $e_\star$ & $0$ & $0.1$ & $0.2$ & $0.3$ & $0.4$ & $0.5$ & $0.6$ & $0.7$ & $0.8$ & $0.9$ \\ \hline 
    $\delta u_{\rm peak}/M$ & $-2.431$ & $-2.507$ & $-2.708$ & $-3.015$ & $-3.425$ & $-3.951$ & $-4.616$ & $-5.465$ & $-6.573$ & $-8.077$ 
    \\ \hline 
    \end{tabular} 
    \caption{\justifying Time offset $\delta u_{\rm peak}/M$ between the $(2,2)$ amplitude peak and the light-ring reference, for the sampled separatrix eccentricities. The $e_\star=0$ entry is the ISCO plunge value.} \label{tab:upeaks} 
\end{table*}

\begin{figure*}[tp]
    \centering

    \begin{subfigure}{0.49\textwidth}
        \centering
        \includegraphics[width=\linewidth]{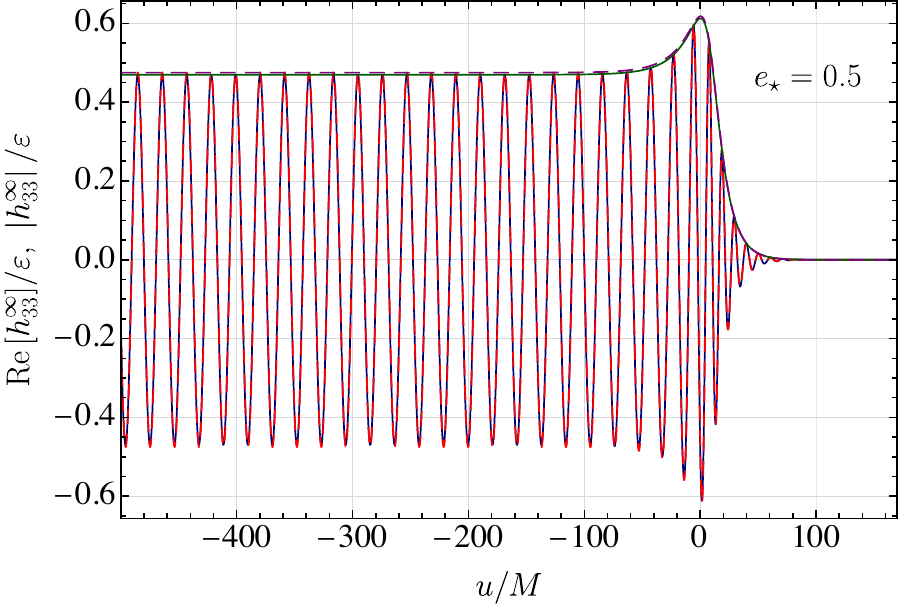}
        \label{fig:GMh33_re}
    \end{subfigure}
    \hfill
    \begin{subfigure}{0.49\textwidth}
        \centering
        \includegraphics[width=\linewidth]{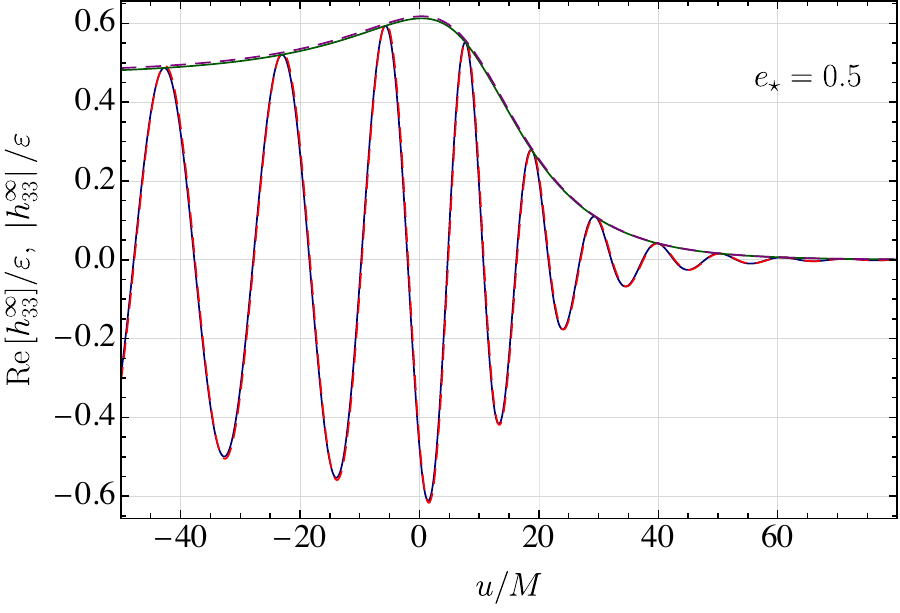}
        \label{fig:GMh33_merger}
    \end{subfigure}

    \vspace{0.5cm}

    \begin{subfigure}{0.49\textwidth}
        \centering
        \includegraphics[width=\linewidth]{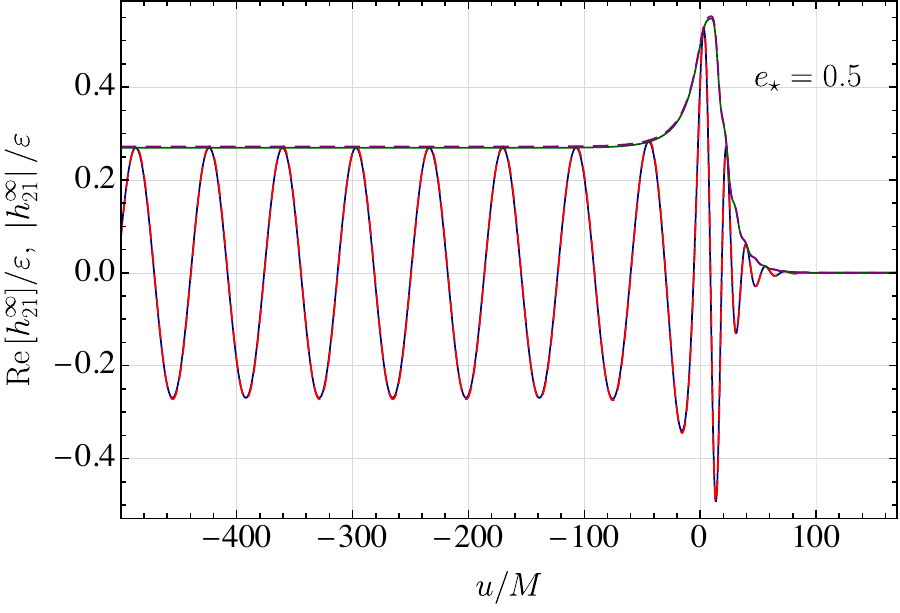}
        \label{fig:GMh22_re}
    \end{subfigure}
    \hfill
    \begin{subfigure}{0.49\textwidth}
        \centering
        \includegraphics[width=\linewidth]{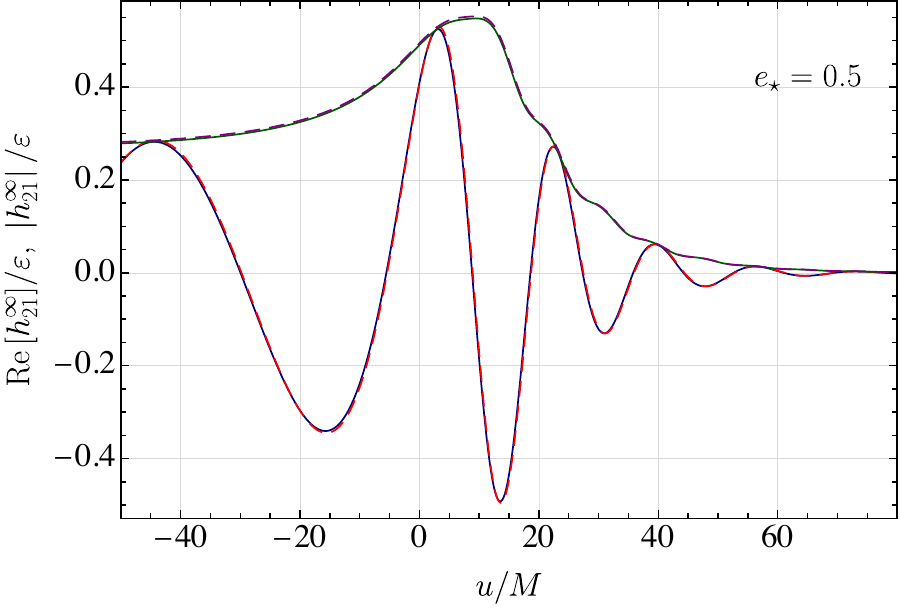}
        \label{fig:GMh21_merger}
    \end{subfigure}

    \caption{\justifying Comparison of selected $(\ell,m)=(3,3),\, (2,1)$ modes obtained from the waveform model of this work (real part of $h_{\ell m}^\infty$: dark blue solid lines, modulus of $h_{\ell m}^\infty$: dark green solid lines) and from the dataset of Ref.~\cite{Faggioli:2025hff} (real part of $h_{\ell m}^\infty$: red dashed lines, modulus of $h_{\ell m}^\infty$: purple dashed lines), for $e_\star=0.5$. 
   The right plots are zoomed in on the plunge.}
    \label{fig:waveform_comparison}
\end{figure*}

We compare our Schwarzschild critical plunge waveforms with the results of Ref.~\cite{Faggioli:2025hff}, whose calculation uses a time-domain Teukolsky solver. The comparison includes peak properties of the dominant $(2,2)$ mode and overlaps for several multipoles. Both methods use the same critical geodesic family, after accounting for different choices of time and phase origins.

Figure~\ref{fig: amplitudes all e} shows the amplitude of the dominant mode for different eccentricities. We locate its maximum at the retarded time $u_{\rm peak}$ and measure its temporal offset relative to the light-ring reference time,
\begin{equation}
 \delta u_{\rm peak}:=u_{\rm peak}-u_{\rm LR}.
 \label{eq:peak-offset}
\end{equation}
Here, $u_{\rm LR}=0$ is the reference inherited from $t_G(3)=0$ and the asymptotic time convention of Eq.~\eqref{phasespacewaveform}. This provides a common temporal reference for comparing waveforms at different eccentricities. 
All the offsets reported in Table~\ref{tab:upeaks} are negative, indicating that the $(2,2)$ amplitude peaks before the light-ring reference time, with an increasing temporal separation as the eccentricity grows.

For each eccentricity we extract the peak amplitude, its curvature, the instantaneous frequency, and the frequency derivative. The frequency convention is
\begin{equation}
 \omega_{22}(u):=-\frac{d}{du}\arg h_{22}^{\infty}(u).
 \label{eq:instantaneous-frequency}
\end{equation}
The values are listed in Table~\ref{tab:data_peak}. 
All amplitudes are per unit mass ratio, and the $e_\star=0$ row denotes the ISCO-plunge comparison. The amplitude increases with eccentricity while the curvature magnitude and frequency derivative decrease. The frequency at the peak barely changes over this range.

\begin{table}
\centering
\begin{tabular}{c|c|c|c|c}
\toprule
$e_\star$ 
& $|h_{22}|_{\rm peak}$ 
& $- |h_{22}|^{\prime\prime}_{\rm peak} $ 
& $\omega_{22}^{\text{peak}} $ 
& $\omega_{22}^{\prime\,\rm peak}$ \\
\midrule
$0$   & $1.454$ & $0.002478$ & $0.2735$ & $0.005881$ \\
\hline
$0.1$ & $1.459$ & $0.002434$ & $0.2735$ & $0.005822$ \\
\hline
$0.2$ & $1.475$ & $0.002324$ & $0.2737$ & $0.005667$ \\
\hline
$0.3$ & $1.499$ & $0.002166$ & $0.2739$ & $0.005439$ \\
\hline
$0.4$ & $1.530$ & $0.001973$ & $0.2742$ & $0.005151$ \\
\hline
$0.5$ & $1.569$ & $0.001751$ & $0.2744$ & $0.004808$ \\
\hline
$0.6$ & $1.614$ & $0.001505$ & $0.2747$ & $0.004409$ \\
\hline
$0.7$ & $1.667$ & $0.001238$ & $0.2748$ & $0.003953$ \\
\hline
$0.8$ & $1.727$ & $0.0009564$ & $0.2749$ & $0.003434$ \\
\hline
$0.9$ & $1.796$ & $0.0006713$ & $0.2749$ & $0.002845$ \\
\bottomrule
\end{tabular}
\caption{\justifying Properties of the $(2,2)$ mode at its amplitude peak. Primes denote derivatives with respect to retarded time $u$.}
\label{tab:data_peak}
\end{table}
Compared with Ref.~\cite{Faggioli:2025hff}, the typical fractional differences in Table~\ref{tab:data_peak} are $0.2\%$ for the peak amplitude, $1.2\%$ for its curvature magnitude, $0.1\%$ for the instantaneous frequency, and $0.5\%$ for its derivative.

After aligning time and phase, we also compare the complete waveforms on the two time windows $[-750,200]$ and $[-20,130]$. The former includes a substantial part of the approach to merger, while the latter emphasizes merger and ringdown. For $(2,2),(2,1),(3,3),(3,2)$ modes, the mismatches are below $10^{-4}$ on both windows for all eccentricities, and in many cases below $10^{-5}$. For the $(3,1)$ modes, all mismatches calculated over the large windows are on the order of $1.8 \times 10^{-3}$, regardless of the eccentricity, whereas these mismatches are on the order of $4 \times 10^{-4}$ over the shorter window.
Figure~\ref{fig:waveform_comparison} illustrates the comparison for two modes at $e_\star=0.5$.

These independent comparisons further validate the accuracy of our waveforms for the critical plunge modes.  The largest mismatch with Ref.~\cite{Faggioli:2025hff} occurs for the subdominant $(3,1)$ mode at $e_\star=0.9$. Its smaller amplitude makes a given absolute waveform error more significant than for the dominant $(2,2)$ mode.
In our framework, the source integrals become more oscillatory as the mode number increases, and their values are relatively small compared to the numerical noise.  This problem is compounded by the need for an increasingly large spectral domain, especially for high eccentricities. 
Nevertheless, our results are generally in excellent agreement with~\cite{Faggioli:2025hff} for all modes.

\subsection{Instantaneous rates for homoclinic orbits}
\label{subsec:fluxes}

We will use the homoclinic waveforms to 
compute the energy and angular-momentum fluxes and the finite combination that enters the transition model of Paper~I~\cite{Barack:2026iej}.
The instantaneous energy and angular momentum fluxes (without normalization by the particle mass) are quadratic in the first-order perturbation and therefore scale as $\varepsilon^2$. 
With $w=u$ at infinity and $w=v$ at the horizon, the mass-ratio-normalized instantaneous rates are~\cite{Thorne:1980ru,Martel:2005ir}
\begin{subequations}\label{eq:fluxes}
\begin{align}
 \dot{\mathcal{E}}^B(w)
 &:=\frac{1}{64\pi}\sum_{\ell=2}^{\infty}\sum_{m=-\ell}^{\ell}
 \sum_{\mathrm{e/o}}D_\ell
 \left|\partial_w\Psi_{\ell m}^{\mathrm{e/o}\,B}(w)\right|^2,
 \label{eq:energy-flux}\\
\dot{\mathcal L}^B(w)
 &:=\frac{1}{64\pi}\sum_{\ell=2}^{\infty}\sum_{m=-\ell}^{\ell}
 \sum_{\mathrm{e/o}}D_\ell
 \nonumber\\
 &\hspace{2em}\times
 \operatorname{Re}\left[
 im\overline{\Psi_{\ell m}^{\mathrm{e/o}\,B}(w)}
 \partial_w\Psi_{\ell m}^{\mathrm{e/o}\,B}(w)\right],
 \label{eq:angular-momentum-flux}
\end{align}
\end{subequations}
where $B=\infty,\mathcal H$. In units $M=1$, the physical radiation rates per unit
boundary time are $\varepsilon^2 \dot{\mathcal E}^B$ and $\varepsilon^2 \dot{\mathcal L}^B$ at this order.
We denote by $\dot{\cal E}_{\ell m}$ and $\dot{\cal{L}}_{\ell m}$ the $\ell,m$ mode projections of the instantaneous rates.
In this work, we will discard the $m=0$ mode contributions since they require a distinct treatment. 

\begin{figure}[tbp]
    \centering
    \includegraphics[width=0.95\linewidth]{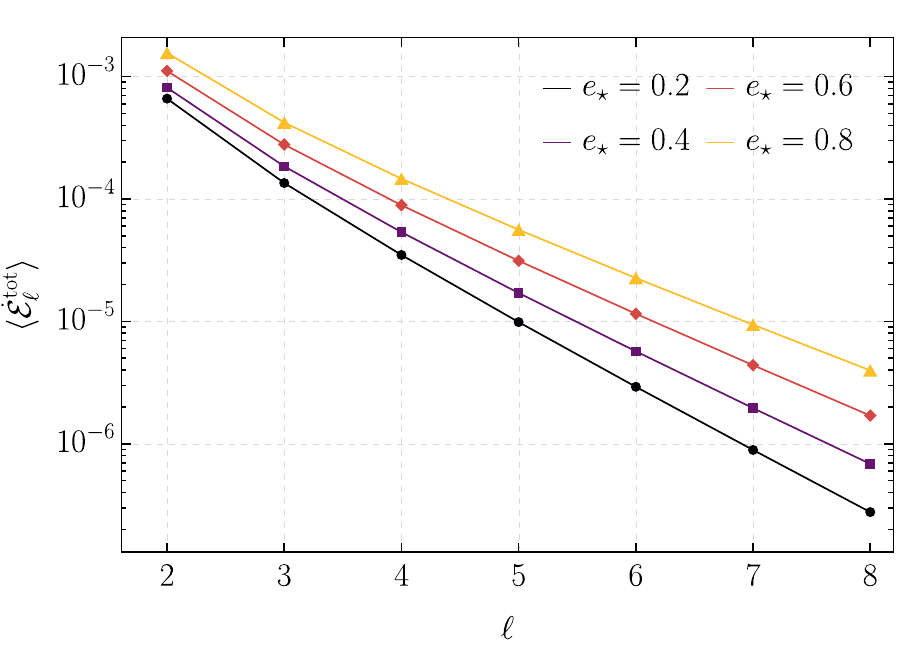}
    \caption{\justifying Contribution of each multipole $\ell$ to the total energy flux for homoclinic orbits.
    The integrated rate $\langle \dot{\mathcal{E}}_\ell^{tot} \rangle$ is the weighted integral of the $\ell$-mode contribution to the total rate ($\dot{\cal E}^{tot}_\ell = \sum_{m=-\ell}^{+\ell} \left(  \dot{\cal E}^{\infty}_{\ell m}+\dot{\cal E}^{\cal H}_{\ell m}  \right)$) integrated over the homoclinic orbit: $\langle \dot{\mathcal{E}}^{tot}_\ell \rangle = \frac{1}{2\pi} \int \dot{\mathcal{E}}^{tot}_\ell (r_p(\psi_r)) \, \dd\psi_r$.
    Each curve corresponds to one eccentricity $e_\star$.
    On this logarithmic scale, the rate decreases exponentially with $\ell$ for $\ell \geq 4$.}
    \label{fig:average_flux_energy_l}
\end{figure}
\begin{figure*}[tp]
    \centering

    \begin{subfigure}{0.49\textwidth}
        \centering
        \includegraphics[width=\linewidth]{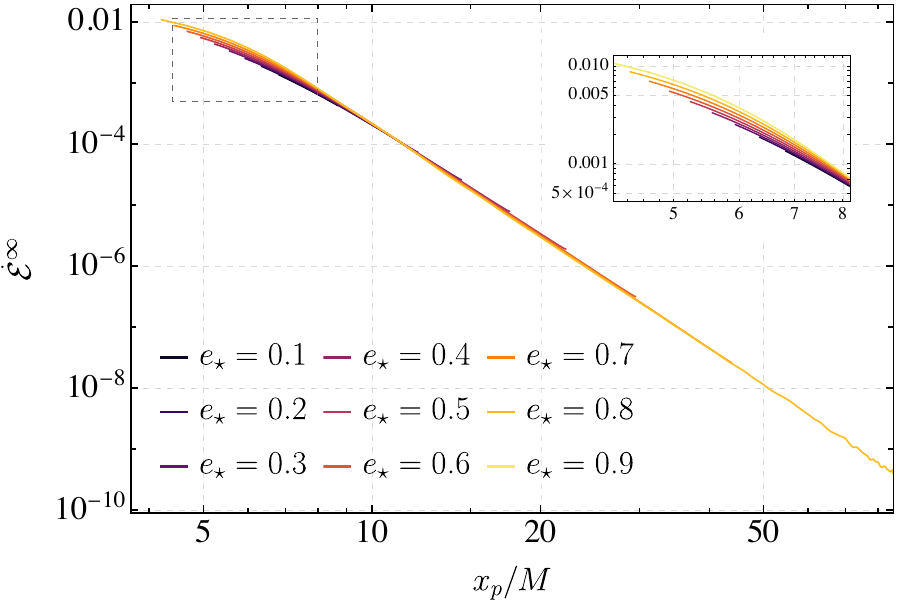}
        \label{fig:flux_energy_total}
    \end{subfigure}
    \hfill
    \begin{subfigure}{0.49\textwidth}
        \centering
        \includegraphics[width=\linewidth]{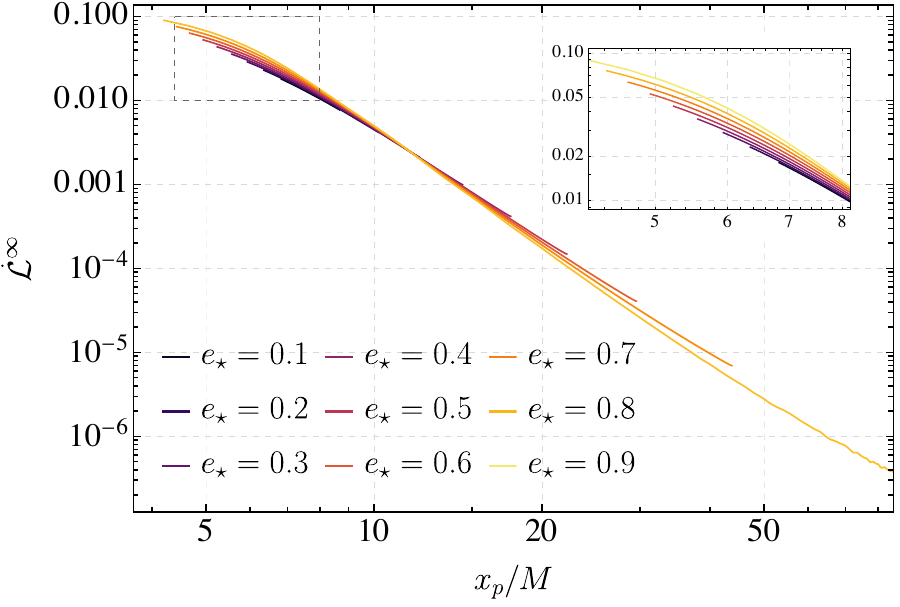}
        \label{fig:flux_momentum_total}
    \end{subfigure}

    \vspace{0.5cm}

    \begin{subfigure}{0.49\textwidth}
        \centering
        \includegraphics[width=\linewidth]{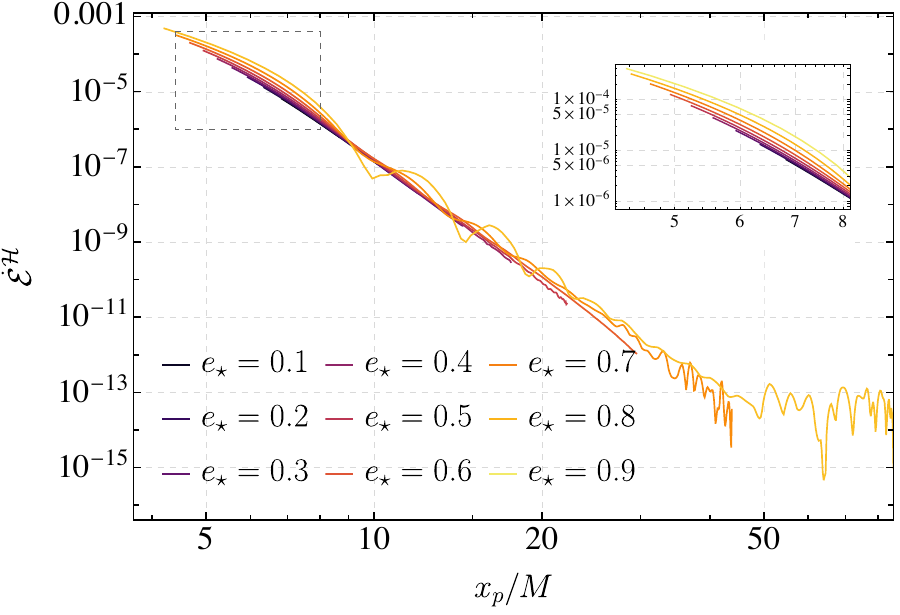}
        \label{fig:flux ratio energy}
    \end{subfigure}
    \hfill
    \begin{subfigure}{0.49\textwidth}
        \centering
        \includegraphics[width=\linewidth]{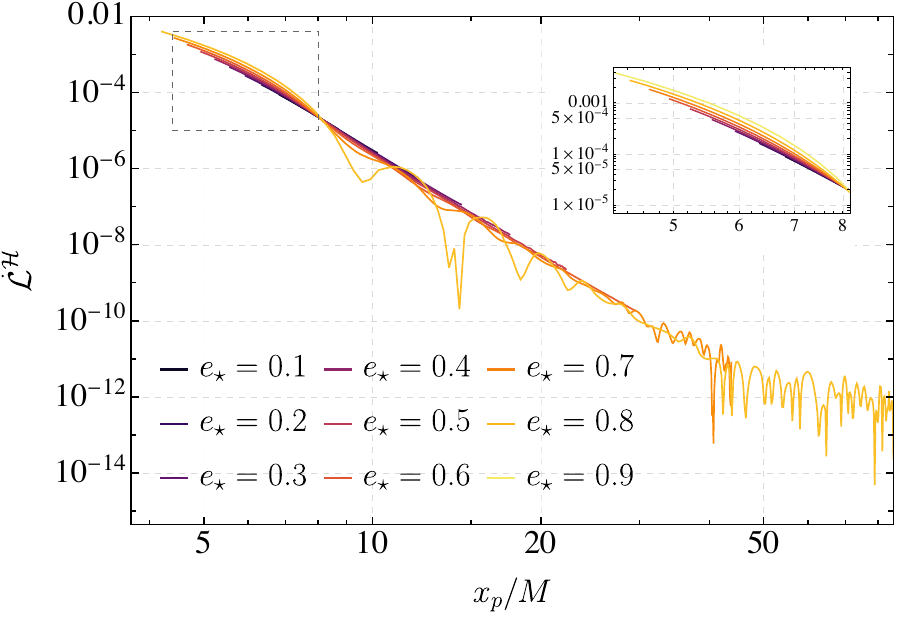}
        \label{fig:flux ratio momentum}
    \end{subfigure}
 \caption{\justifying Instantaneous rates of change of energy (left) and angular-momentum (right)  radiated to infinity, $\dot{\mathcal E}^\infty$ and $\dot{\mathcal L}^\infty$ (top), and absorbed by the horizon, $\dot{\mathcal E}^{\mathcal H}$ and
    $\dot{\mathcal L}^{\mathcal H}$ (bottom), for homoclinic orbits with
    $e_\star=0.1,\ldots,0.9$. 
    The rates are expressed against the 
    particle tortoise coordinate $x_p$ of the outgoing homoclinic branch using the map $w=t_G(r_p,1;r_\star)$ and $x_p=x(r_p)$
    ; each curve ends at the
    apoapsis of its orbit. 
    The insets enlarge the whirl region
    $4\lesssim x_p\lesssim8$ (dashed boxes), where the rates are maximum. 
    The largest energy and angular-momentum fluxes to infinity occur near the whirl and are of order $10^{-2}$ and $10^{-1}$, respectively.
    These rates coincide for all eccentricities and occur at the whirl.
 The rates at the horizon are about two orders of magnitude smaller than those at infinity near the whirl and fall off faster. 
 For $e_\star\gtrsim0.7$ they show oscillations, and beyond $x_p\simeq30$ they reach the numerical noise floor $\sim 10^{-12}$.
 }
    \label{fig:Plots of fluxes}
\end{figure*}
The flux multipoles exhibit an approximately exponential decay with $\ell$ over the resolved range. Figure~\ref{fig:average_flux_energy_l} shows this decay for four eccentricities at separatrix. We compute multipoles up to $\ell=8$ and fit the $\ell=4,\ldots,8$ contributions to estimate the higher-multipole tail. The estimated sum is extended until the relative contribution of an additional multipole falls below $10^{-3}$. 
With this prescription, the extrapolation was required for the instantaneous fluxes at infinity, and the summation is truncated at $\ell=11$. 
For instantaneous fluxes at the horizon the summation is truncated at $\ell = 7$.

To produce the plots in this Section, we use the map $w=t_G(r_p,s_r;r_\star)$ defined in Sec.~\ref{sec:section2}. Figure~\ref{fig:Plots of fluxes} presents energy and angular-momentum fluxes on the outgoing branch ($s_r=1$), using $x_p=x(r_p)$ as the horizontal coordinate. 
Notice that the horizon absorption is much smaller than radiation to infinity over the sampled range. As a reminder, homoclinic trajectories remain at $r_p > r_\star > 4$, and hence outside the light-ring.

We compare our flux results at the circular whirl with the unstable-circular-orbit fluxes of Ref.~\cite{Gundlach:2012aj}. For all sampled eccentricities, the energy fluxes differ by less than $0.092\%$ at infinity and $0.71\%$ at the horizon. 

\begin{figure}[tbp]
    \centering
    \includegraphics[width=0.95\linewidth]{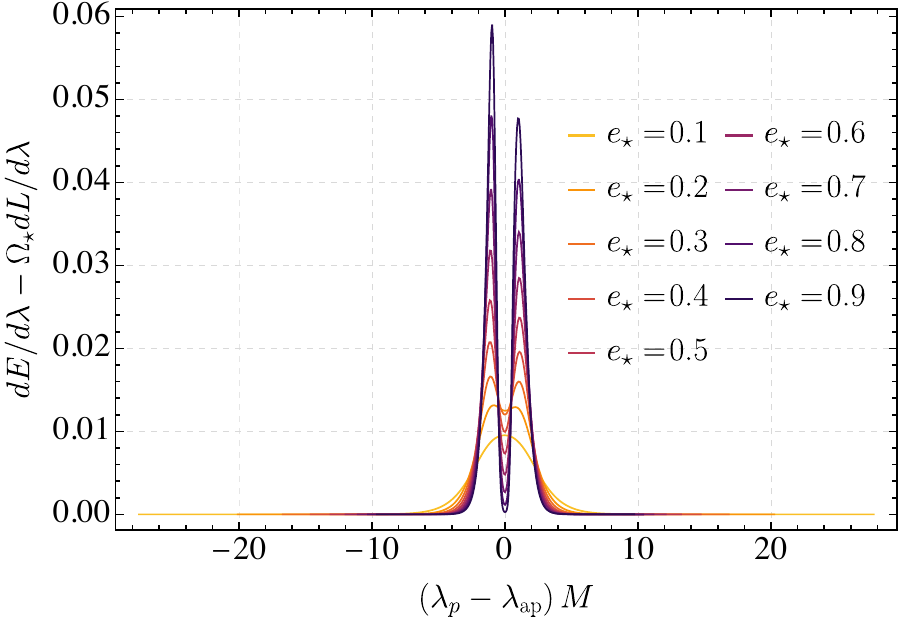}
    \caption{\justifying Mino-time integrand of
Eq.~\eqref{eq:mino-flux-integrand},
$\Omega_\star\,d\mathcal L/d\lambda-d\mathcal E/d\lambda$ (per unit mass
ratio, summed over the rates at infinity and at the horizon), as a
function of $\lambda_p-\lambda_{\rm ap}$ for homoclinic
orbits with $e_\star=0.1,\ldots,0.9$. Since $d\mathcal E=\Omega_\star\,d\mathcal L$
on the circular orbit, the integrand vanishes during the asymptotic whirls,
$\lambda_p\to\pm\infty$, and the integral~\eqref{eq:homoclinic-balance}
converges. Its value comes mainly from the region $|\lambda_p|\lesssim5$
around the apoapsis.}
    \label{fig:integrand Delta}
\end{figure}
The main quantity of interest determining the transition regime as described in Paper~I is the first-order excess in specific energy at fixed critical angular momentum. In terms of the first-order shifts $\Delta E^{(1)}$ and $\Delta L^{(1)}$ accumulated after separatrix crossing, it is
\begin{align}
 \Delta_\#(\psi_{r\star})
 &:=\lim_{\lambda\to+\infty}
 \Bigl[\Delta E^{(1)}(\lambda;\psi_{r\star},r_\star)
 \nonumber\\
 &\quad-\Omega_\star(r_\star)\Delta L^{(1)}(\lambda;\psi_{r\star},r_\star)\Bigr].
 \label{DeltaStar}
\end{align}
The first-order shifts individually grow without bound along an infinite whirl, but their combination is finite. For a circular mode proportional to $e^{-im\Omega_\star w}$, Eqs.~\eqref{eq:fluxes} give $\dot{\mathcal E}^B=\Omega_\star \dot{\mathcal L}^B$, so the asymptotic circular contribution occurring during the whirl exactly cancels out for this combination.

For $\psi_{r\star}=0^+$, the particle crosses the separatrix just after periapsis. Its final approach then covers the complete homoclinic excursion from the unstable circular orbit out to apoapsis and back. The past and future endpoints approach the same circular orbit, up to time and azimuthal translations. With the common circular endpoint normalization of Paper~I, the conservative and bound-field endpoint differences cancel in the integrated balance. 
The resulting coefficient is
\begin{equation}
 \Delta_\#(0^+)
 =\sum_{B=\infty,\mathcal H}\int_{-\infty}^{\infty}
 \left[\Omega_\star \dot{\mathcal L}^B(w)-\dot{ \mathcal E}^B(w)\right] \dd w.
 \label{eq:homoclinic-balance}
\end{equation}
Energy and angular momentum carried to infinity or into the horizon are lost by the particle. Hence the particle combination $\Delta E^{(1)}-\Omega_\star\Delta L^{(1)}$ in Eq.~\eqref{DeltaStar} gives the radiated-flux combination $\Omega_\star\dot{\mathcal L}^B-\dot{\mathcal E}^B$ in the complete-orbit balance~\eqref{eq:homoclinic-balance}.

To relate Eq.~\eqref{eq:homoclinic-balance} to the Mino time plots, use $w=t_G(r_p(\lambda),s_r)$ on each boundary. The integration measure becomes
\begin{equation}
\begin{aligned}
 &\left[\Omega_\star \dot{\mathcal L}^B(w)- \dot{\mathcal E}^B(w)\right]dw
 \\
 &\qquad=\frac{E_\star r_p(\lambda)^3}{r_p(\lambda)-2}
 \left[\Omega_\star \dot{\mathcal L}^B- \dot{\mathcal E}^B\right]
 \bigl(t_G(r_p(\lambda),s_r)\bigr)\dd\lambda.
\end{aligned}
 \label{eq:mino-flux-integrand}
\end{equation}
Fig.~\ref{fig:integrand Delta} shows the resulting balance integrand (for the homoclinic solution, both branches are included).
It is positive on the resolved trajectory for the sampled eccentricities, while 
Table~\ref{tab:delta and v vs eccentricity}
shows its integral evaluated over the complete excursion along the homoclinic orbit.

\begin{table}
    \centering
    \begin{tabular}{ccc}
        \hline\hline
        $e_\star$ & $\Delta_\#(0^+)$ & $v_\#/\sqrt{\varepsilon}$ \\
        \hline
        $0.1$ & $0.05364$ & $-10.11$ \\
        $0.2$ & $0.06540$ & $-10.00$ \\
        $0.3$ & $0.07128$ & $-9.473$ \\
        $0.4$ & $0.07556$ & $-8.945$ \\
        $0.5$ & $0.07987$ & $-8.511$ \\
        $0.6$ & $0.08497$ & $-8.189$ \\
        $0.7$ & $0.09129$ & $-7.972$ \\
        $0.8$ & $0.09892$ & $-7.843$ \\
        $0.9$ & $0.1086$  & $-7.808$ \\
        \hline\hline
    \end{tabular}
   \caption{Numerical values for the specific energy excess $\Delta_\#(0^+)$ and normalized transition velocity $v_\#/\sqrt{\varepsilon}$, for a sample of eccentricities $e_\star$.}
    \label{tab:delta and v vs eccentricity}
\end{table}

The complete-orbit coefficient $\Delta_\#(0^+)$ is positive at each of the nine sampled eccentricities, $e_\star=0.1,\ldots,0.9$. In Schwarzschild spacetime this yields the inward Mino-time transition velocity of Paper~I~\cite{Barack:2026iej},
\begin{equation}
 v_\#=-\sqrt{2E_\star r_\star^4
 \varepsilon\Delta_\#(0^+)}
 +o(\sqrt{\varepsilon}),
 \label{eq:transition-velocity-balance}
\end{equation}
at fixed nonzero $e_\star$. The positive energy excess therefore supplies crossing data for plunge after the final outward excursion and return, in the $\psi_{r\star}=0^+$ limit.

For a partial homoclinic segment, a cumulative asymptotic flux integral need not equal the corresponding change in the particle's orbital constants: the bound-field endpoint terms need not cancel. Consequently, the positivity of the plotted cumulative fluxes does not establish $\Delta_\#>0$ for every initial crossing phase. Nor does the present eccentricity sample establish its sign above $e_\star=0.9$. Determining the generic-phase coefficient requires the local gravitational self-force or an equivalent balance construction that retains its endpoint terms.

\begin{figure*}[tp]
        \centering
    \begin{subfigure}{0.49\textwidth}
        \centering
        \includegraphics[width=\linewidth]{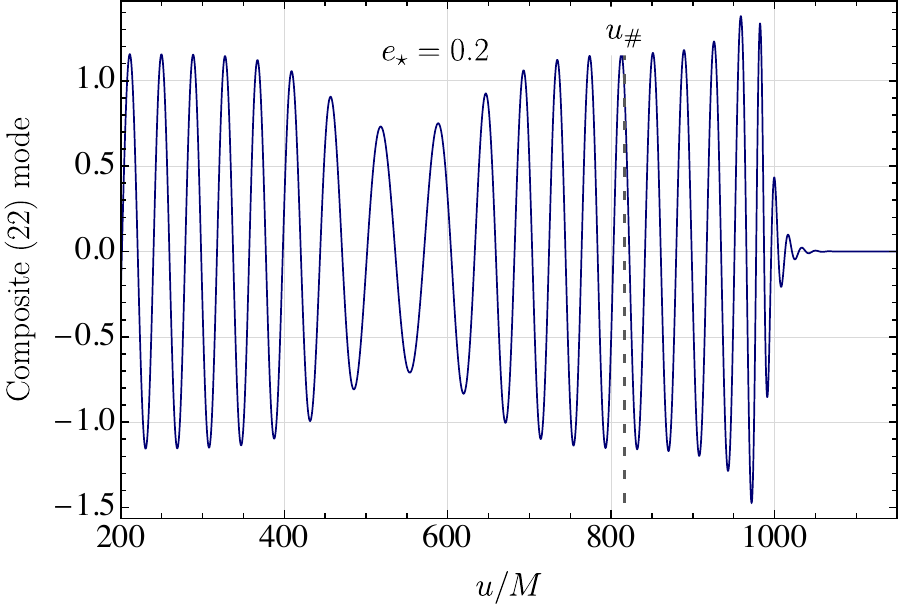}
    \end{subfigure}
    \hfill
    \begin{subfigure}{0.49\textwidth}
        \centering
        \includegraphics[width=\linewidth]{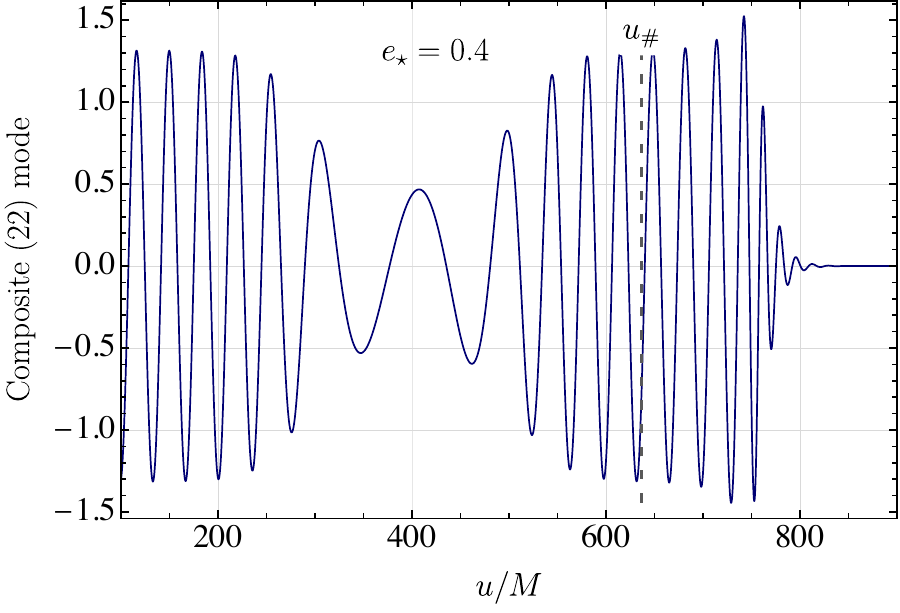}
    \end{subfigure}
    \hfill
        \begin{subfigure}{0.49\textwidth}
        \centering
        \includegraphics[width=\linewidth]{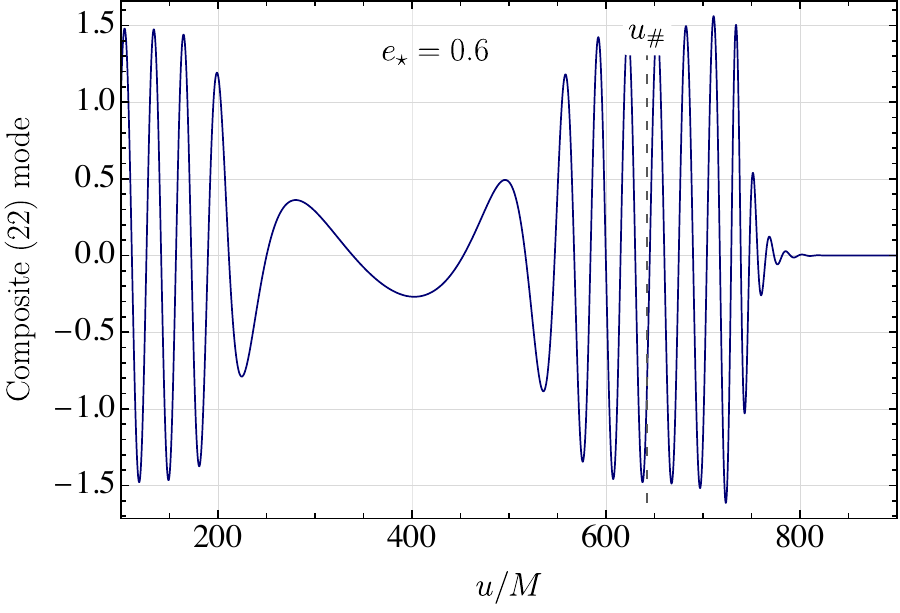}
    \end{subfigure}
    \hfill
    \begin{subfigure}{0.49\textwidth}
        \centering
        \includegraphics[width=\linewidth]{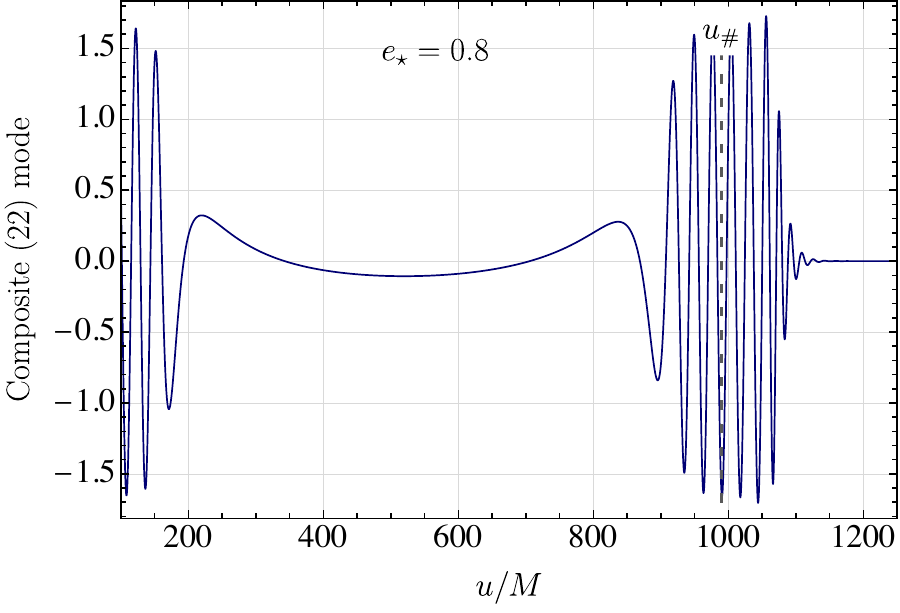}
    \end{subfigure}
\caption{\justifying 
Real part of the composite $(2,2)$ mode per unit mass
ratio, $h_{22}^{+}/\varepsilon$, for
$\varepsilon=10^{-5}$, $\psi_{r\star}=\sqrt{\varepsilon}$, and
$e_\star=0.2$, $0.4$, $0.6$, $0.8$. 
Equation~\eqref{eq:composite-waveform} adds the aligned homoclinic and critical-plunge modes and subtracts their common circular contribution.
The separatrix is crossed at $u=0$.
Each waveform starts in a whirl at frequency $2\Omega_\star$, slows down
and weakens during the radial excursion to apoapsis, returns to the
whirl at $u \sim u_\#$ where the critical plunge part of the composite waveform starts to dominate.
The dashed vertical line marks the onset of plunge $u_\#$ defined in Eq.~\eqref{defusharp} using the time convention of Eq.~\eqref{phasespacewaveform}.
}
    \label{fig:composite-22e06}
\end{figure*}
\subsection{Representative composite waveforms}
\label{subsec:composite-results}

We now evaluate the composite modes~\eqref{eq:composite-waveform} along the transition-to-plunge evolution of Paper~I~\cite{Barack:2026iej}. 
In this evolution, the secondary first crosses the separatrix at Mino time $\lambda=0$ and then follows different epochs before eventually reaching the event horizon of the primary.
The first epoch is the final approach, defined to be the period for which $r_p(\lambda) > r_\star$. 
Along the trajectory, the energy and angular momentum evolve in such a way that the secondary has an excess of energy (given by $\Delta_\#(\psi_{r\star})$) when it approaches the peak of the radial potential.
Consequently, it misses the next periapsis and reaches the onset of plunge at $\lambda=\lambda_\#$. 
There, it crosses the peak of the effective potential with the small Mino-time velocity $v_\#=O(\sqrt{\varepsilon})$ given by Eq. \eqref{eq:transition-velocity-balance}. 
It finally follows the critical plunge and crosses the horizon at $\lambda=\lambda_{\mathcal H}$. 
The geodesic waveforms $\bar h^{\rm hom}_{\ell m}$ and $\bar h^{\rm pl}_{\ell m}$ entering Eq.~\eqref{eq:composite-waveform} are those validated in Secs.~\ref{sec:numerical validation} and~\ref{subsec:time-domain-comparison}. 
The orbital solution of Paper I supplies the alignment data of Sec.~\ref{subsec:composite-alignment}. 
Once these data are known, each composite waveform follows from the online steps of Sec.~\ref{subsec:composite-evaluation}.

The only self-force input of the transition model is the energy excess $\Delta_\#(\psi_{r\star})$. 
In the present case, the available data allows us to evaluate this energy excess in the limit $\psi_{r\star} \to 0^+$ reducing the computation to the complete-orbit balance law~\eqref{eq:homoclinic-balance}. Table~\ref{tab:delta and v vs eccentricity} gives the resulting values.
The generic model developed in Paper~I is valid for the separatrix crossing phases $\psi_{r\star} \gg  \sqrt{\varepsilon}$ while several cases arise when $\psi_{r\star}=\sqrt{\varepsilon}$ as discussed in the conclusions of Paper I \cite{Barack:2026iej}. Here we take $\psi_{r\star}=\sqrt{\varepsilon}$ and select the branch that makes a final excursion to apoapsis before plunging. 
The separatrix is thus crossed just after a periapsis passage, at $r_p^\star-r_\star=O(\varepsilon)$. 
Since $\Delta_\#(\sqrt{\varepsilon})=\Delta_\#(0^+)+O(\varepsilon)$,  the complete-orbit value of the energy excess is valid at leading order as $\psi_{r\star}\to 0^+$.

Since the inspiral waveform is not matched here, the time and azimuth at separatrix crossing are free. 
We set $t_p(0)=\phi_p(0)=0$, so that $u=0$ labels the crossing. 
Finally, the circular amplitudes $\mathcal H^\star_{\ell m}(r_\star)$ follow from Eq.~\eqref{eq:composite-circular-amplitude}, with the kernels~\eqref{eq:kernel} evaluated on the source terms~\eqref{eq:source-coefficients} at $\dot r_G=0$.

\begin{figure}[tbp]
    \centering
    \includegraphics[width=\linewidth]{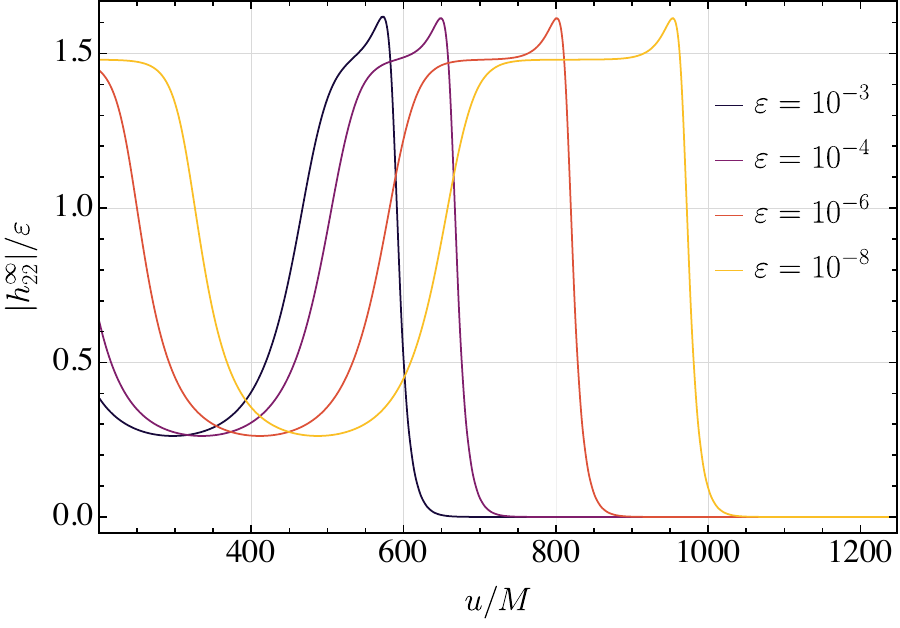}
    \caption{Amplitude of the composite $(2,2)$ mode for $e_\star=0.6$ and various values of the mass ratio. 
    At fixed eccentricity, the peak occurs later as $\varepsilon$ decreases, reflecting the logarithmic scaling of the plunge-onset time.}
    \label{fig:composite-22-eps}
\end{figure}
The alignment of Sec.~\ref{subsec:composite-alignment} requires the Mino-time interval $\lambda_{\rm LR}^G-\lambda_{\rm ap}$ between the last apoapsis and the light-ring crossing. 
It can be written in closed form. 
We define the (Mino) timescale of the unstable circular orbit~\cite{Barack:2026iej}
\begin{equation}
 \Gamma_\star:=\sqrt{\frac{r_\star-3}{r_\star(6-r_\star)}} .
 \label{eq:composite-lyapunov}
\end{equation}
The matching of Paper~I fixes the onset of plunge at $\lambda_\#-\lambda_{\rm ap}=\Gamma_\star\log[16e_\star r_\star^2/((6+2e_\star)\Gamma_\star|v_\#|)]$, see Eq. (72) of \cite{Barack:2026iej}.  
Evaluating the plunge geodesic at $r_p=3$ using Eqs. (65) and (75) of \cite{Barack:2026iej} then gives
\begin{equation}
 \lambda_{\rm LR}^{G}-\lambda_{\rm ap}
 =\Gamma_\star\left[- \log \varepsilon+\beta_\star\right]+o(1),
 \label{eq:composite-matched-interval}
\end{equation}
with
\begin{align}
 \beta_\star&:=2\log\frac{16e_\star r_\star^2}{(6+2e_\star)\Gamma_\star|\hat v_\#|}\nonumber \\
 &\quad-\operatorname{arccosh}\!\left[1+\frac{12e_\star r_\star}{(6+2e_\star)(r_\star-3)}\right].\label{eq:composite-beta}
\end{align}
Here $\hat v_\#:=v_\#/\sqrt{\varepsilon}$ is the normalized velocity in Table~\ref{tab:delta and v vs eccentricity}. With the complete-orbit value of $\Delta_\#$ used here, the crossing phase only enters the alignment through the apoapsis time $\lambda_{\rm ap}$.
Inserting Eq.~\eqref{eq:composite-matched-interval} into Eqs.~\eqref{eq:composite-plunge-shifts} gives the relative placement of the two geodesic waveforms,
\begin{subequations}\label{eq:composite-relative-shifts}
\begin{align}
 \delta\phi^{\rm pl}-\delta\phi^{\rm hom}
 &=L_\star \Gamma_\star\left[- \log \varepsilon+\beta_\star\right],
 \label{eq:composite-relative-phase}\\
 \delta t^{\rm pl}-\delta t^{\rm hom}
 &=\frac{L_\star \Gamma_\star}{\Omega_\star}\left[- \log \varepsilon+\beta_\star\right]
 +c^{\rm hom}-c^{\rm pl}.
 \label{eq:composite-relative-time}
\end{align}
\end{subequations}
This makes explicit the $|\log\varepsilon|$ scaling of the transition time. Equation~\eqref{eq:time-primitive} gives
$c^{\mathrm{hom}}(r_\star)=F_\star(r_\star)$ and
$c^{\mathrm{pl}}(r_\star)=F_\star(3)-F_\star(r_\star)$, where
\begin{align}
 F_\star(r)
 &:=\frac{r(r_\star-2)}{r_\star-4}\,g(r;r_\star)-4\operatorname{arctanh}\frac{g(r;r_\star)}{2} \nonumber\\
 &\quad+\frac{2(r_\star-2)(r_\star^2-r_\star-8)}{(r_\star-4)^{3/2}}\arctan\frac{g(r;r_\star)}{\sqrt{r_\star-4}} \ .
 \label{eq:clock-offset-primitive}
\end{align}

\begin{figure*}[tp]
        \centering
    \begin{subfigure}{0.49\textwidth}
        \centering
        \includegraphics[width=\linewidth]{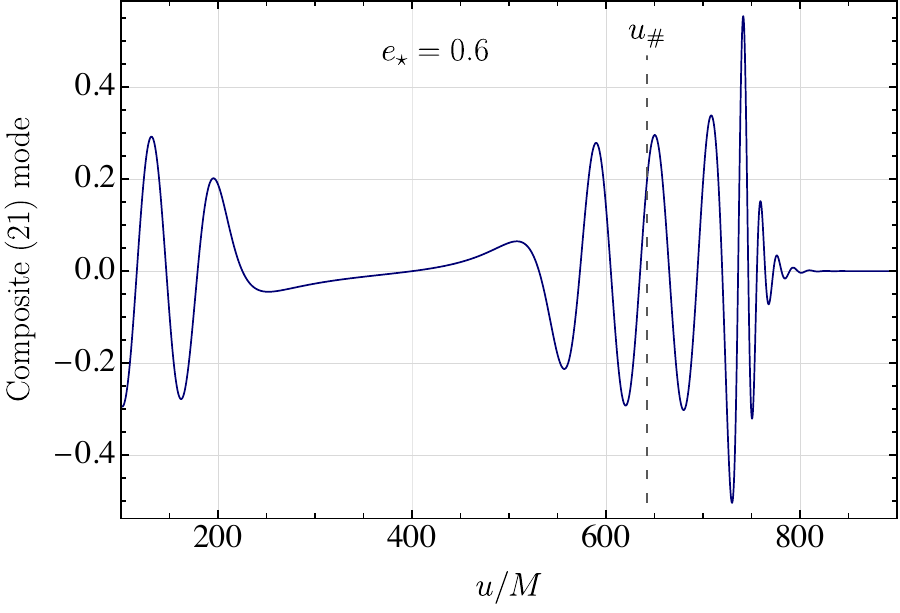}
    \end{subfigure}
    \hfill
    \begin{subfigure}{0.49\textwidth}
        \centering
        \includegraphics[width=\linewidth]{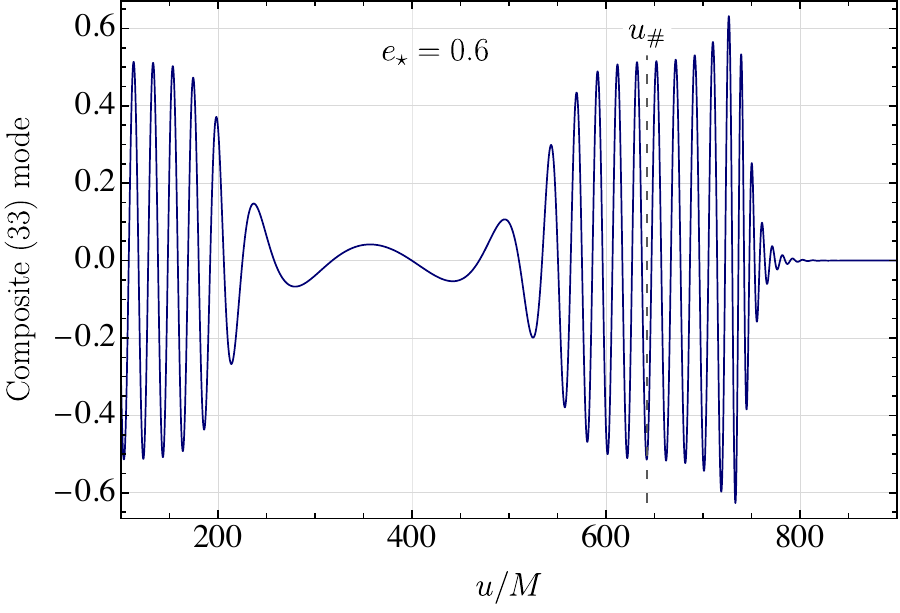}
    \end{subfigure}
    \hfill
        \begin{subfigure}{0.49\textwidth}
        \centering
        \includegraphics[width=\linewidth]{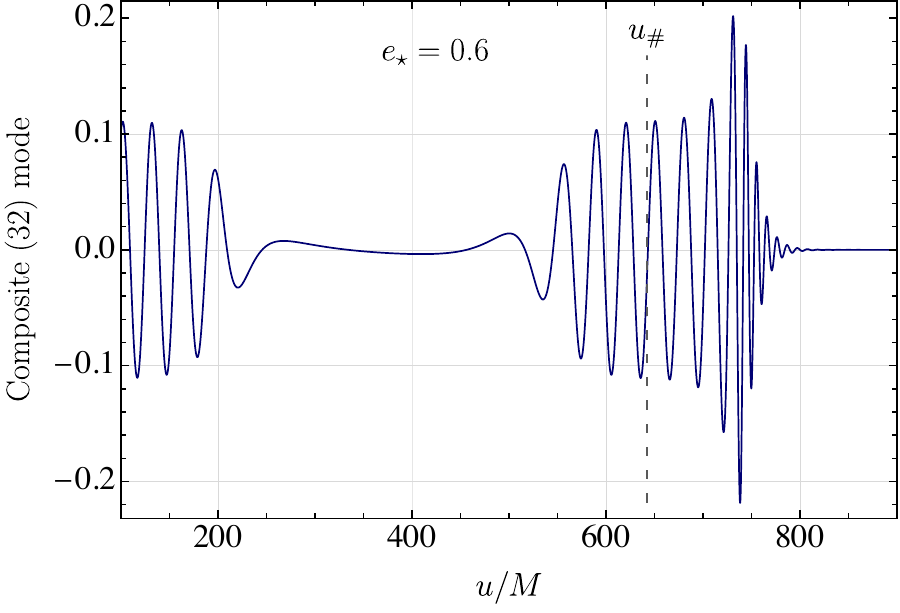}
    \end{subfigure}
    \hfill
    \begin{subfigure}{0.49\textwidth}
        \centering
        \includegraphics[width=\linewidth]{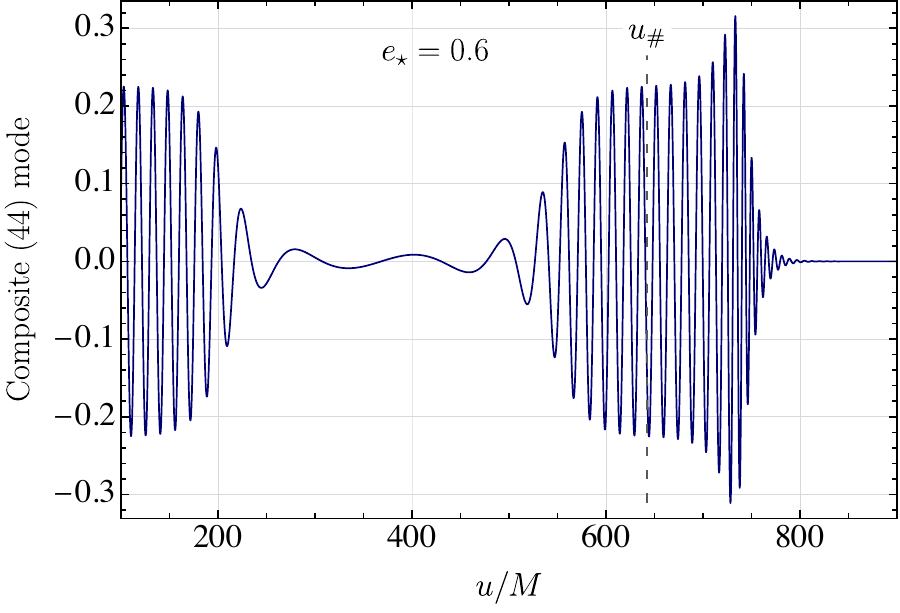}
    \end{subfigure}
\caption{\justifying Real parts of the composite subdominant modes
$(2,1)$, $(3,3)$, $(3,2)$, and $(4,4)$ per unit mass ratio,
$h^+_{\ell m}/\varepsilon$, for $e_\star=0.6$,
$\varepsilon=10^{-5}$, and $\psi_{r\star}=\sqrt{\varepsilon}$. 
All modes share the whirl behavior of the composite $(2,2)$ mode in Fig.~\ref{fig:composite-22e06}. 
They oscillate at $m\Omega_\star$ during the
whirls and are suppressed during the radial excursion to apoapsis. 
After the plunge, each mode rings down at its own fundamental quasinormal frequency. 
The dashed vertical line marks the onset of plunge $u_\#$ defined in Eq.~\eqref{defusharp}, which is common to all modes.}
    \label{fig:composite-hm}
\end{figure*}
To mark the orbital events on the composite waveform, we use the retarded-time label $u=t_p(\lambda)-R$, with $R$ fixed by $u=0$ at separatrix crossing. 
The homoclinic reference time vanishes at the last apoapsis,
$t_G^{\rm hom}(r_{\rm ap})=0$, and the plunge reference time vanishes
at light-ring crossing, $t_G^{\rm pl}(3)=0$. The time translations
in Eq.~\eqref{eq:composite-geodesic-shifts} therefore place these
events at
\begin{equation}
 u_{\rm ap}:=\delta t^{\rm hom},\qquad
 u_{\rm LR}:=\delta t^{\rm pl}.
 \label{eq:composite-markers}
\end{equation}
Since Eq.~\eqref{eq:composite-waveform} combines the aligned waveforms
at a common retarded time $u$, we use $u_{\rm ap}$ and $u_{\rm LR}$ to
mark these two reference-geodesic events on the composite waveform.

To mark the onset of plunge, we solve $t_p(\lambda)$ by integrating $dt_p/d\lambda=E_\star r_p^3/(r_p-2)$ along the composite radial solution of Paper I. 
The time of the onset of plunge is then
\begin{equation}\label{defusharp}
    u_\# := t_p(\lambda_\#).
\end{equation}
The horizon crossing at $\lambda_{\mathcal H}$ corresponds to $u\to+\infty$.


Figure \ref{fig:composite-22e06} shows the composite $(2,2)$ mode for different eccentricities.
The waveform first follows the zoom-whirl structure of the final approach.
Then, around $u=u_\#$, namely at the moment corresponding to the onset of the plunge, the amplitude is close to the circular value $\varepsilon|\mathcal H_{22}^\star(r_\star)|$ and the frequency to $2\Omega_\star$. 
After the transition time, the composite mode reproduces the critical-plunge waveform of Sec.~\ref{subsec:time-domain-comparison} (translated by $\delta t^{\rm pl}$ and rotated by $\delta\phi^{\rm pl}$).  
The frequency increases up to a maximum at $u \sim u_{LR}$, and the amplitude up to the peak at $u_{\rm LR}+\delta u_{\rm peak}$, with $\delta u_{\rm peak}$ from Table~\ref{tab:upeaks}.
The homoclinic contribution alters the peak properties in Table~\ref{tab:data_peak} only through $h_{22}^{\rm hom}-h_{22}^\star$; they are not affected by the final approach at leading order.


The composite modes per unit mass ratio depend on $\varepsilon$ only through the time shifts and azimuthal rotations
that align the two reference homoclinic and critical plunge waveforms.
By Eqs.~\eqref{eq:composite-relative-shifts}, decreasing $\varepsilon$ at fixed $e_\star$ delays the plunge relative to the last apoapsis by a time interval that grows as $|\log\varepsilon|$.
Figure~\ref{fig:composite-22-eps} illustrates this delay in the $(2,2)$ amplitude at $e_\star=0.6$.

Figure~\ref{fig:composite-hm} displays the mode content for $e_\star=0.6$. 
Since the time shifts are fixed by the orbit, the last apoapsis and
light-ring crossing are marked at the same retarded times $u_{\rm ap}$
and $u_{\rm LR}$ in every $(\ell,m)$ mode. 
During the whirls, each mode is close to $\varepsilon\mathcal H_{\ell m}^\star e^{-im(\Omega_\star u+\phi_\star)}$, with frequency $m\Omega_\star$. 
After $u_{\rm LR}$, each mode rings down at its own fundamental quasinormal frequency, as for the critical plunges of Sec.~\ref{subsec:time-domain-comparison}. 

These are leading-order composite waveforms. For generic crossing phases, the evaluation of this Section is unchanged except for two inputs: $\Delta_\#(\psi_{r\star})$ must be used in place of $\Delta_\#(0^+)$, and the crossing translations~\eqref{eq:composite-approach-shifts} must be adapted to the initial conditions of the inspiral.
The precomputed radiation data remain the same. Composite waveforms over the full $(e_\star,\psi_{r\star})$ parameter space will therefore follow directly once the gravitational self-force along homoclinic orbits becomes available.

\section{Conclusion}
\label{sec:conclusion}

A small body on an eccentric inspiral can make one last excursion to
apoapsis after crossing the separatrix between bound motion and plunge.
We constructed the gravitational waveform from this last excursion through
ringdown for a nonspinning black hole at leading order in the mass ratio.
In the description of Paper~I~\cite{Barack:2026iej}, the excursion follows a
homoclinic orbit that leaves an unstable circular orbit and returns to it.
The critical plunge leaves the same circular orbit towards the horizon.
We solved the Regge--Wheeler--Zerilli equations in the frequency domain.
Isolating the radiation from the circular whirls analytically allowed us
to compute each waveform over the full duration of its orbit.

By matching the two waveforms during their common whirl, we obtained a
signal that weakens on the way to apoapsis, builds up on the return, and
ends in merger and ringdown. At fixed eccentricity, the time from the last
apoapsis to plunge grows logarithmically as the mass ratio decreases.
The plunge waveform approaches the known result for a plunge from the
innermost stable circular orbit as the eccentricity tends to
zero~\cite{Kuchler:2025hwx}. As the eccentricity increases, the dominant
radiation reaches a higher peak at an earlier time relative to light-ring
crossing, in agreement with independent time-domain waveforms~\cite{Faggioli:2025hff}.

The small body's inward speed at the onset of plunge is set by how much
its energy exceeds that of the unstable circular orbit with the same
angular momentum. When the separatrix is crossed just after periapsis, the
final excursion covers a complete homoclinic orbit. In that case we could
infer the energy excess from the energy and angular momentum carried to
infinity and into the horizon. Its positive value at every eccentricity
examined supports the picture of plunge on the return from the excursion.
Earlier calculations differ on how strongly the ringdown depends on the
radial phase at transition~\cite{Becker:2025zzw,Faggioli:2026alx}. Our
calculation at a single crossing phase leaves that question open.

\emph{Future directions.} The main missing input for the eccentric
waveform model is the energy excess for arbitrary crossing phase. A
self-force code could determine it for every phase by integrating the
local gravitational self-force from each crossing point along the remaining
homoclinic orbit. A second direction is to extend the waveforms to spinning
black holes. A Teukolsky calculation for equatorial Kerr homoclinic orbits
could supply the waveform and fluxes of the last excursion. Together
with the Kerr matching of Paper~I and existing critical-plunge
waveforms~\cite{Faggioli:2025hff}, these data would show how black-hole
spin changes the signal from the last excursion through ringdown for asymmetric-mass black hole binaries.

\section*{Acknowledgments}
We thank the authors of Ref.~\cite{Faggioli:2025hff} for providing the time-domain waveform data used in our comparisons. A.C.\ is a Senior Research Associate and G.C.\ is a Research Director of the Fonds de la Recherche Scientifique-FNRS. The work of A.C.\ and G.L.\ was supported by FNRS under Grant No.~T.0047.24. G.A.P. acknowledges the support of the Win4Project grant ETLOG of the Walloon Region for the Einstein Telescope. C.W.\ acknowledges the support of the ERC Consolidator/UKRI Frontier Research Grant GWModels (selected by the ERC and funded by UKRI [grant number EP/Y008251/1]). 
Computational resources have been provided by the Consortium des Équipements de Calcul Intensif (CÉCI), funded by the FNRS under Grant No.~2.5020.11 and by the Walloon Region. The code used for the calculation of the orbits, and all numerical checks is available in the GitHub repository~\cite{Lhost_MR_model_eccentric}. Large data sets are available on Zenodo~\cite{lhost_2026_25118261}.
The authors acknowledge the use of ChatGPT Astra to help suggest and phrase some arguments and check computations and Claude Opus for code development. All AI-generated content was entirely reviewed and revised. The authors take full responsibility for all content.
This work makes use of the Black Hole Perturbation Toolkit.

\appendix

\section{Tensor harmonics}
\label{app:harmonics}

We follow the conventions of \cite{Kuchler:2025hwx}, which agree with those of Appendix~A of \cite{Martel:2005ir}. The scalar spherical harmonics are
\begin{equation} \label{Ylm_def}
Y^{\ell m}(\theta,\phi) = \sqrt{\frac{(2\ell+1)(\ell-m)!}{4\pi(\ell+m)!}}\, P^m_\ell(\cos\theta)\, e^{im\phi} \,,
\end{equation}
where $P^m_\ell$ are the associated Legendre functions. They satisfy $\Delta_{\mathbb{S}^2} Y^{\ell m} = -\ell(\ell+1)\, Y^{\ell m}$, where $\Delta_{\mathbb{S}^2}$ is the Laplace--Beltrami operator on the unit $2$-sphere.

The even- and odd-parity vector and tensor harmonics are built from $Y^{\ell m}$. In the coordinates $(\theta,\phi)$ of the $2$-sphere, the even-parity vector harmonics are
\begin{equation}
    Y_\theta^{\ell m} = \partial_\theta Y^{\ell m} \,, \qquad
    Y_\phi^{\ell m} = \partial_\phi Y^{\ell m} \,,
\end{equation}
and the odd-parity ones are
\begin{equation}
    X_\theta^{\ell m} = -\frac{1}{\sin \theta}\, \partial_\phi Y^{\ell m} \,, \qquad
    X_\phi^{\ell m} = \sin\theta\, \partial_\theta Y^{\ell m} \,.
\end{equation}
The even-parity rank-two (symmetric, twice covariant) tensor harmonics are
\begin{align}
Y^{\ell m}_{\theta\theta} &= \left[ \partial_\theta^2 + \frac{\ell(\ell+1)}{2} \right] Y^{\ell m} \,, \\[2pt]
Y^{\ell m}_{\theta\phi} &= \left[ \partial_\theta \partial_\phi - \cot\theta\, \partial_\phi \right] Y^{\ell m} \,, \\[2pt]
Y^{\ell m}_{\phi\phi} &= \left[ \partial_\phi^2 + \sin\theta \cos\theta\, \partial_\theta + \frac{\ell(\ell+1)}{2}\, \sin^2\!\theta \right] Y^{\ell m} \,,
\end{align}
and the odd-parity ones are
\begin{align}
X^{\ell m}_{\theta\theta} &= -\frac{1}{\sin\theta} \left[ \partial_\theta \partial_\phi - \cot\theta\, \partial_\phi \right] Y^{\ell m} \,, \\[2pt]
X^{\ell m}_{\theta\phi} &= \frac{1}{2} \left[ \sin\theta\, \partial_\theta^2 - \frac{1}{\sin\theta}\, \partial_\phi^2 - \cos\theta\, \partial_\theta \right] Y^{\ell m} \,, \\[2pt]
X^{\ell m}_{\phi\phi} &= \sin\theta \left[ \partial_\theta \partial_\phi - \cot\theta\, \partial_\phi \right] Y^{\ell m} \,.
\end{align}
The vector harmonics are defined for $\ell \geq 1$ and the tensor harmonics for $\ell \geq 2$. The tensor components are symmetric, e.g.\ $Y^{\ell m}_{\phi\theta} = Y^{\ell m}_{\theta\phi}$.
We will relate these tensor harmonics to the spin-weighted
harmonics used in the strain decomposition~\eqref{eq:strain-decomposition}.
We start by introducing the complex dyad on the unit sphere,
\begin{equation}
 \bar m^A:=\frac{1}{\sqrt{2}}(1,-i\csc\theta),
 \label{eq:unit-sphere-polarization-dyad}
\end{equation}
where $A=\theta,\phi$, and set $m^A:=(\bar m^A)^*$. Its normalization is
$\Omega_{AB}m^A\bar m^B=1$ and $\Omega_{AB}m^Am^B=0$, with
$\Omega_{AB}:=\operatorname{diag}(1,\sin^2\theta)$.
The corresponding spacetime polarization vector has angular
components $\bar m^A/r$.

For a field $\eta_s$ of spin weight $s$, define the spin-lowering
operator by
\begin{equation}
 \bar\eth\eta_s
 :=-\left(\partial_\theta-i\csc\theta\,\partial_\phi
                 +s\cot\theta\right)\eta_s.
 \label{eq:spin-lowering-definition}
\end{equation}
We use unit-normalized spin-weighted spherical harmonics with
${}_0Y_{\ell m}=Y^{\ell m}$. Applying the spin-lowering operator
twice gives
\begin{equation}
 \bar\eth^2Y^{\ell m}
 =\sqrt{(\ell-1)\ell(\ell+1)(\ell+2)}\,{}_{-2}Y_{\ell m}.
 \label{eq:spin-lowering-twice}
\end{equation}
Substituting the tensor components above and using the scalar harmonic
eigenvalue equation therefore yields
\begin{subequations}\label{eq:tensor-spin-contractions}
\begin{align}
 Y_{AB}^{\ell m}\bar m^A\bar m^B
 &=\frac12\bar\eth^2Y^{\ell m}
 =\frac{\sqrt{D_\ell}}2\,{}_{-2}Y_{\ell m},
 \label{eq:even-tensor-spin-contraction}\\
 X_{AB}^{\ell m}\bar m^A\bar m^B
 &=-\frac{i}{2}\bar\eth^2Y^{\ell m}
 =-i\frac{\sqrt{D_\ell}}2\,{}_{-2}Y_{\ell m}.
 \label{eq:odd-tensor-spin-contraction}
\end{align}
\end{subequations}
All harmonics in these identities are evaluated at the same
$(\theta,\phi)$. The conversion changes the spin weight but preserves
$\ell$ and $m$, and fixes the relative phase of the two parity sectors.

To apply these identities, let $C_{AB}$ denote the Bondi shear,
defined by the angular metric expansion
$g_{AB}=r^2\Omega_{AB}+rC_{AB}+O(1)$ at fixed retarded time $u$ in a radiative frame. At first order in the mass ratio, the radiative
reconstruction~\cite[Eq.~(6.13)]{Martel:2005ir} gives
\begin{align}
 C_{AB}
 &=\varepsilon\sum_{\ell m}
 \Bigl(\Psi_{\ell m}^{\mathrm e\,\infty}Y_{AB}^{\ell m}
       +\Psi_{\ell m}^{\mathrm o\,\infty}X_{AB}^{\ell m}\Bigr),
 \label{eq:radiative-angular-metric}
\end{align}
where the radiation fields depend on $u$ and the tensor harmonics on
$(\theta,\phi)$. The asymptotic polarizations satisfy
\begin{equation}
 \lim_{\substack{r\to\infty\\u\ \mathrm{fixed}}}
 r(h_+-ih_\times)
 =C_{AB}\bar m^A\bar m^B.
 \label{eq:strain-polarization-projection}
\end{equation}
Equations~\eqref{eq:tensor-spin-contractions} then give
Eq.~\eqref{eq:waveform as function of psi} at $B=\infty$ upon
comparison with Eq.~\eqref{eq:strain-decomposition}.

\section{Boundary conditions near the horizon and at infinity}
\label{app:BC}
This appendix presents the recursion relations for the boundary conditions~\eqref{eq:series-near-horizon}-\eqref{eq:series-near-infinity}, implemented in the Mathematica package~\textsc{HSCSolverHomogeneousRWZ}~\cite{HSCSolverHomogeneousRWZ}. It is convenient to recast Eq.~\eqref{eq:transformed-homogeneous-RWZ} in its normal form
\begin{equation}
\bigg[ \frac{\dd^2}{\dd r^2}  + p^\pm_H(r)\, \frac{\dd}{\dd r} + q^{\mathrm{e/o}}(r)\, \bigg] \mathcal{\widehat X}_\ell^{\mathrm{e/o\,in/up}} = 0,
  \label{eq:normal-form-homogeneous-RWZ}
\end{equation}
where
\begin{align}
  p^\pm_H(r) &= \frac{2\,(1 \pm i\omega r^2)}{r(r-2)}, \label{eq:p}\\
  q^{\mathrm{o}}(r) &=  \frac{6-\ell(\ell+1)\,r}{(r-2)\,r^2}, \label{eq:qRW}\\
  q^{\mathrm{e}}(r) &= -\frac{2\bigl(9 + r\gamma_\ell\,(9 + r\gamma_\ell\,(3 + r + r\gamma_\ell))\bigr)}{(r-2)\,r^2\,(3+r\gamma_\ell)^2}. \label{eq:qZ}
\end{align}
Eq.~\eqref{eq:normal-form-homogeneous-RWZ} and its counterparts~\eqref{eq:homogenous-RWZ-frequency-domain}-\eqref{eq:transformed-homogeneous-RWZ} have a regular singularity at $r =2$ and an irregular singularity at infinity $r = \infty$. We now describe how to build solutions for~\eqref{eq:normal-form-homogeneous-RWZ} around these singular points.

\subsection{Boundary conditions near the horizon}
For the regular singular point at the horizon, one can construct Frobenius series expansions. We define the auxiliary functions
\begin{align}
  P^\pm(r) \equiv (r-2) p^\pm_H(r) = \sum_{n\ge0} P^\pm_n (r-2)^n, \label{eq:Pdef}  \\
  Q^{\mathrm{e/o}}(r) \equiv (r-2)^2 q^{\mathrm{e/o}}(r) = \sum_{n\ge0} Q^{\mathrm{e/o}}_n (r-2)^n ,
  \label{eq:Qdef}
\end{align}
so that Eq.~\eqref{eq:normal-form-homogeneous-RWZ} becomes
\begin{equation}
\Bigg( (r-2)^2\frac{\dd^2}{\dd r^2}  + (r-2) P^\pm(r)\, \frac{\dd}{\dd r} + Q^{\mathrm{e/o}}(r)  \Bigg) \mathcal{\widehat X}_\ell^{\mathrm{e/o\,in/up}} = 0,
\end{equation}
By plugging the Frobenius series ansatz
\begin{equation}
    \mathcal{\widehat X}_\ell^{\mathrm{hor,\pm}}(r) = (r - 2)^\beta\displaystyle\sum_{n=0}^{\infty} a^\pm_n (r-2)^n
\end{equation}
we obtain the indicial equation
\begin{equation}
  \beta(\beta-1) + P^\pm_0\, \beta + Q^{\mathrm{e/o}}_0 = 0 \label{eq:indicial} ,
\end{equation}
which reduces to
\begin{equation}
    \beta(\beta -  c_{\rm hor}) = 0 \ ,
\end{equation}
with $ c_{\rm hor} = \mp 4 i \omega $. The physical boundary conditions are given by the solution $\beta =0$ of the indicial equation~\eqref{eq:indicial}. With this choice, the recursion relation for $a^\pm$ reads
\begin{align}
  a^\pm_0 &= 1 \ , \qquad & n = 0, \nonumber \\ 
  a^\pm_n &= \frac{1}{n\,(c_{\rm hor} - n)}\sum_{j=0}^{n-1}\bigl(j P^\pm_{n-j} + Q^{\mathrm{e/o}}_{n-j}\bigr)\,a^\pm_j ,
  \qquad & n\ge1. \label{eq:horrec} 
\end{align}
where
\begin{align}
P^\pm_n =
\begin{cases}
1 \pm 4i\omega \quad  & n=0 \ , \\
-\frac{1}{2} \pm 2i\omega \qquad & n=1  \ , \\
\Bigl(-\tfrac12\Bigr)^{n} \qquad  & n\ge2  \ , \\
\end{cases}
\end{align}
while for the Regge-Wheeler potential
\begin{align}
Q^{\mathrm{o}}_n =
\begin{cases}
0 \qquad  & n=0 \ , \\
\frac{(-1)^n}{2^n}\,\bigl(\ell(\ell+1) - 3n\bigr) \qquad  & n\ge 1 \ , \\
\end{cases}
\end{align}
\begin{widetext}
For even perturbations, we can write
\begin{align}
Q^{\mathrm{e}}_n =
\begin{cases}
0 \qquad  & n=0 \ , \\
-\frac{4\gamma_\ell^2+4\gamma_\ell+3}{2(2\gamma_\ell+3)} \qquad & n=1  \ , \\
\frac{2\gamma_\ell+3}{6}\,\frac{(-1)^n}{2^{n-1}}
  + (n-1)\frac{(-1)^n}{2^{n}}
  + \frac{4\gamma_\ell^3}{3(2\gamma_\ell+3)^2}\,(-\kappa_\ell)^{n-2}
  - \frac{2\gamma_\ell^2}{(2\gamma_\ell+3)^2}\,(n-1)\,(-\kappa_\ell)^{n-2} \qquad  & n\ge2 \ , \\
\end{cases}
\end{align}
with $\kappa_\ell\equiv\gamma_\ell/(2\gamma_\ell+3)$.
\end{widetext}

\subsection{Boundary conditions at infinity}
As in the regular case, one can write series solutions around irregular singularities. General expressions are available in the literature~\cite{Olver:1994:AEC,Olver:1997:ASL,Olver:1974asymptotics}, which were applied to derive solutions for the radial Teukolsky equation~\cite{Piovano:2021iwv}. However, these series diverge and must therefore be treated as asymptotic expansions. 
We expand the coefficient functions
in Eqs.~\eqref{eq:p}--\eqref{eq:qZ} around $r=\infty$:
\begin{equation}
  p^\pm_H(r) = \displaystyle\sum_{n=0}^{\infty}\frac{\tilde P^\pm_n}{r^n},\qquad
  q^{\mathrm{e/o}}(r) = \displaystyle\sum_{n=0}^{\infty}\frac{\tilde Q^{\mathrm{e/o}}_n}{r^n}.
\end{equation}
In the case of irregular singularities of rank 1, the formal solution is given by 
\begin{equation}
\mathcal{\widehat X}_\ell^{\mathrm{inf,\pm}}(r) = e^{\rho r} r^\xi \displaystyle\sum_{n=0}^{\infty} \frac{b^\pm_n}{r^n} \ .
\end{equation}
The exponent $\rho$ is one of the solutions of the characteristic equation
\begin{equation}
\rho^2 + \tilde P^\pm_0 \rho + \tilde Q^{\mathrm{e/o}}_0
=0 \ ,
\end{equation}
while
\begin{equation}
\xi = -\frac{\tilde P^\pm_1 \rho +\tilde Q^{\mathrm{e/o}}_1}{\tilde P^\pm_0 +2 \rho} \ .
\end{equation}
For Eq.~\eqref{eq:normal-form-homogeneous-RWZ} we have:
\begin{align}
\rho( \rho& \pm 2i \omega) =0  \ ,\qquad \xi = \frac{\mp 2 i \omega \rho}{\pm i \omega + \rho} \ .
\end{align}

We select $\rho=0$, and hence $\xi=0$, to preserve the
asymptotic wave behavior factored out in Eq.~\eqref{eq:ansatzHST}. 
In our case, the recursion relation for $b^\pm_n$ can be written as
\begin{widetext}
\begin{align}
  b^\pm_0 &= 1 \qquad & n = 0, \nonumber \\ 
  b^\pm_n &= \pm \frac{n-1}{2i\omega}b^\pm_{n-1}
  \pm \frac{1}{2i\omega n}\sum_{k=1}^{n}\bigl(\tilde Q^{\mathrm{e/o}}_{k+1} - (n-k)\tilde P^\pm_k\bigr) b^\pm_{n-k} ,
  \qquad & n\ge1. \label{eq:infrec} 
\end{align}
\end{widetext}
where
\begin{align}
\tilde P^\pm_n =
\begin{cases}
\pm 2 i\omega \qquad  & n=0 \ , \\
\pm 4 i\omega \qquad & n=1  \ , \\
2^{n-1}\bigl(1 \pm 4 i \omega\bigr) \qquad  & n\ge2  \ , \\
\end{cases}
\end{align}
while for the Regge-Wheeler potential
\begin{align}
\tilde Q^{\mathrm{o}}_n =
\begin{cases}
0 \qquad  & n=0 \ , \\
0 \qquad  & n=1 \ , \\
-\ell (\ell+1) \qquad  & n=2 \ , \\
-2^{n-2}\bigl(\ell(\ell+1)-3\bigr) \qquad  & n\ge 3 \ . \end{cases}
\end{align}
\begin{widetext}
For the Zerilli potential, we can write
\begin{align}
\tilde Q^{\mathrm{e}}_n =
\begin{cases}
0 \qquad  & n=0 \ , \\
0 \qquad  & n=1 \ , \\
-2(1+\gamma_\ell) \qquad  & n=2 \ , \\
 -\frac{4\gamma_\ell^2+4\gamma_\ell+3}{2(2\gamma_\ell+3)}\,2^{n-1} + \frac{4\gamma_\ell^3}{3(2\gamma_\ell+3)}\,\frac{(-3)^{n-1}}{\gamma_\ell^{n}}
  - 2\gamma_\ell^2 (n-1)\,\frac{(-3)^{n-2}}{\gamma_\ell^{n}} \qquad  & n > 2 \ . \\
\end{cases}
\end{align}
\end{widetext}
The package \textsc{HSCSolverHomogeneousRWZ} includes an optional routine that constructs the Up solutions $\widehat X^{\mathrm{up}}_\ell(r)$ in the entire domain $r \in [2,\infty[$ using the boundary conditions~\eqref{eq:series-near-horizon}-~\eqref{eq:series-near-infinity}:
\begin{align} \label{eq:homogeneous-Up-solution}
 \widehat X^{\mathrm{up}}_\ell(r)&= \begin{cases}
 e^{i \omega x}\mathcal{\widehat X}_\ell^{\mathrm{inf,+}}(r), & r \geq  r_{\mathrm{out}} \ ,\\
 e^{i \omega x}\mathcal{\widehat X}_\ell^{\mathrm{up}}(r), & r_{\mathrm{in}} < r < r_{\mathrm{out}}\ , \\
\widehat X_\ell^{\mathrm{hor}}(r) \ , & r \leq  r_{\mathrm{in}}
 \end{cases}
\end{align}
where
\begin{equation}
    \widehat X_\ell^{\mathrm{hor}}(r) = e^{i \omega x}B_\ell^{\mathrm{inc}}(\omega)\mathcal{\widehat X}_\ell^{\mathrm{hor,+}}(r) + B_\ell^{\mathrm{ref}}(\omega)e^{- i \omega x}\mathcal{\widehat X}_\ell^{\mathrm{hor,-}}(r) \ ,
\end{equation}
with the same $r_{\mathrm{in}}$ and $r_{\mathrm{out}}$ defined in Sec.~\ref{subsec:homogenous-RWZ-equation}. The coefficients $B_\ell^{\mathrm{inc}}(\omega)$ and $B_\ell^{\mathrm{ref}}(\omega)$ are calculated by matching at $r = r_{\mathrm{in}}$ the numerical solution $\widehat X^{\mathrm{up}}_{\ell m}(r)$ and its derivative with the asymptotic solution valid near the horizon:
\begin{subequations}
\begin{align}
        &\widehat X_\ell^{\mathrm{hor}}(r_{\mathrm{in}})= e^{i \omega x(r_{\mathrm{in}})}\mathcal{\widehat X}_\ell^{\mathrm{up}}(r_{\mathrm{in}}) \ , \\
        & \frac{\dd \widehat X_\ell^{\mathrm{hor}}(r)}{\dd r} \Big\rvert_{r = r_{\mathrm{in}}} = \frac{\dd}{\dd r} \Big( e^{i \omega x(r)}\mathcal{\widehat X}_\ell^{\mathrm{up}}(r) \Big) \Big \rvert_{r = r_{\mathrm{in}}} \ .
\end{align}\label{eq:matching-condition-Up-solution-near-horizon}
\end{subequations}

\bibliography{refs}

\end{document}